\documentclass{aa}  
\usepackage{graphicx}
\usepackage[colorlinks=true,citecolor=blue]{hyperref}
\usepackage{multirow}

\usepackage{wasysym}

\usepackage{xcolor}

\usepackage{comment}
\usepackage{float}
\usepackage{dblfloatfix}
\usepackage{multicol,multirow}

\usepackage{amsmath}

\usepackage{placeins}

\usepackage{enumitem}

\usepackage{afterpage}

\usepackage{microtype} 
\microtypesetup{protrusion=true,expansion=true}

\usepackage{listings}
\usepackage{xcolor}
\definecolor{codegreen}{rgb}{0,0.6,0}
\definecolor{codegray}{rgb}{0.5,0.5,0.5}
\definecolor{codepurple}{rgb}{0.58,0,0.82}
\definecolor{backcolour}{rgb}{0.95,0.95,0.92}
\usepackage{titlesec}
\titlespacing*{\paragraph}{0pt}{.3em}{1em}

\usepackage{txfonts}

\defcitealias{Valles-Perez_2026_Magneticum}{Paper~I}

\begin{document} 
   \title{The youth of the intracluster medium}
   \subtitle{II. A parametric model for the electron number density profiles of $z \simeq 2$ protoclusters}

   \titlerunning{A parametric model for proto-ICM density profiles}
   \author{David Vallés-Pérez
          \inst{1,2}$^{,}$\corrauth{david.vallesperez@unibo.it}$^{,}$\thanks{\emph{Present address:} Departament d'Astronomia i Astrofisica, Universitat de València, Av. Vicent Andrés Estelles 19, Burjassot (València), Spain}
          \and
          Annalisa Bonafede\inst{1,2}\email{annalisa.bonafede@unibo.it}
          \and 
          Klaus Dolag\inst{3,4}\email{kdolag@mpa-garching.mpg.de}
          }

   \institute{Dipartimento di Fisica e Astronomia, Università di Bologna, Via Piero Gobetti 93/2, IT-40129 Bologna, Italy
              \and
              Istituto di Radioastronomia, INAF, Via Piero Gobetti 101, IT-40129 Bologna, Italy
              \and
              Universitäts-Sternwarte, Fakultät für Physik, Ludwig-Maximilians-Universität München, Scheinerstr.1, 81679 München, Germany 
              \and
              Max-Planck-Institut für Astrophysik, Karl-Schwarzschild-Straße 1, 85741 Garching, Germany
              }

   \date{\today}

  \abstract
   {Observing the proto-ICM at $z \simeq 2$ is challenging for current and upcoming instruments due to its faintness and small angular extent. In Paper I of this series, we used a large-volume cosmological simulation to study their electron number density profiles, $n_e(r)$, and described their trends with halo, stellar and AGN properties.}
   {We construct a predictive parametric model for $n_e(r)$ as a function of three key global protocluster core properties: its spherical overdensity mass ($M_\mathrm{500c}$), the stellar mass ratio between the two most massive galaxies ($M_{12}$), and the Eddington ratio of the central SMBH ($\bar f_\mathrm{Edd}$).}
   {We analyse 3818 protoclusters from the \textsc{Magneticum Box2b/hr} simulation at $z \simeq 2$, with \textsc{Subfind} masses $M_\mathrm{500c} > 10^{13} \, h^{-1} M_\odot$. We perform a hierarchical fit, through a maximum-likelihood approach including regularisation terms, assuming an 8-parameter modified double-$\beta$ functional form whose parameters depend quadratically on the protocluster properties.}
   {The individual profiles are well-fit by the modified double-$\beta$ model. The global fit reproduces the marginal trends with $M_\mathrm{500c}$, $M_{12}$ and $\bar f_\mathrm{Edd}$ found in Paper I. The intrinsic scatter also depends on the global properties and ranges from $\sim 0.05 \, \mathrm{dex}$ at $r \sim 0.5R_\mathrm{500c}$ to $\sim (0.15-0.4) \, \mathrm{dex}$ at $r \sim 0.01R_\mathrm{500c}$. We also model the BCG-ICM offsets and the distribution of systems in the space of global properties.}
   {We provide a compact parametric description of the proto-ICM comoving $n_e(r)$ profiles at $z \simeq 2$, within the \textsc{Magneticum} model. A \textsc{Python} package implementing the model is made available, enabling forward modelling of observables tracing the ionised gas (e.g. SZ, X-ray, Faraday rotation), which may constitute a useful ingredient for future observational analyses.}


   \maketitle
   \nolinenumbers

\section{Introduction}
\label{s:intro}

Understanding when, where, and how the intracluster medium (ICM) first emerges is an essential piece of the cosmological structure formation scenario and, in particular, of the connection between high-redshift protoclusters and present-day galaxy clusters. Characterising its structure, chemical composition, and thermodynamical state is, thus, a key step towards this goal. 

Despite this central role, protoclusters lack a universally accepted definition (see, e.g., \citealp{Overzier_2016} for a review). The term is often used to describe either the regions which will eventually collapse into a virialised cluster \citep[e.g.][]{Muldrew_2015} or, alternatively, an overdensity of galaxies at high redshift \citep[][also sometimes dubbed `protocluster regions']{Steidel_1998, Wylezalek_2013, Chiang_2015, Morishita_2023}; although these two definitions are generally not in a one-to-one correspondence \citep{Chiang_2013, Lovell_2018}. Yet a third definition (\citealp{Oteo_2018, Miller_2018}; also termed `protocluster core', following \citealp{Remus_2023}) refers to the nearly virialised dark matter haloes at high $z$ and their associated baryons. The latter is the definition we adopt in this work, as it directly traces the sites where the ICM is first assembling, even if these haloes do not necessarily evolve into the most massive galaxy clusters at $z \simeq 0$ \citep{Angulo_2012, Remus_2023, Onions_2025}

Detecting the nascent ICM, or proto-ICM, is exceedingly challenging due to a combination of its intrinsic faintness, cosmological dimming and small angular sizes, among other challenges. Notable direct X-ray detections include the Spiderweb protocluster at $z \simeq 2.15$ \citep{Tozzi_2022}, MQN01 at $z \simeq 3.25$ \citep{Travascio_2025}, or JADES-ID1 at $z \simeq 5.7$ \citep{Bogdan_2026}. Due to its near redshift independence, the \citet[][SZ]{Sunyaev_1972_effect} effect represents an additional channel to detect this medium. In the recent years, such detections have been reported for the Spiderweb \citep{DiMascolo_2023} and in SPT2349–56 at $z \simeq 4.3$ \citep{Zhou_2026}. While the above bands probe the hot and ionised phase, cold neutral gas has also been detected in protocluster regions, e.g. at $z \simeq 5.2$ using Ly-$\alpha$ absorption spectroscopy \citep{Heintz_2026}.
Besides the sole detection of the emission, the modelling required to infer key physical properties, such as its density, is highly challenging. While the SZ signal depends on the integrated pressure along the line of sight, 
robustly estimating densities --without strong assumptions on their temperature structure-- necessarily requires resorting to X-ray observations.
These demand, on the one hand, very large effective areas in the soft band (where most of the emission from this high-redshift medium lies). On the other hand, very high angular resolutions ($\sim \mathrm{arcsec}$) are needed to properly disentangle the thermal emission from the inverse-Compton by relativistic plasma \citep[e.g.][]{Tozzi_2022} associated to jets from powerful active galactic nuclei (AGN), which appear often in these systems \citep{Hatch_2014}. To our knowledge, this has only been achieved with \textsc{Chandra} in the Spiderweb \citep{Lepore_2024} and MQN01 \citep{Travascio_2025}, by means of fitting the X-ray surface brightness radial profile to a $\beta$-model \citep{Cavaliere_1978}. Given the progressive loss of sensitivity of \textsc{Chandra} to low-energy photons \citep{Plucinsky_2018}, prospects for substantial improvement within the next decade appear unlikely.

In this context, large-volume simulations of cosmological structure formation, tracking the coupled evolution of dark matter and baryons, represent a promising tool to bridge the current gap and provide constraints on the properties of the proto-ICM, offering useful input, for instance, for studies of cosmic magnetism \citep[e.g.][]{Pagliotta_2026}. 
Several large-volume simulations, such as \textsc{MillenniumTNG} \citep{Pakmor_2023} or \textsc{Flamingo} \citep{Schaye_2023}, as well as zoom-in projects, e.g. \textsc{The Three Hundred} \citep{Cui_2018} or \textsc{TNG-Cluster} \citep{Nelson_2024}, have provided detailed predictions for the distribution of the baryonic component in galaxy groups and clusters, including their gas density profiles \citep{Li_2020, Pakmor_2023, Correa-Magnus_2026}, particularly at low redshift. 
The feedback models of these simulations are calibrated to reproduce a number of observables, including the cosmic star formation history, the galaxy stellar mass function, and/or the gas fraction of groups and clusters at low $z$ \citep{Kugel_2023, Dolag_2025, Chaikin_2026}.

Once calibrated, these simulations can be used to make predictions on other physical regimes, such as the properties of high-redshift protoclusters \citep{Saro_2009, Bassini_2020, Remus_2023, Esposito_2025, Bohringer_2025}. 
The reliability of such predictions, however, depends on how well each of these models reproduces the gas content of haloes where it can be tested. Significant discrepancies between simulation models and observations remain, especially in the massive group and low-mass cluster regime \citep{Popesso_2026}, where the \textsc{Magneticum} model proved to be largely consistent with the observed gas fractions.
Furthermore, while the baryonic properties of mature clusters have been extensively characterised in these projects, the distribution of the diffuse gas component around protoclusters at high redshift remains largely unexplored.

In a previous work \citep[][hereon \citetalias{Valles-Perez_2026_Magneticum}]{Valles-Perez_2026_Magneticum}, we presented a non-parametric description of the gas density, temperature structure and electron number density profiles of a sample of over $3800$ protoclusters extracted from the \textsc{Magneticum} simulation suite \citep{Dolag_2016, Remus_2023, Dolag_2025} at $z \simeq 2$, spanning spherical-overdensity masses $M_\mathrm{500c}$ from $10^{13} \, M_\odot$ to $2 \times 10^{14} \, M_\odot$, and constraining also the dependences of the profiles with assembly state and central activity.
The choice of \textsc{Magneticum} was motivated by its large volume and its agreement with the observed gas fractions of low-redshift groups and clusters \citep{Popesso_2026}.
This study revealed a pronounced double-$\beta$ structure, a dominant presence of cold gas in the central regions of protocluster cores, and moderate deviations from self-similarity, among other results.

To enable quantitative predictions on the radially-averaged structure of ionised gas in protoclusters, in this work we instead focus on providing a parametric model for their comoving $n_e(r)$ profiles, flexible enough to capture their dependence on mass, but also on potentially observationally accessible proxies for their dynamical state and the accretion rate onto their central super-massive black hole. We also calibrate the residuals and the scatter around our model predictions, as well as other aspects relevant for the interpretation and applicability of the profiles, such as the offsets between the proto-ICM centre and that of the brightest cluster galaxy (BCG). Additionally, we release the model as a \textsc{Python} package.

The rest of the manuscript is structured as follows. In Sect.~\ref{s:methods} we introduce the simulation model, the protocluster catalogue, the post-processing strategy, as well as the details of our $n_e(r)$ model and the statistical approach. Sect.~\ref{s:results} then presents the fitted model, discusses its trends, and validates its performance. We finally present our conclusions and caveats in Sect.~\ref{s:conclusions}, while Appendices \ref{app:fitdetails}-\ref{app:python} discuss several additional aspects complementary to the main analyses.

\section{Methods}
\label{s:methods}

Here we describe our simulation data and the post-processing to obtain the electron number density profiles of our protocluster sample (Sect.~\ref{s:methods.simulation}), and present our parametric model for $n_e(r)$ and the fitting strategy (Sect.~\ref{s:methods.model}).

\subsection{The simulation, protocluster catalogue and profile-making}
\label{s:methods.simulation}

The simulated protocluster sample and our post-processing techniques to retrieve the $n_e(r)$ profiles are covered in greater detail in \citetalias{Valles-Perez_2026_Magneticum}, and only briefly summarised below.

\subsubsection{The simulation and protocluster catalogue}
\label{s:methods.simulation.simulation}

We have studied the distribution of ionised gas around $z=1.98$ protoclusters from the \textsc{Box2b/hr} \citep{Remus_2023} of the \textsc{Magneticum Pathfinder} suite \citep{Dolag_2016, Dolag_2025}. The simulation assumes a $\Lambda$-cold dark matter ($\Lambda$CDM) model with WMAP7 cosmology \citep{Komatsu_2011}, and tracks the evolution of a $(0.91 \, \mathrm{cGpc})^3$ volume with baryonic and dark matter (DM) mass resolutions of $1.4 \times 10^{8} \, M_\odot$ and $6.9 \times 10^{8} \, M_\odot$, respectively. Besides gravity and hydrodynamics, the \textsc{Magneticum} model accounts for star formation and supernovae feedback \citep{Springel_2003}, chemical enrichment \citep{Tornatore_2007} and thermal feedback from active galactic nuclei (AGN; \citealp{Springel_2005_agn, DiMatteo_2005, Fabjan_2010}).

Over the past decade, \textsc{Magneticum} has been used in a large number of studies \citep[see][for a recent overview]{Dolag_2025}, and the hot gas properties of its simulated groups and clusters have been validated against SZ and X-ray observations, as well as compared to other recent simulation projects. These studies include comparisons of the SZ pressure profiles with {Planck} data \citep{Planck_2013}, detailed analyses of the SZ profiles \citep{Gupta_2017}, a comparison of the integrated SZ signal with \textsc{MillenniumTNG} \citep{Chen_2024_SZ}, of the density and temperature profiles and cool-core fractions with X-ray observations \citep{Gonzalez_2025}, of the central entropy with {eROSITA} data and \textsc{MillenniumTNG} \citep{Bahar_2024}, and of the hot gas content with eROSITA and several other simulations \citep{Popesso_2026}.

Our sample, described in more detail in \citetalias{Valles-Perez_2026_Magneticum}, consists of 3818 protocluster regions, selected as radial apertures around the centres of DM haloes detected with \textsc{Subfind} \citep{Springel_2001, Dolag_2009} with total masses $M_\mathrm{500c} > 10^{13} \, h^{-1} M_\odot$ at $z=2$. Each region was reprocessed with \textsc{ASOHF} \citep{Planelles_2010, Valles-Perez_2022} to correctly locate the protocluster centre from the density peak of the total mass distribution at large scales, without anchoring it to massive nearby galaxies (see appendix A of \citetalias{Valles-Perez_2026_Magneticum}). Throughout this work, we use the masses computed by \textsc{ASOHF}, which can differ slightly from the \textsc{Subfind} ones (see \citealp{Valles-Perez_2022}), causing a small number of objects in the sample to have nominal masses below $10^{13} \, h^{-1} M_\odot$.

Besides protocluster halo mass, $M_\mathrm{500c}$, we characterise the density profiles of haloes in terms of two additional protocluster properties, namely $M_{12}$ and $\bar f_\mathrm{Edd}$. The first one, $M_{12}$, is the stellar mass ratio between the most massive satellite within $R_\mathrm{200c}$ and the BCG, and probes the merging state of the protocluster.\footnote{Given that the BCG, according to our definition (see \citetalias{Valles-Perez_2026_Magneticum}), is not necessarily the most massive galaxy within the virial volume, the ratio $M_{12}$ is capped in the interval $[0, \, 1]$, generating a few ($\sim 40$, i.e. $\sim 1\%$) systems with $M_{12} = 1$.} Additionally, we characterise the intensity of accretion onto the central super-massive black hole (SMBH) by its Eddington ratio, $\bar f_\mathrm{Edd}$, averaged over the timespan between two consecutive snapshots (i.e., the last $\Delta t \sim 500 \, \mathrm{Myr}$, much larger than the typical recurrence time of AGN activity). Further discussion on the estimation of these quantities, including the working definitions of the BCG and the central SMBH, can be found in section 2.5 of \citetalias{Valles-Perez_2026_Magneticum}, while in Fig.~\ref{fig:gmm} of this work we study the distribution of these three quantities among the protocluster sample.

Naturally, the choice of protocluster properties characterising the profiles is not unique, and other quantities, such as measures of the large-scale environment, could also be included in the model described in Sect.~\ref{s:methods.model}. However, we expect their impact on the profiles of the post-shock proto-ICM to be secondary, and largely mediated by the effect of the environment on $M_\mathrm{500c}$ and $M_{12}$.

\subsubsection{Gas treatment and radial profiles}
\label{s:methods.simulation.profiles}

Electron densities are derived from the detailed chemical and thermodynamical distribution of SPH particles. To account for the multiphase nature of gas \citep{Springel_2003}, we only consider the contribution of diffuse gas, outside the star-forming phase. The electron density of each particle is then obtained by solving the equations of collisional ionisation equilibrium, at the temperature of the diffuse phase of each particle, for each of the 11 species tracked by the chemical enrichment model \citep{Tornatore_2007}. 

In our postprocessing calculations, we do not take into account photoionisation (as the dense gas is mostly self-shielded against the metagalactic ultraviolet background), nor non-equilibrium ionisation effects (as the ionisation timescales are short on the very dense and relatively hot plasma within the accretion shocks of protocluster cores). For a more in-depth discussion, we refer the reader to section~4.1 of \citetalias{Valles-Perez_2026_Magneticum}.

Three-dimensional radial profiles of electron densities are computed from $r = 0.01 R_\mathrm{500c}$ to $r = 8 R_\mathrm{500c}$ in bins encompassing at least 1000 particles and at least $\Delta \log_{10} r = 0.01 \, \mathrm{dex}$ wide. The profiles are then interpolated linearly in log-log space onto a common radial grid with $\Delta \log_{10} r = 0.01 \, \mathrm{dex}$. All gas particles (without excluding the ones in subhaloes) are taken into account for these calculations.

\subsection{A parametric model for the $n_e(r)$ profiles}
\label{s:methods.model}

In the past decades, several models for the density of diffuse baryons in galaxy clusters have been proposed, from the simpler isothermal $\beta$-model \citep{Cavaliere_1978} to increasingly complex forms allowing for non-zero inner slope \citep{Pratt_2002} or several $\beta$ components  \citep{Vikhlinin_2006}, and variations thereof \citep[e.g.][]{Ghirardini_2019, Sorini_2024}.

Following extensive testing, we found our proto-ICM profiles are well-fitted by a simplified form of the function by \citet{Vikhlinin_2006},
\begin{equation}
    n_e^2(r \equiv x \, R_\mathrm{500c}) = \frac{ n_0^2 \,\times\, 2^{3\beta-\frac{\alpha}{2}} }{\left(\frac{x}{x_c}\right)^{\alpha}\left[ 1 + \left(\frac{x}{x_c} \right)^2  \right]^{3 \beta -\frac{\alpha}{2}}} 
    + 
    \frac{n_{02}^2 \,\times\, 2^{3 \beta_2}}{\left[  1 + \left(\frac{x}{x_{c2}} \right)^2  \right]^{3 \beta_2} }
    + 
    n_\mathrm{out}^2
    \label{eq:8parameters_model}
\end{equation}
The first term is the outer $\beta$ component, with amplitude $n_0$ and core radius $x_c > 0.1$, allowing for a non-zero asymptotic inner slope $\alpha/2$. The second term is the inner $\beta$ component, or core term (with slope, normalisation and core radius $\beta_2$, $n_{02}$, $x_{c2} < 0.1$, respectively). This term can represent the inner steepining of the profiles when present, and, as shown in Sect.~\ref{s:results.individual}, allows the fits to be extended to inner radii without biasing the description of the outer component. Finally, we add a constant term, $n_\mathrm{out}$, representing the local background and allowing to extend the fit to large radii without biasing the other components. Throughout this paper, $x \equiv r/R_\mathrm{500c}$ is the rescaled radial coordinate. Table \ref{tab:8parameters_model_hardbounds} specifies the hard bounds we place on these parameters, both for individual and global fits. As shown in Sect.~\ref{s:results.individual}, this 8-parameter model provides sufficient flexibility to reproduce the $n_e(r)$ profiles of our protocluster sample. With respect to the widely adopted model by \citet{Vikhlinin_2006}, our fitting form adds the $n_\mathrm{out}$ term and drops the steepening term for the outer $\beta$ component (${\propto \left[ 1 + (r/r_s)^\gamma\right]^{-\epsilon/\gamma}}$), which we found did not improve the fit quality and substantially increased degeneracies among parameters.

\begin{table*}[]
    \centering
    \small
    \caption{Hard bounds and initial guess on the parameters of the $n_e(r)$ model in Eq.~\ref{eq:8parameters_model} (left) and on the model for $\sigma(\log_{10} n_e)$ in Eq.~\ref{eq:logparabola_error} (right). 
    }
    \begin{tabular}{c|cccc|ccc|c||ccc}
        & \multicolumn{4}{c|}{Outer component} & \multicolumn{3}{c|}{Inner component} & Background & \multicolumn{3}{c}{Scatter} \\ 
         & $\log_{10} \frac{n_0}{\mathrm{cm}^{-3}}$ & $\log_{10} x_c$ & $\alpha$ & $\beta$ & $\log_{10} \frac{n_{02}}{\mathrm{cm}^{-3}}$ & $ \log_{10} x_{c2}$ &  $\beta_2$ & $\log_{10} \frac{n_\mathrm{out}}{\mathrm{cm}^{-3}}$ & $\sigma_0$ & $\sigma_1$ & $ \log_{10} x_\sigma$ \\[.1em] \hline
         Bounds & (-7, 0) & (-1, $\log_{10} 5$) & (0, 3) & (0.3, 3) & (-15, 0) & (-3, -1) & (0.5, 10) & (-15, -1) & ($10^{-3}$, 3) & ($10^{-3}$, 3) & (-1, 0) \\ 
         Initial & -4 & 0 & 1 & 1 & -2 & -2 & 2 & -7 & 0.1 & 0 // 0.1 & -0.5
    \end{tabular}
    \tablefoot{The two values quoted for the initial $\sigma_1$ refer to the individual fits (Sect.~\ref{s:results.individual}, where the scatter is assumed constant), and the global fit (used to initialise the population in Step 3 of Sect.~\ref{s:methods.model.fitting}), respectively. The units for density are always comoving $\mathrm{cm}^{-3}$.}
    \label{tab:8parameters_model_hardbounds}
\end{table*}

\subsubsection{Parametrisation for a global fit}
\label{s:methods.model.parametrisation}

In order to perform a global fit for the electron density profiles of protocluster cores as a function of their halo mass, dynamical state and core state, i.e. $n_e(r \, | \, M_\mathrm{500c}, \, M_{12}, \, f_\mathrm{Edd}) $, we model each of the eight parameters above as a function of these three global protocluster properties. The fit is then performed over the whole sample of 3818 protoclusters, using a multilevel (i.e. hierarchical; e.g. \citealp{Gelman_2007}) approach, which allows us to capture the dependence of the profiles on the global properties and accounts for the (possibly high; see Sect.~\ref{s:results.individual}) correlations among fit parameters. In particular, we model each of the eight parameters $\left\{ X_i \right\}_{i=1}^8$ in Eq.~\ref{eq:8parameters_model} as a quadratic function of the three global properties,
\begin{equation}
    X_i = \Theta^{(i)}_{0} + \sum_{j}^{N_\mathrm{gp}} \Theta^{(i)}_{j} P_j + \sum_{j}^{N_\mathrm{gp}} \sum_{k = j}^{N_\mathrm{gp}} \Theta^{(i)}_{jk} P_j P_k
    \label{eq:quadratic_form_parameters}
\end{equation}
\noindent where $\vec P \equiv \left( \log_{10} \frac{M_\mathrm{500c}}{10^{13} \, M_\odot}, \, M_{12},  \, \bar f_\mathrm{Edd}\right)$ and ${N_\mathrm{gp} = \mathrm{dim} \, \vec{P} = 3}$. For readability, we denote the coefficients associated with halo mass, dynamical state and core state as $\Theta^{(i)}_M$, $\Theta^{(i)}_D$ and $\Theta^{(i)}_F$, respectively, and similarly $\Theta^{(i)}_{MM}$, $\Theta^{(i)}_{MD}$, $\Theta^{(i)}_{DF}$, etc. for the quadratic terms. Hence, each $X_i$ depends on 10 $\{\Theta^{(i)} \}$ coefficients.

When performing the maximum-likelihood fits (see Sect.~\ref{s:methods.model.optimization} below), we also treat the uncertainties in ${y \equiv \log_{10} n_e(r)}$ as a free parameter to be fitted. In particular, we assume a log-parabolic form, as also adopted by e.g. \citet{Ghirardini_2019} and supported by simulations \citep[e.g.][]{Valles-Perez_2026},
\begin{equation}
    \hat \sigma_y(x) \equiv \sigma \left[ \log_{10} n_e \right] = \sigma_0 + \sigma_1 \left[\log_{10}  \left( \frac{x}{x_\sigma}\right) \right]^2
    \label{eq:logparabola_error}
\end{equation}
\noindent where the three parameters $\sigma_0$, $\sigma_1$ and $x_\sigma$ are also allowed to vary with the three global properties as in Eq.~\ref{eq:quadratic_form_parameters}, and their bounds are specified in the rightmost columns of Table \ref{tab:8parameters_model_hardbounds}.

Therefore, for a particular object, the modelled density and its uncertainty are specified by $N_\mathrm{mp} = 11$ parameters, hereon the {model parameters} and represented by the vector $\vec{X}$. In order to perform the fit over the whole protocluster population, each of the model parameters depends on 10 coefficients $\left\{ \Theta^{(i)}_0, \, \Theta_{j}^{(i)}, \, \Theta_{jk}^{(i)} \right\}_{j=1,k=j}^{N_\mathrm{gp}}$, for a total of $N_\mathrm{fp}= 10 N_\mathrm{mp} = 110$ terms, hereon the {fit parameters}, $\vec{\Theta}$.

\subsubsection{The optimization problem}
\label{s:methods.model.optimization}

To determine the $N_\mathrm{fp}=110$ fit parameters of the electron density profile, its logarithmic scatter, and the dependence on the three global properties $\vec{P}$ (Eqs. \ref{eq:8parameters_model}-\ref{eq:logparabola_error}),
while ensuring an efficient exploration of such a high-dimensionality space, we employ the differential evolution algorithm (DE; \citealp{Storn_1997}). DE is a population-based stochastic optimizer that evolves a population of candidate solutions via mutations (perturbations based on random differences between candidate vectors) and crossovers (combinations of components of different candidate vectors). It is particularly well-suited for global optimisation in large, non-linear problems \citep{Das_2011}, and it does not require gradient information.

Our objective function is a modified and rescaled version of the log-likelihood, defined as

\begin{equation}
\begin{split}
\log \mathcal{L} = 
&-\frac{1}{2 N_\mathrm{PCs} N_r}  \sum_{i=1}^{N_\mathrm{PCs}} w_i \sum_{j=1}^{N_r} \left[ 
\frac{\left(y^{(i)}_j - \hat y^{(i)}_j\right)^2}{\hat \sigma^{2}_{(i),j}} 
+ \log \big( 2 \pi \hat \sigma^{2}_{(i),j} \big) 
\right] \\ &- \mathcal{B}(\vec{\Theta}) - \mathcal{R}(\vec{\Theta})
\end{split}
\label{eq:logL}
\end{equation}
\noindent where $y^{(i)}_j \equiv \log_{10} n_e^{(i)}(r_j)$ is the decimal logarithm of the electron density profile of the $i$-th protocluster in the $j$-th radial bin; ${\hat y^{(i)}_j \equiv \hat y(x_j | \vec{P}^{(i)}, \vec{\Theta})}$ and ${\hat \sigma^{(i)}_j \equiv \hat \sigma_y(x_j | \vec{P}^{(i)}, \vec{\Theta})}$ are the value of the same quantity and its scatter predicted by our model, given the quantities $\vec{P}^{(i)}$ of the $i$-th protocluster and the fit parameters $\vec{\Theta}$; and the summations extend over the $N_\mathrm{PCs}$ protoclusters and the $N_r$ radial bins, which cover logarithmically the radial interval $0.01 \leq x \leq 3$.

To correct for our non-uniform sampling of the $\vec{P}$-space, the weights of each protocluster in the likelihood function, $\{ w_i \}_{i=1}^{N_\mathrm{PCs}}$, are inversely proportional to the local sampling density, ${w_i \propto 1/\rho(\vec{P}^{(i)})}$, and fulfil $\sum_{i=1}^{N_\mathrm{PCs}} w_i = N_\mathrm{PCs}$. The density is estimated using a Gaussian kernel density estimator, whose bandwidth is increased by a factor of 5 with respect to \citeauthor{Scott_2004}'s (\citeyear{Scott_2004}) rule in order to suppress small-scale details in the sampling density, and clipped between the 1st and 99th percentiles, so that the ratio from the largest to the smallest weights is $\approx 10$.

The term $\mathcal{B}(\vec{\Theta})$ enforces the bounds in the fit parameter space $\vec{\Theta}$ by introducing a steep penalty when the extrema of the model parameters $\vec{X}(\vec{P} \,|\, \vec{\Theta})$ on our allowed $\vec{P}$-space go beyond the bounds specified in Table \ref{tab:8parameters_model_hardbounds}. In particular, if the bounds for the parameter $X_i$ are $(L_i, H_i)$, then we determine
\begin{equation}
    \mathcal{B}(\vec{\Theta}) = f_\mathcal{B} \sum_{i=1}^{N_\mathrm{mp}} \left(\frac{(\max_{\vec{P}} X_i - H_i)_+ + (L_i-\min_{\vec{P}} X_i)_+}{H_i-L_i}\right)^2
\end{equation}
\noindent where the notation $(f)_+ \equiv \max(f, 0)$. The penalty coefficient is set to $f_\mathcal{B} = 10 \, 000$, much larger than the typical magnitude of the regular likelihood term ($\sim 1$), so that the regions of the $\vec \Theta$-space that go outside the bounds in $\vec{X}$ are strongly suppressed, while the term is identically null inside the allowed region. The extrema $\max_{\vec{P}} X_i$ and $\min_{\vec{P}} X_i$ are determined by checking all critical points of the quadratic form in Eq.~\ref{eq:quadratic_form_parameters} in the interior, faces, edges and corners of the Cartesian region $0 \leq \log_{10} \frac{M_\mathrm{500c}}{10^{13} M_\odot} \leq 1.3$, $0 \leq M_{12} \leq 1$, $0 \leq \bar f_\mathrm{Edd} \leq 0.7$, which encompasses our whole protocluster sample.

The term $\mathcal{R}(\vec{\Theta})$ is a standard L2-regularisation term to prevent overfitting,
\begin{equation}
    \mathcal{R}(\vec{\Theta}) = \frac{1}{N_\mathrm{fp}}\sum_{i=1}^\mathrm{N_\mathrm{mp}} \left[ f_\mathcal{R}^\mathrm{lin} \sum_{j=1}^{N_\mathrm{gp}} \left(\Theta^{(i)}_{j}\right)^2 +  f_\mathcal{R}^\mathrm{quad} \sum_{j=1}^{N_\mathrm{gp}} \sum_{k = j}^{N_\mathrm{gp}} \left(\Theta^{(i)}_{jk}\right)^2 \right]
\end{equation}
\noindent where we set $f_\mathcal{R}^\mathrm{lin} = 10^{-2}$ and $f_\mathcal{R}^\mathrm{quad} = 10^{-1}$ for the linear and quadratic terms, respectively.

\subsubsection{Fitting strategy}
\label{s:methods.model.fitting}

Given the effective nature of our model, we are not interested in exploring the full posterior distribution of the $N_\mathrm{fp} = 110$ parameters $\vec{\Theta}$, but rather in obtaining a pointwise estimate. Thus, the fit parameters are determined by maximising the likelihood in Eq.~\ref{eq:logL},
\begin{equation}
    \hat{\vec{\Theta}} = \mathrm{argmax}_{\vec{\Theta}} \left[ \log \mathcal{L} \left( \{ y^{(i)} \}  \,\big| \, \vec{\Theta}, \{ \vec{P}^{(i)} \} \right) \right].
\end{equation}

In order to efficiently explore this high-dimensional, highly-degenerate and multimodal parameter space using the DE algorithm \citep{Storn_1997}, we performed the fit in a sequence of steps of increasing model complexity, which are described below. In each step (1-3), we run the DE algorithm for ${N_\mathrm{gen}=10\,000}$ generations with a population of $N_\mathrm{pop} = 15 N_\mathrm{fp} = 1650$ candidates, with a differential weight randomly chosen between $F \in [0.5, 1]$ and a crossover probability of $\mathrm{CR}=0.7$.

\begin{enumerate}[align=left]
    \item[Step 1.] The parameters controlling the scatter ($\sigma_0$, $\sigma_1$ and $x_\sigma$) are fixed, reducing the model parameters to $N_\mathrm{mp}^{(1)}=8$. Similarly, the cross-terms $\{\Theta^{(i)}_{MD}, \, \Theta^{(i)}_{MF}, \, \Theta^{(i)}_{DF} \}_ {i=1}^{N_\mathrm{mp}}$ are not allowed to vary (thus, each $X_i$ depends on $7$ $\{ \Theta^{(i)}\}$). The initial population is generated by adding scatter to the remaining ${7 \times N_\mathrm{mp}^{(1)} = 56}$ variables on top of the initial guess specified in Table \ref{tab:8parameters_model_hardbounds}. For the parameters of the linear and quadratic dependences on $\vec{P}$, the initial fiducial value, not listed in the table, is 0. The scatter is introduced by drawing random values from a Gaussian distribution with increasing amplitude, $A^{(i)}_n = 10^{-4 + 3 n / N_\mathrm{pop}} (H_i^\Theta - L_i^\Theta)$ for the $n$-th value of the $i$-th variable, where $H_i^\Theta$ and $L_i^\Theta$ are the upper and lower limits on the $i$-th variable, to give the DE algorithm the possibility to simultaneously explore local and more distant shifts between points. For the $\{ \Theta^{(i)}_j\}$ and the $\{ \Theta^{(i)}_{jk}\}$ coefficients, we set $(L_i^\Theta, H_i^\Theta) = (-2, 2)$, which can account for $\mathcal{O}(1)$ variations in all the parameters, since also the three global properties are all $\mathcal{O}(1)$.
    \item[Step 2.] We now let the cross-terms vary in the fit, while the uncertainty is still fixed, for a total of ${10 \times N_\mathrm{mp}^{(1)} = 80}$ free parameters. The initial population is drawn from the resulting population of Step 1, where we vary the parameters with an amplitude $A_n^\mathrm{(i)}$ given by the same expression in Step 1. The values of the newly introduced parameters are drawn from Gaussian distributions with amplitude ${A^{(i,\mathrm{new})} = 0.05 (H_i^\Theta - L_i^\Theta)}$.
    \item[Step 3.] We finally also allow the terms for the scatter to vary. The initial population is set in an analogous way to Step 2. After $N_\mathrm{gen} = 10 \, 000$ generations, this produces a compact final population of solutions.
    \item[Step 4.] Since DE is global optimizer, the best solution after a finite number of iterations does not necessarily correspond to a local maximum of $\log \mathcal{L}$. Thus, we refine the best solution from Step 3 using a quasi-Newton BFGS iterative algorithm \citep{Shanno_1970}.
\end{enumerate}

\section{Results}
\label{s:results}

In the following pages, we first justify that our fitting form can reproduce the $n_e(r)$ profiles of individual protoclusters (Sect.~\ref{s:results.individual}) and discuss the general trends captured by the global fit (Sect.~\ref{s:results.global_parameters}).We further analyse its validity in Sect.~\ref{s:results.uncertainty}, and discuss other aspects relevant to its applications in Sect.~\ref{s:results.other}. Unless stated otherwise, all number densities are expressed in comoving units.

\subsection{Fit to individual clusters}
\label{s:results.individual}

In order to show that the functional form presented in Eq.~\ref{eq:8parameters_model} is flexible enough to capture the variability of our protocluster density profiles, we first analyse the fit of our density profile model to a few representative objects. 

The individual fits are performed as a simplified case of the procedure described in Sect.~\ref{s:methods.model}, where each model parameter corresponds to a single fit parameter, $X_i = \Theta_0^{(i)}$ as, naturally, we do not seek to retrieve any dependence on the global properties from fits to single objects.
Thus, these 11 $\{X_i \}$ model parameters are determined by maximizing the log-likelihood in Eq.~\ref{eq:logL}, with $N_\mathrm{PCs}=1$, where we do not consider any regularization, $\mathcal{R}(\vec{\Theta})=0$, and we explicitly enforce the bounds in Table~\ref{tab:8parameters_model_hardbounds} as hard bounds. The optimal parameters are found by running the DE algorithm with a population of $N_\mathrm{pop} = 15 N_\mathrm{mp} = 165$ candidates and a final BFGS refinement of its best solution.

\begin{figure*}
    \centering 
    \includegraphics[height=0.68\textwidth]{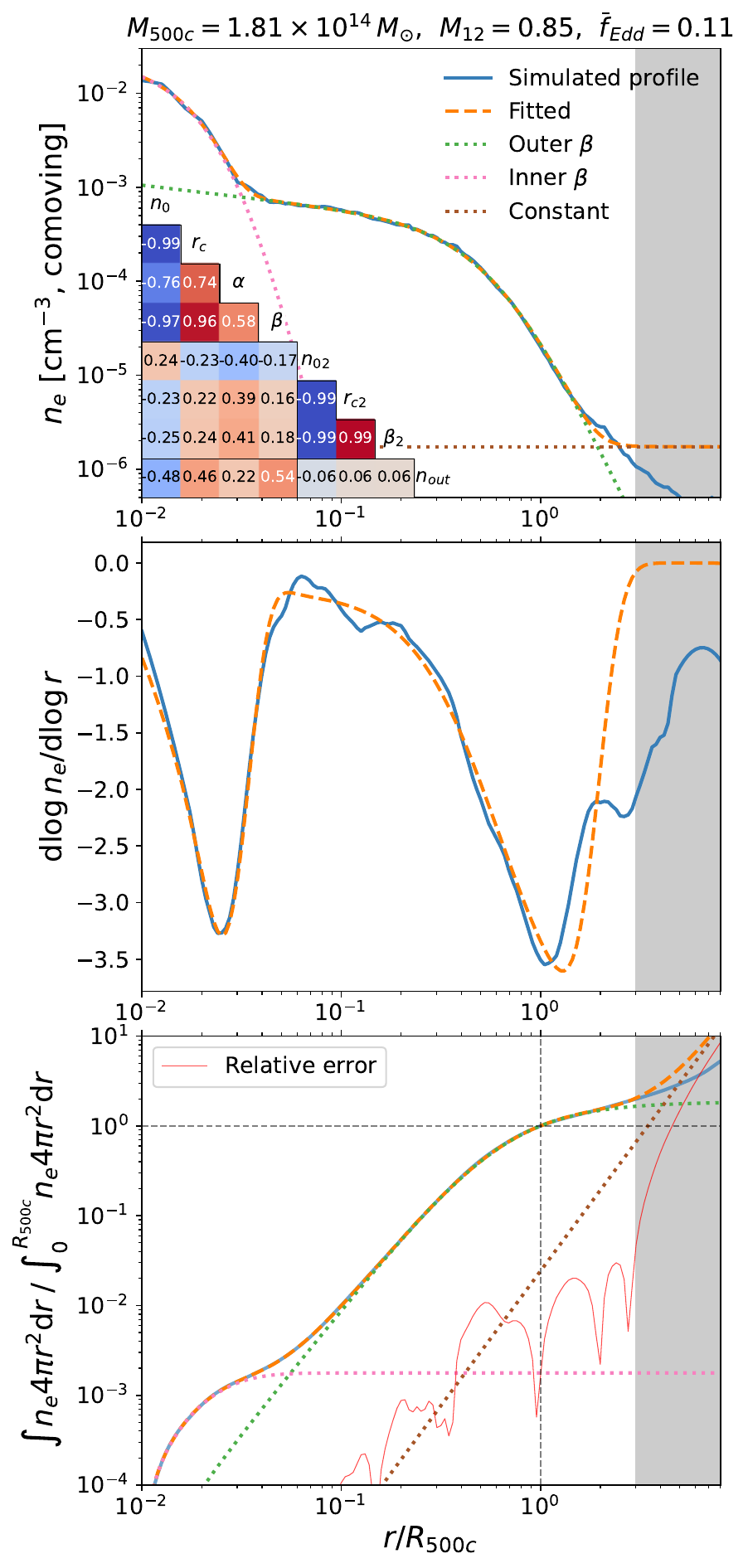}~
    \includegraphics[height=0.68\textwidth]{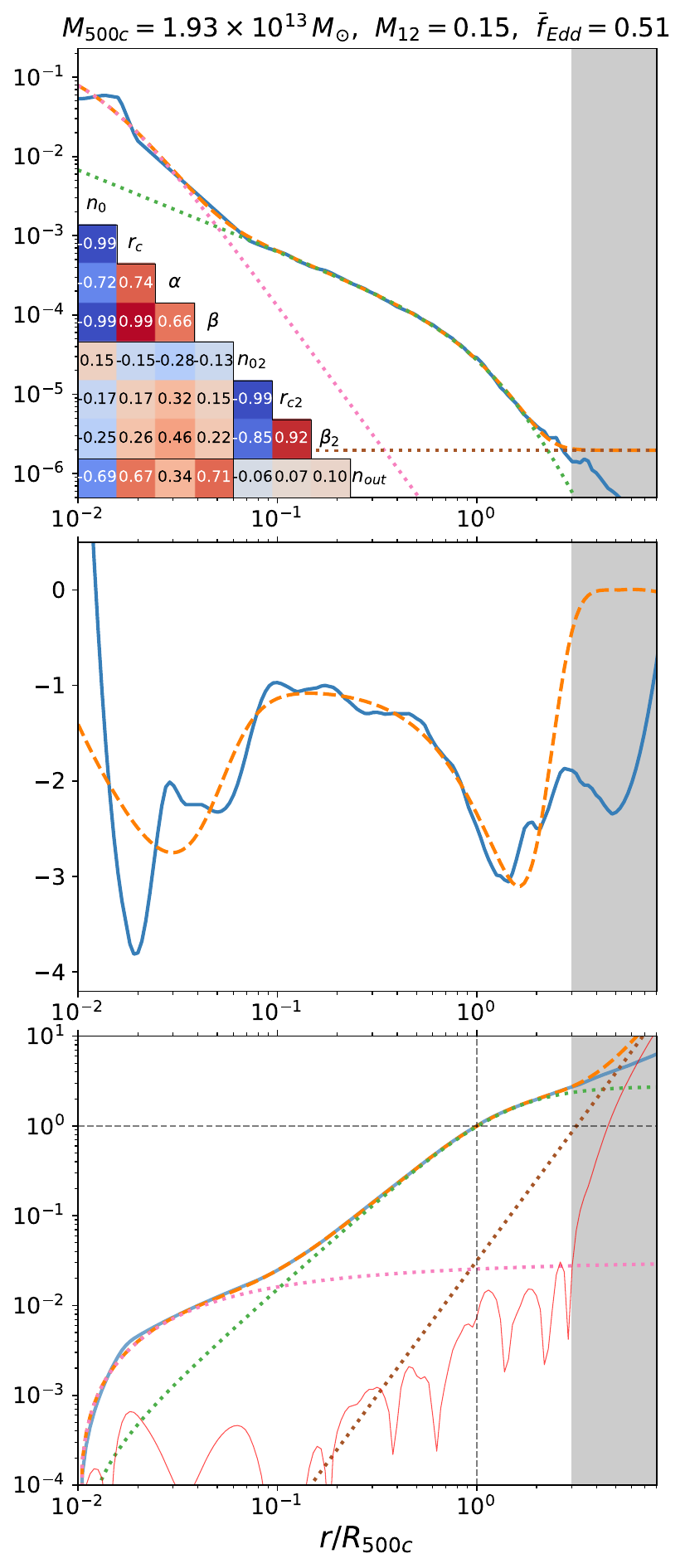}~
    \includegraphics[height=0.68\textwidth]{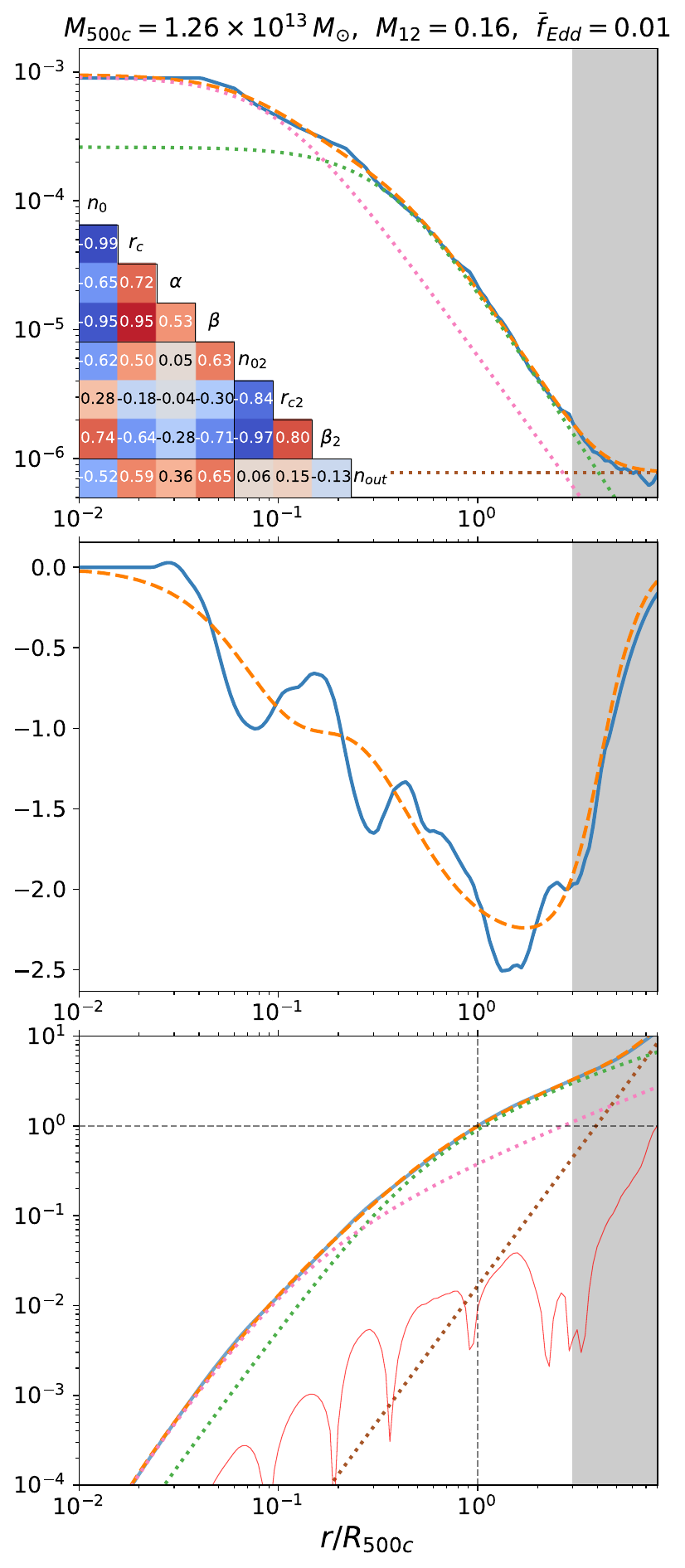}
    \caption{Examples showing the flexibility of the $n_e(r)$ fit for protoclusters respresentative of diverse positions in the $\vec{P}$-space. Each column refers to a different protocluster. Within each, the top panel shows the simulated profile (blue solid line), the best fit to Eq.~\ref{eq:8parameters_model} (orange dotted), and its contribution by the outer-$\beta$, the inner-$\beta$ and the constant terms (green, magenta and dark red dotted lines, respectively). The same legend is kept for the other panels, which show the logarithmic derivative of the profiles (middle panel) and the cumulative integral of $n_e(r)$ (bottom panel). The thin red line in the bottom panel represents the error in the integrated electron number, relative to the value at $R_\mathrm{500c}$. The bottom left corners of the top panels present the correlation matrix among the eight fit parameters. The profiles are shown in the $0.01 < r/R_\mathrm{500c} < 8$ radial range, but the fit is carried out only in the $0.01 < r/R_\mathrm{500c} < 3$ range. The shaded radial region ($r > 3 R_\mathrm{500c}$) is thus included for context, but not accounted for in the fit.}
    \label{fig:individual}
\end{figure*}

In Fig.~\ref{fig:individual} we exemplify the fitting capability of our $n_e(r)$ model in three protoclusters, spanning the extrema of the global parameter $\vec{P}$-space: the most massive object (with high $M_{12}$ and near-average $\bar f_\mathrm{Edd}$; left), one of the highest $\bar f_\mathrm{Edd}$ (with near-median $M_\mathrm{500c}$, slightly low $M_{12}$; middle) and one of the lowest $\bar f_\mathrm{Edd}$ (low $M_\mathrm{500c}$ and slightly low $M_{12}$) objects. The top panel of each column presents the profile directly extracted from the simulation data (blue solid line), together with the best-fitting model (orange dashed line) and the respective contributions from the external and internal $\beta$ components and the constant term (green, magenta and dark red dotted lines). The middle panels show the logarithmic derivative, $\mathrm{d} \log n_e / \mathrm{d} \log r$, of the actual and fitted profiles. The bottom panels display the cumulative integral of the profiles (proportional to gas mass in the case of constant ionisation fraction), normalised by its value at $R_\mathrm{500c}$, together with the contribution of each term.\footnote{Note that we model $n_e(r)^2$ as the sum of three components in quadrature, and thus the dashed lines do not add up to the total modelled $n_e(r)$.}

In the vast majority of cases (e.g. left and middle panels), the core term (magenta dotted lines) represents, as originally intended, the inner steepening at $r \lesssim 0.1 R_\mathrm{500c}$, while becoming irrelevant at outer radii. Although this term can be dominant in the central regions by over an order of magnitude, being restricted to small radii, its integrated contribution (magenta dotted lines in the bottom panels) is typically $\sim 10^{-3}-10^{-2}$ of the virial mass, similar to the results of \citet{Ettori_2000} in observed nearby clusters.

The external $\beta$ component (green dotted lines) has typical core radius around ${r_c \sim R_\mathrm{500c}}$, and may display a range of asymptotic behaviours at ${r \ll r_c}$: from near cores, especially in highly disturbed objects ($\alpha \sim 0$, left panel), to strong cusps in more relaxed systems ($\alpha > 1$, middle panel), as also commonly associated in local clusters \citep{Sanderson_2009, Valles-Perez_2026, Correa-Magnus_2026}. This component accounts for most of the ionised baryons outside $r \sim 0.1 R_\mathrm{500c}$ up to $r \sim (2-3) R_\mathrm{500c}$, where the profile flattens (see the second vertical panel) as the proto-ICM profile fades into the local background \citep{Angelinelli_2022, Li_2025}, captured in our fitting form by the $n_\mathrm{out}$ term.

The middle panels show how the non-trivial slope and curvature of the profiles are generally well-captured by the $n_e(r)$ model, closely reproducing the steepening of the profiles both towards $r \sim r_{c2}$ and $r > r_c$. At the upper limit of our fitting interval, $r \sim 3 R_\mathrm{500c}$, the fits tend to flatten more than the actual simulated profiles due to the progressively larger importance of the $n_\mathrm{out}$ term. It must be noted that $n_\mathrm{out}$ does not represent a physically-meaningful, average electron number density outside the protocluster.\footnote{That is to say, it does not measure any cosmic background baryon density (as it is derived exclusively from the profile within $r < 3 R_\mathrm{500c}$, i.e. most typically within the accretion shock). As a consistency check, we verified the values of $n_\mathrm{out}$ derived from the global fit are always above the cosmic baryon density (see the the shaded regions in Fig.~\ref{fig:individual}).} Consistently, outside the fitting interval (gray shaded region) the fit overpredicts the actual $n_e(r)$. The $n_\mathrm{out}$ term rather acts as an effective term to reproduce the flattening of the profile at large radii. The thin red line in the lower panel represents the error in the integrated electron number, relative to its value at $R_\mathrm{500c}$. This highlights that the individual fits typically reproduce the enclosed ionised gas mass to within a few percents of the value at $R_\mathrm{500c}$.

Finally, the bottom left corner of the top panel within each column represents the correlation matrix among parameters derived from the Hessian. As expected (e.g. \citealp{Neumann_1999, Santos_2010, Vladutescu_2025}), the parameters of each of the $\beta$ components (triangles enclosed by black lines) are strongly correlated among themselves, while the parameters corresponding to different components have generally lower correlations. A notable exception is the case where the inner steepening is very weak or absent (right column; typically in lower-mass and low-$\bar f_\mathrm{Edd}$ protoclusters, as discussed in \citetalias{Valles-Perez_2026_Magneticum}). In this case, there is clear degeneracy between the two components, driving these correlations high, and the best-fitting option tends to keep a relevant inner $\beta$ term to better describe small details in the curvature of the model. These high correlations preclude the potentially simpler methodological approach to individually fit the single objects to the model in Eq.~\ref{eq:8parameters_model} and then study the dependence of the fit parameters on the global properties $\vec{P}$, thus leading us to opt for the global fit described in Sect.~\ref{s:methods.model.parametrisation}.

\subsection{Global fit for the dependence of $n_e(r)$ on the global protocluster properties}
\label{s:results.global_parameters}

The resulting best parameters of the global fit, $\vec{\Theta}$, performed over the whole protocluster sample, to retrieve a functional form for the density profile conditioned by mass, dynamical state and core state, i.e. $n_e(r \, | \, M_\mathrm{500c}, \, M_{12}, \, \bar f_\mathrm{Edd})$, are listed in Table \ref{tab:globalfit_parameters}. The uncertainty in their determination is discussed in App. \ref{app:fitdetails.global_uncertainties}.

\begin{figure*}
    \centering
    \includegraphics[width=0.9\textwidth]{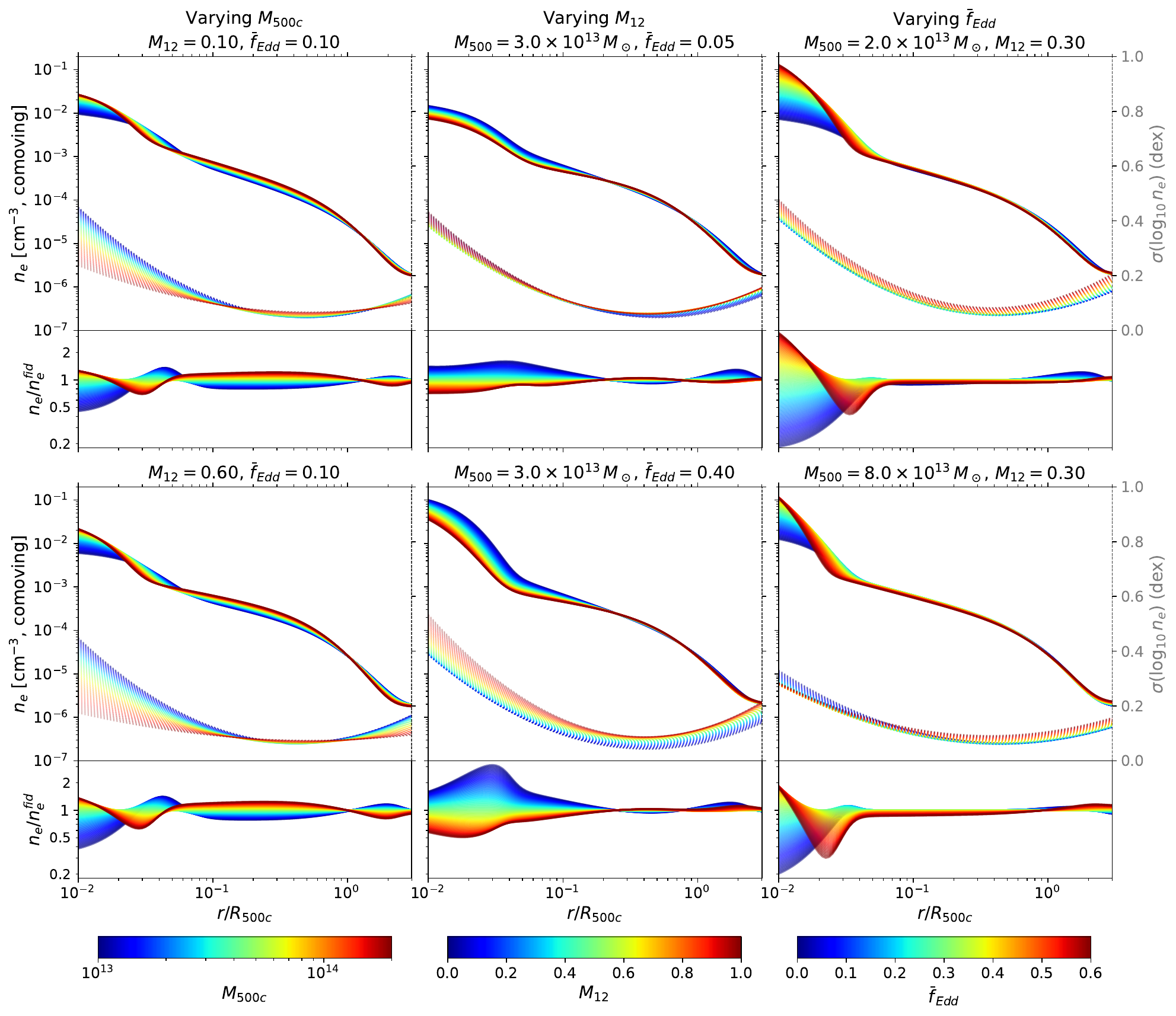}
    \caption{Trends of the global fit for the $n_e(r)$ profiles with $M_\mathrm{500c}$ (left column), $M_{12}$ (middle column), and $\bar f_\mathrm{Edd}$ (right column), at fix value of the other two parameters. The top and bottom rows differ in the value of one of these fix parameters. Within each plot, the top subpanel shows, with continuous coloured lines, the variation of the profiles with the parameter of interest. The bottom subpanel better highlights the trends by presenting the same profiles, normalised by the profile obtained with a representative value of the parameter of interest. The dotted lines in the top subpanels show, instead, the fitted logarithmic scatter, $\sigma(\log_{10} n_e)$, according to the right axes.}
    \label{fig:trends}
\end{figure*}

\begin{table*}[]
    \centering
    \caption{Best-fitting parameters for the global fit of the protocluster density profiles to Eqs. \ref{eq:8parameters_model}-\ref{eq:logparabola_error}.}
    \small
    \begin{tabular}{c||c|ccc|ccc|ccc}
& $\Theta_0$ & $\Theta_{M}$ & $\Theta_{D}$ & $\Theta_{F}$ & $\Theta_{MM}$ & $\Theta_{DD}$ & $\Theta_{FF}$ & $\Theta_{MD}$ & $\Theta_{MF}$ & $\Theta_{DF}$ \\ \hline
$\log_{10} n_0$ & $-4.896$ & $0.185$ & $0.699$ & $0.457$ & $-0.008$ & $-0.093$ & $-0.415$ & $-0.070$ & $-0.116$ & $-0.075$ \\
$\log_{10} x_c$ & $0.1553$ & $-0.0757$ & $-0.328$ & $-0.304$ & $0.0054$ & $0.0444$ & $0.225$ & $0.0398$ & $0.118$ & $0.051$ \\
$\alpha$ & $2.0756$ & $0.034$ & $-1.480$ & $0.253$ & $-0.100$ & $0.421$ & $-0.254$ & $-0.068$ & $-0.100$ & $-0.085$ \\
$\beta$ & $1.246$ & $0.123$ & $0.176$ & $0.250$ & $0.038$ & $-0.346$ & $-0.396$ & $0.122$ & $-0.165$ & $-0.165$ \\ \hline
$\log_{10} n_{02}$ & $-3.321$ & $0.530$ & $0.316$ & $2.576$ & $-0.298$ & $-0.038$ & $-0.223$ & $0.202$ & $0.083$ & $0.057$ \\
$\log_{10} x_{c2}$ & $-1.1819$ & $-0.328$ & $-0.197$ & $-0.252$ & $0.108$ & $0.019$ & $-0.489$ & $-0.034$ & $-0.044$ & $-0.403$ \\
$\beta_2$ & $2.243$ & $0.802$ & $-1.242$ & $0.704$ & $-0.081$ & $-0.139$ & $-0.081$ & $0.081$ & $0.070$ & $0.008$ \\ \hline
$\log_{10} n_\mathrm{out}$ & $-5.8370$ & $0.113$ & $0.143$ & $0.087$ & $-0.064$ & $-0.071$ & $-0.001$ & $-0.058$ & $0.089$ & $0.009$ \\ \hline\hline
$\sigma_0$ & $0.050$ & $-0.009$ & $0.053$ & $-0.094$ & $0.018$ & $-0.038$ & $0.167$ & $-0.016$ & $0.011$ & $0.096$ \\
$\sigma_1$ & $0.133$ & $0.025$ & $-0.040$ & $0.050$ & $-0.052$ & $0.066$ & $0.026$ & $-0.047$ & $-0.130$ & $0.091$ \\
$\log_{10} x_\sigma$ & $-0.2236$ & $-0.182$ & $-0.304$ & $-0.256$ & $0.137$ & $0.165$ & $0.169$ & $0.132$ & $-0.095$ & $0.156$ \\
    \end{tabular}
    \tablefoot{Each row corresponds to one of the model parameters for the density profile (Eq.~\ref{eq:8parameters_model}, first three blocks) or its uncertainty (Eq.~\ref{eq:logparabola_error}, bottom block). The different columns correspond to the coefficients in the quadratic expansion of the three global parameters $\vec{P}$, as stated in Eq.~\ref{eq:quadratic_form_parameters}. The different column blocks separate the independent, linear, quadratic and cross terms, respectively. The units for density are always comoving $\mathrm{cm}^{-3}$.}
    \label{tab:globalfit_parameters}
\end{table*}

Given that all three global properties have similar, $\mathcal{O}(1)$, magnitudes, the fit weights in Table \ref{tab:globalfit_parameters} allow us to qualitatively identify what properties bear the strongest influences on the $n_e(r)$ profiles. Dynamical state measured through $M_{12}$ notably impacts the inner slope of the outer component ($\alpha$; see the large negative value of $\Theta_{D}^{(\alpha)}$), as reviewed through particular examples in Sect.~\ref{s:results.individual}; while the fit reflects a clear connection of the core term ($\propto n_{02}$)  with $\bar f_\mathrm{Edd}$ (via the high $\Theta_\mathrm{F}^{(n_{02})}$ coefficient), as we reported from the non-parametric stacking of the profiles in \citetalias{Valles-Perez_2026_Magneticum}. 

To better describe the trends captured by our global fit, in Fig.~\ref{fig:trends} we present the variation that each protocluster property imprints on the profile, fixing the other two. In particular, each column varies one global property according to its colourscale ($M_\mathrm{500c}$, left; $M_{12}$, middle; $\bar f_\mathrm{Edd}$, right). The two rows within each column show these dependencies for two different values of one of the fixed parameters (the two rows in the left column differ by $M_{12}$; central column by $\bar f_\mathrm{Edd}$; right column by $M_\mathrm{500c}$), to display the cross dependencies that the model recovers. When a parameter is varied between the upper and lower rows, we adopt representative low and high values spanning most of its distribution; whereas fixed parameters are generally set to intermediate values, close to their medians. The dotted lines in the top subpanels, instead, show the intrinsic scatter around the profiles, as recovered by our global fit, using the same colour coding and according to the axes on the right. The effect of each parameter is better isolated in the bottom subpanel, where the same profiles are shown all normalised by the profile obtained with a representative value of the parameter of interest (the arithmetic mean of the colourbar extrema for $M_{12}$ and $\bar f_\mathrm{Edd}$; and the geometric mean in the case of $M_\mathrm{500c}$). 

\paragraph{Behaviour with $M_\mathrm{500c}$.}
The steepening due to the core term (i.e within $\sim 0.1 R_\mathrm{500c}$) moves inward and becomes stronger with increasing mass (blue to red in the first column plots).
The fit thus correctly captures our finding in \citetalias{Valles-Perez_2026_Magneticum} that this feature, being associated to the central SMBH, does not scale self-similarly. Additionally, with larger $M_\mathrm{500c}$, the scatter in the centre decreases (from $\sim 0.4 \, \mathrm{dex}$ to $\sim 0.2 \, \mathrm{dex}$); while, at intermediate radii ($0.1 \lesssim r/R_\mathrm{500c} \lesssim 1$), the normalisation on the profiles increases by up to $\sim 40\%$ between the lowest and highest values of $M_\mathrm{500c}$. Comparing with the lower panel, varying $M_{12}$ bears little impact on modifying these trends.

\paragraph{Behaviour with $M_{12}$.}
Potentially merging systems, with higher $M_{12}$, tend to see their outer $\beta$ component transition from steep cusps at $r \sim 0.1 R_\mathrm{500c}$ to flatter cores ($M_{12}$ increasing blue to red in the second column of Fig.~\ref{fig:trends}). 
The inner $\beta$ still steepens at $r < 0.1 R_\mathrm{500c}$ regardless of $M_{12}$, but its normalisation depends strongly on this measure of dynamical state, being higher by up to a factor $\gtrsim 2$ for relaxed systems compared to the most perturbed ones.
At higher $\bar f_\mathrm{Edd}$ values (lower panel), the difference between high-$M_{12}$ and low-$M_{12}$ is larger, as these systems have higher central densities and mergers are potentially more disruptive.
Also in these systems of higher $\bar f_\mathrm{Edd}$, potentially dominated by the central AGN, there is a clear monotonic increase of the scatter around the profiles with increasing dynamical disturbance (e.g. from $\sim0.35 \, \mathrm{dex}$ to $\sim 0.5 \, \mathrm{dex}$ in the centre; or from $\sim 0.05 \, \mathrm{dex}$ to $\sim 0.15 \, \mathrm{dex}$ at $\sim 0.5 R_\mathrm{500c}$); this trend being considerably weaker in systems with low $\bar f_\mathrm{Edd}$. At $r \sim 2 R_\mathrm{500c}$, disturbed systems with high $M_{12}$ also present steeper density profiles, similarly to what is found using other dynamical state indicators in low-$z$ groups and clusters of a similar mass range (e.g. \citealp{Valles-Perez_2026}), likely as a consequence of the fact that mergers push the accretion shock of these systems inwards. 

\paragraph{Behaviour with $\bar f_\mathrm{Edd}$.}
The third column shows that efficiently accreting central SMBHs are linked to central densities of the diffuse and ionised phase larger by up to an order of magnitude with respect to the low-$\bar f_\mathrm{Edd}$ counterparts. The behaviour further outside (at around $[0.02-0.05] R_\mathrm{500c}$) is non-monotonic with $\bar f_\mathrm{Edd}$, as more intense SMBH accretion associates to a much steeper density increase towards the centre. Because $\bar f_\mathrm{Edd}$ is estimated as an average over hundreds of $\mathrm{Myr}$, rather than being an instantaneous value, this points to a link between the gas distribution on scales of tens of kpc and the sustained fuelling of the central SMBH. This could hint at the possible presence of strong cooling flows \citep[as suggested by deep \textsc{Chandra} observations of the Spiderweb and MQN01 protoclusters;][]{Lepore_2024, Travascio_2025}. However, confirming this would require a dedicated analysis of the cooling times, thermodynamic state and morphology of the cold gas, which we defer to future work.
The comparison of the upper and lower panels also highlights the non-self-similar scaling of this effect, whereby more massive clusters exhibit the effect of $\bar f_\mathrm{Edd}$ at smaller normalised radii. 
Also its effect on the intrinsic scatter is non-trivial: at low masses (upper panel), high $\bar f_\mathrm{Edd}$ implies overall higher normalisation for the scatter; while in high-mass protoclusters, which already have a cuspy proto-ICM density profile, the trend in the centre tends to reverse. This might be explained by the fact that, at low masses, SMBHs affect a larger proportion of the protoclusters' volume, perturbing the system and increasing the scatter; whereas, at high $M_\mathrm{500c}$, their influence is more confined to an already very dense core, where AGN feedback may offset cooling and consequently homogenize the azimuthal distribution, but without significantly altering the underlying density distribution.

We find an overall agreement with the results from \citetalias{Valles-Perez_2026_Magneticum}, despite the fundamentally different approach to extract the trends: in \citetalias{Valles-Perez_2026_Magneticum}, we stacked the profiles in bins of a given global property (thus, effectively marginalising over the distribution of the other two properties in $\vec{P}$, and thus accounting for their correlations). Instead, here we isolate the dependence on each parameter by fixing the other two and varying only the parameter of interest. For a consistency check of our model with the results of \citetalias{Valles-Perez_2026_Magneticum}, we refer the reader to App. \ref{app:furthervalidation.reproduce_paperI}.

\subsection{Fit residuals, variable importance and irreducible scatter}
\label{s:results.uncertainty}

Having discussed the trends predicted by our global model, we now further validate it by studying the residuals, the irreducible scatter around the model and the contribution of each of the global properties to tighten the constraints on $n_e(r)$. 

\begin{figure}
    \centering
    \includegraphics[width=0.9\linewidth]{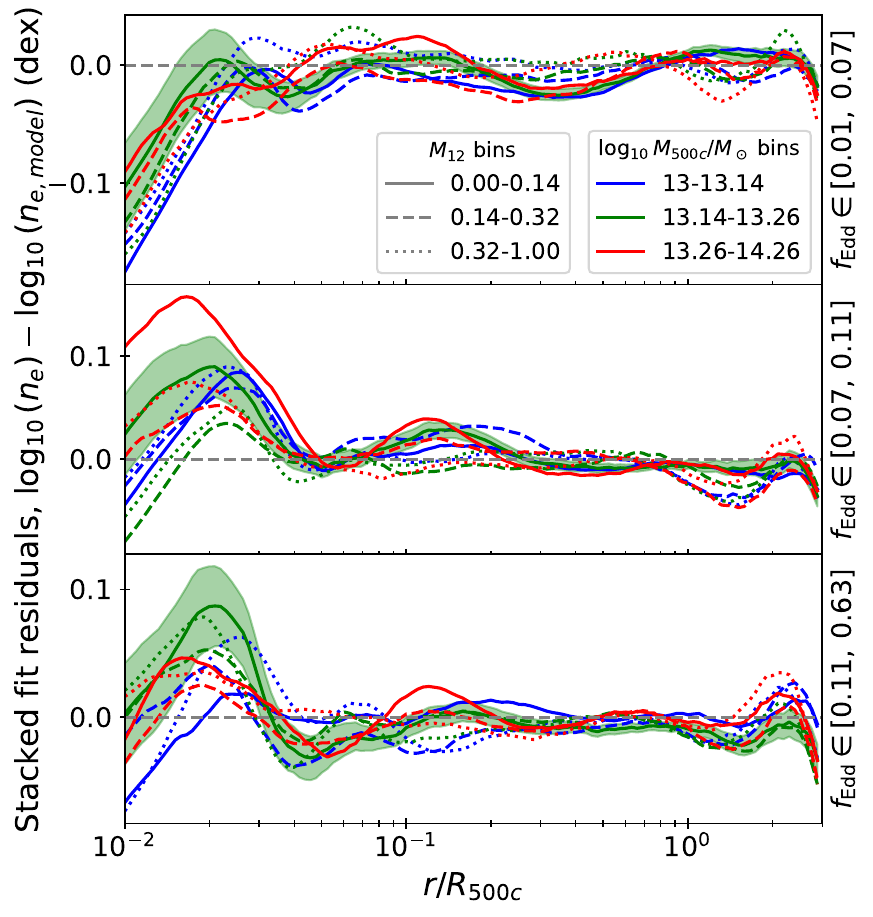}
    \caption{Average residuals of the electron number density profiles with respect to the profiles predicted by the global fit, $\log_{10} n_e - \log_{10} n_e^\mathrm{model}$. The whole protocluster sample is divided in $3^3$ groups according to $M_\mathrm{500c}$ (colour), $M_{12}$ (linestyle) and $\bar f_\mathrm{Edd}$ (three vertical panels). The shaded region around the green solid curve represents the uncertainty in this quantity, estimated through bootstrap resampling.}
    \label{fig:residuals}
\end{figure}

In particular, in Fig.~\ref{fig:residuals} we study the structure of the residuals of the profiles extracted from the simulation with respect to the ones predicted by the model for their value of the global properties $\vec{P}$, to detect any possible systematic biases of the global fit. To do so, we split the whole sample of protoclusters in $3^3$ subsamples, according to the terciles in each of the properties $\vec{P}$, ensuring comparable statistics in every bin (the smallest and largest groups contain, respectively, 109 and 175 objects). The average residual within each class, $\langle \log_{10} n_e - \log_{10} n_e^\mathrm{model} \rangle_\mathrm{class}$, is shown in each panel of Fig.~\ref{fig:residuals} according to their $\bar f_\mathrm{Edd}$, while colours encode $M_\mathrm{500c}$ and linestyles represent $M_{12}$.

The largest systematic trends of the residuals are found in the central regions, $r \lesssim 0.05 R_\mathrm{500c}$. There, on average, the model overestimates the simulated electron densities by $\sim 0.1 \, \mathrm{dex}$ ($\sim 25\%$) for low $\bar f_\mathrm{Edd}$, while these residuals tend to decrease in magnitude when the central SMBH experiences stronger accretion. Similarly, systems with higher halo mass tend to have their central densities slightly underestimated by the model, when compared to lower halo masses. Outside $\sim 0.1 R_\mathrm{500c}$, the average residuals are small ($\lesssim 0.03 \, \mathrm{dex}$) and we do not find strong systematic trends that cannot be captured by our parametrisation.

The residual trends primarily reflect the difficulty of a smooth, global model in fully capturing the most extreme variations within the sample (further discussed in App. \ref{app:furthervalidation.reproduce_paperI}). In particular, the fit mildly compresses the dynamic range of the central densities, slightly underestimating the highest-$n_e$ systems, while overestimating the lowest-$n_e$ ones.
However, these systematic offsets remain considerably smaller than the irreducible scatter at all radii (e.g., the biases in the centre are $\sim 0.1 \, \mathrm{dex}$, while the central scatter is $\sim [0.2-0.4] \, \mathrm{dex}$). Further validation on the estimation of the scatter can be found in App. \ref{app:furthervalidation.sigma}. Furthermore, being restricted to the innermost regions, their impact on integrated quantities is minor (see also App. \ref{app:furthervalidation.error_included}).

\begin{figure}
    \centering
    \includegraphics[width=0.9\linewidth]{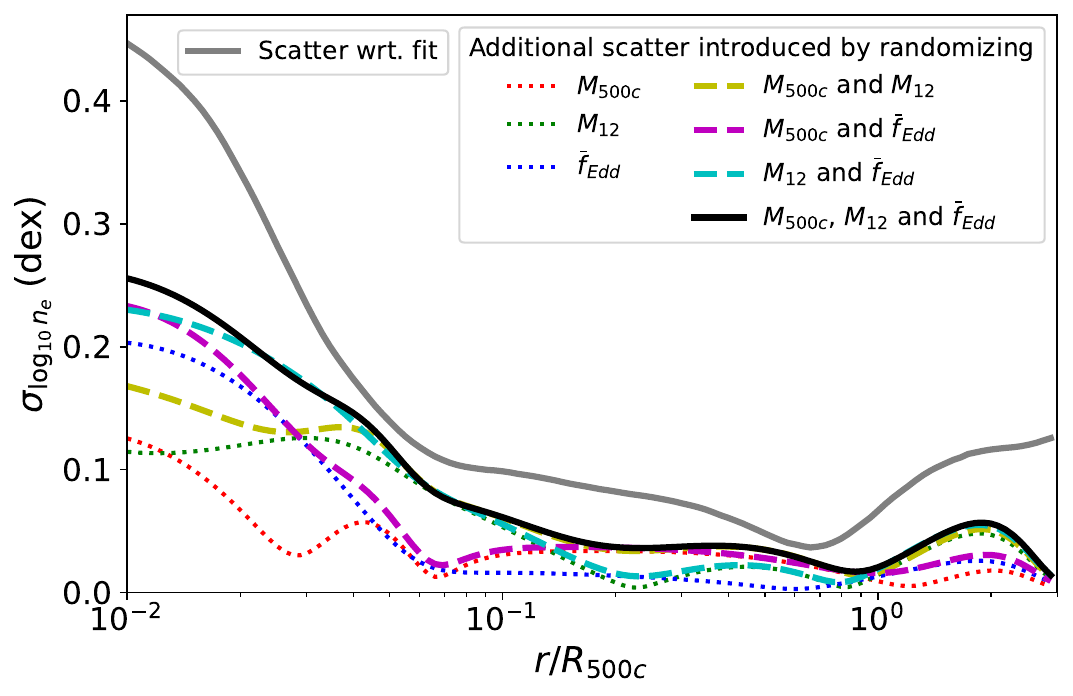}
    \caption{Additional scatter from the model on $\log_{10} n_e$ introduced when one (dotted lines), two (dashed lines) or the three (solid black line) global properties are unknown. Each of these lines represents the standard deviation of the residuals of the model evaluated by randomizing the properties in question with respect to the model considering the three global properties. The solid grey line represents the irreducible scatter of the fit, for reference.}
    \label{fig:varimportance}
\end{figure}

Finally, we assess the relative constraining power of each of the global properties $\vec{P}$ on the electron densities across the full radial range. To do so, we quantify the additional scatter induced when removing the information encoded in one, two or all three properties (that is, we perform a permutation variable importance measure analysis, e.g. \citealp{Breiman_2001, Wei_2015}). Specifically, for a given subset $S$ of the properties in $\vec{P}$, we replace their values with random draws from their corresponding marginal distributions, while keeping the remaining properties unaltered. We then compute the residuals between the profiles predicted by the correct unshuffled model, and those obtained after the randomization procedure. The induced scatter, at each radius, is quantified as the standard deviation of these residuals,
\begin{equation}
    \sigma_{\log_{10} n_e}^{(S)} = \mathrm{std} \left[ \log_{10} n_e^\mathrm{model}(r \,|\, \vec{P}) - \log_{10} n_e^\mathrm{model}(r \,|\, \vec{{P_S}'}) \right]
\end{equation}
\noindent where $\mathrm{std} \,[\,\cdot\,] $ represents the standard deviation over the protocluster population and the subset $S$ of global properties in $\vec{{P_S}'}$ has been replaced by random draws from their corresponding marginal distributions $p(P_i)$,
\begin{equation}
    \vec{{P_S}'} = \begin{cases}
    P_i^\mathrm{rand} \sim p(P_i) & \text{if } i \in S \\
    P_i & \text{otherwise}
    \end{cases}.
\end{equation}

The results are shown in Fig.~\ref{fig:varimportance}, where red, green and blue dotted lines show the scatter produced by randomising $M_\mathrm{500c}$, $M_{12}$ and $\bar f_\mathrm{Edd}$, respectively. Dashed lines refer to the randomisation of pairs of variables, while the solid black line corresponds to randomising all three global properties. The grey solid line is the total irreducible scatter around the fit, which is included for reference.  That is to say, the grey solid line represents the irreducible scatter around the model, even when the three global properties are fully known. The other lines represent the additional scatter, to be added to the irreducible one, arising from the lack of knowledge of these quantities.

In the innermost regions ($r \lesssim 0.03 R_\mathrm{500c}$), the dominant constraining property is $\bar f_\mathrm{Edd}$, producing an additional scatter of $\sim 0.2 \, \mathrm{dex}$ when randomized; while the inclusion of the other two properties only marginally improves the constraining power. The importance of $\bar f_\mathrm{Edd}$ falls quickly at larger radii, where $M_{12}$ (${0.03 \lesssim r/R_\mathrm{500c} \lesssim 0.15}$) and $M_\mathrm{500c}$ ($0.15 \lesssim r/R_\mathrm{500c} \lesssim 1$) dominate the constraints (i.e. produce the largest scatter when randomized). Outside $R_\mathrm{500c}$, dynamical state is the most relevant contribution, in agreement with the steeper profiles associated with larger $M_{12}$ in the central column of Fig.~\ref{fig:trends} and in line with the findings of \citet{Valles-Perez_2026} for $z=0$ clusters. 

Overall, the inclusion of information about dynamical state and AGN accretion rate (inside $0.15 R_\mathrm{500c}$) or mass and dynamical state (outside this radius) can account for additional uncertainties with magnitudes over $50 \%$ that of the irreducible scatter. These trends are consistent with the variance decomposition analysis performed in \citetalias{Valles-Perez_2026_Magneticum} (its figure 8), which highlighted similar trends for the predictive power of each of the global protocluster quantities without assuming any parametric model.

\subsection{Further considerations}
\label{s:results.other}

In this section, we discuss some further aspects relevant to the application and interpretation of the density model calibrated and presented above. Particularly, in Sect.~\ref{s:results.other.gaussianmixture} we parametrize the probability distribution in the $\vec{P}$-space, while in Sect.~\ref{s:results.other.offsets} we discuss the distribution and the effect of the offsets among definitions of the protocluster centre.

\subsubsection{Probability distribution of the global properties and marginalisation}
\label{s:results.other.gaussianmixture}

The model presented and validated in the previous sections offers a continuous parametrisation of the non-linear behaviour of $n_e(r)$ with the global properties encoded in the vector $\vec{P}$ (mass, dynamical state, and intensity of accretion onto the central SMBH). In some observed systems, some of these quantities may carry large uncertainties or be unknown. In this section, we provide a parametric fit to the probability density function in the $\vec{P}$-space, and show how it can be used to marginalize over some parameters to estimate the profiles and the associated uncertainty when some protocluster properties are not fully known.

\begin{figure}
    \centering
    \includegraphics[width=1.\linewidth]{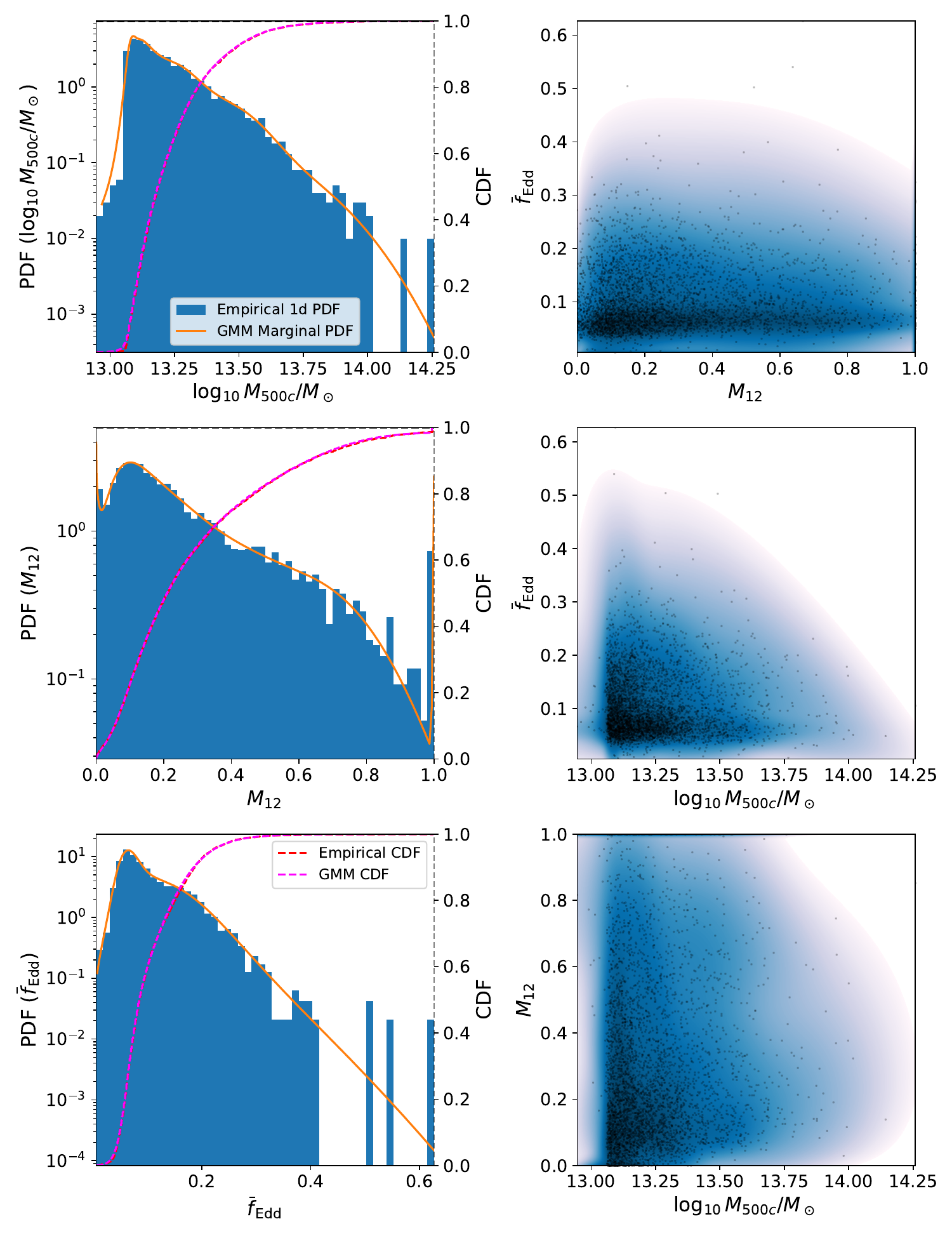}
    \caption{Distribution of global properties of our protocluster sample, and the GMM fit to the population. The left column shows the marginal one-dimensional distributions of $\log_{10} M_\mathrm{500c}$, $M_{12}$ and $\bar f_\mathrm{Edd}$. Blue histograms correspond to our simulated samples, while the orange line represents the GMM fit. The red and magenta lines represent, respectively, the cummulative distribution of the samples and that predicted by the GMM, according to the axes on the right. The right column shows the bivariate distributions of the samples (scatter plot) and predicted by the GMM model (the darker, the higher the density).}
    \label{fig:gmm}
\end{figure}

Aiming to provide a simple, analytically tractable model for the probability density distribution, we adopted a Gaussian mixture model (GMM; \citealp{Dempster_1977}), which represents the density distribution in a transformed parameter space $\vec{Q}$ space as a sum of Gaussian components. To reduce the skewness of the distributions, we defined the transformed variables $\vec{Q} \equiv (X, \, Y, \, Z) = (P_1, \, \sqrt{P_2}, \, \sqrt{P_3})$, and model their joint distribution function using a GMM,
\begin{equation}
    p(\vec{Q}) = \sum_{k=1}^{N_G} w_k \mathcal{N}(\vec{Q} \, | \, \vec{\mu}_k, \vec{\Sigma}_k),
    \label{eq:gmm}
\end{equation}
\noindent where $N_G$ is the number of Gaussian components, $w_k$ is the weight of the $k$-th component, while $\vec{\mu}_k$ and $\vec{\Sigma}_k$ are its mean vector and covariance matrix. The corresponding probability density in the original space, $\vec{P}$, is obtained through the appropriate Jacobian transformation (see App. \ref{app:fitdetails.GMM} for the explicit expressions). At fixed $N_G$, we determined these quantities using the standard expectation-maximization algorithm implemented in \textsc{SciKit-Learn} \citep{scikit-learn}. We chose the number of components by minimizing the Akaike information criterion \citep{Akaike_1974}, yielding $N_G=20$. 

The resulting weights $w_k$, as well as the $\vec{\mu}_k$ and $\vec{\Sigma}_k$ of each component, are reported in Table \ref{tab:gmm_fitparameters}. Complementarily, in Fig.~\ref{fig:gmm} we show, in the left column, the marginal probability distribution of the three global properties in our protocluster sample (blue histogram), together with the one recovered by the GMM (orange line). The almost overlapping red and magenta dashed lines, referred to the right axes, represent the cumulative density function of the data and the GMM distribution, respectively. The Kolmogorov-Smirnov statistic for the $\log_{10} M_\mathrm{500c}/M_\odot$, $M_{12}$ and $\bar f_\mathrm{Edd}$ distributions are $D_\mathrm{KS} = 0.0197, \, 0.0133 \text{, and } 0.0101$ (${p\mathrm{-values}}$ $0.10$, $0.50$, and $0.82$), respectively, indicating that the empirical and fitted distributions are statistically consistent. The right column panels show the bivariate distributions, where dots correspond to our sample and the background colour encodes the GMM density in logarithmic scale, showing that the GMM successfully captures the non-trivial multivariate structure of the data.

Using this parametrisation of the distribution of the protoclusters in the $\vec{P}$-space, uncertainties in the global properties can be propagated into the inferred $n_e(r \,|\, \vec{P})$ profiles. This requires generating Monte Carlo realisations $\left\{\vec{P}_i \right\}$ consistent with the imposed constraints or priors on the global properties, and effectively marginalising over the unknown variables via sampling. To this end, the GMM parametrisation allows us to easily sample the $\vec{P}$-space in several situations:

\begin{itemize}
    \item Sampling unconditionally: without constraints on any variable, sampling from a GMM implies choosing the Gaussian component (with a probability according to its weight) and sampling from the corresponding multivariate Gaussian.
    \item Sampling conditionally: if one or more parameters ($\vec{u}$) are fixed, the remaining ones ($\vec{v}$) are sampled from $p(\vec{v} \,|\, \vec{u})$, which is a multivariate Gaussian with their mean and covariance given by the conditional multivariate normal distribution \citep[see the equations for $\vec{\mu}_{\vec{v} | \vec{u}}$ and $\vec{\Sigma}_{\vec{v} | \vec{u}}$ in, e.g.,][]{Anderson_2003}.
    \item Hybrid sampling: an arbitrary probability density function can be imposed for a subset of parameters (e.g., halo mass is known up to some error, which follows a Gaussian distribution), while the remaining quantities are sampled from the corresponding conditional GMM.
\end{itemize}

This framework allows to propagate the uncertainties on the global properties into the radial profile, generating an ensemble of $\left\{ n_e(r \,|\, \vec{P_i}) \right\}$ from which the most likely profiles and the scatter associated to the uncertainties can be obtained.

\subsubsection{Centre offsets}
\label{s:results.other.offsets}

Throughout this work, we have centred the profiles on the DM density peak, determined from larger to smaller scales to prevent it from being biased towards nearby substructures \citep{Valles-Perez_2022}, as we found that this definition yields a more spherically symmetric distribution up to $\sim R_\mathrm{500c}$ than other choices (the BCG, the gas density peak; see also appendix A in \citetalias{Valles-Perez_2026_Magneticum}). The offsets between these centres in $z \approx 0$ clusters typically range $(1 - 10)\%$ of $R_\mathrm{500c}$ (\citealp{Cui_2016, Seppi_2023}; although significantly smaller values can be found in samples selected for strong cool-core signatures, \citealp{Ubertosi_2025}), and its magnitude correlates positively with dynamical disturbance.  
In the realm of protoclusters, high offsets ($\sim 50 \, \mathrm{kpc} \sim 0.2 R_\mathrm{500c}$) have also been reported between the central AGN and the SZ centroid \citep{DiMascolo_2023} and, albeit smaller, also for the X-ray emission \citep{Lepore_2024}.
However, in observed systems lacking detections of their diffuse gas, the BCG remains the most plausible proxy for the centre of the system. It is thus important to characterise these offsets and to build their effects into the density models.

\begin{figure}
    \centering
    \includegraphics[width=0.7\linewidth]{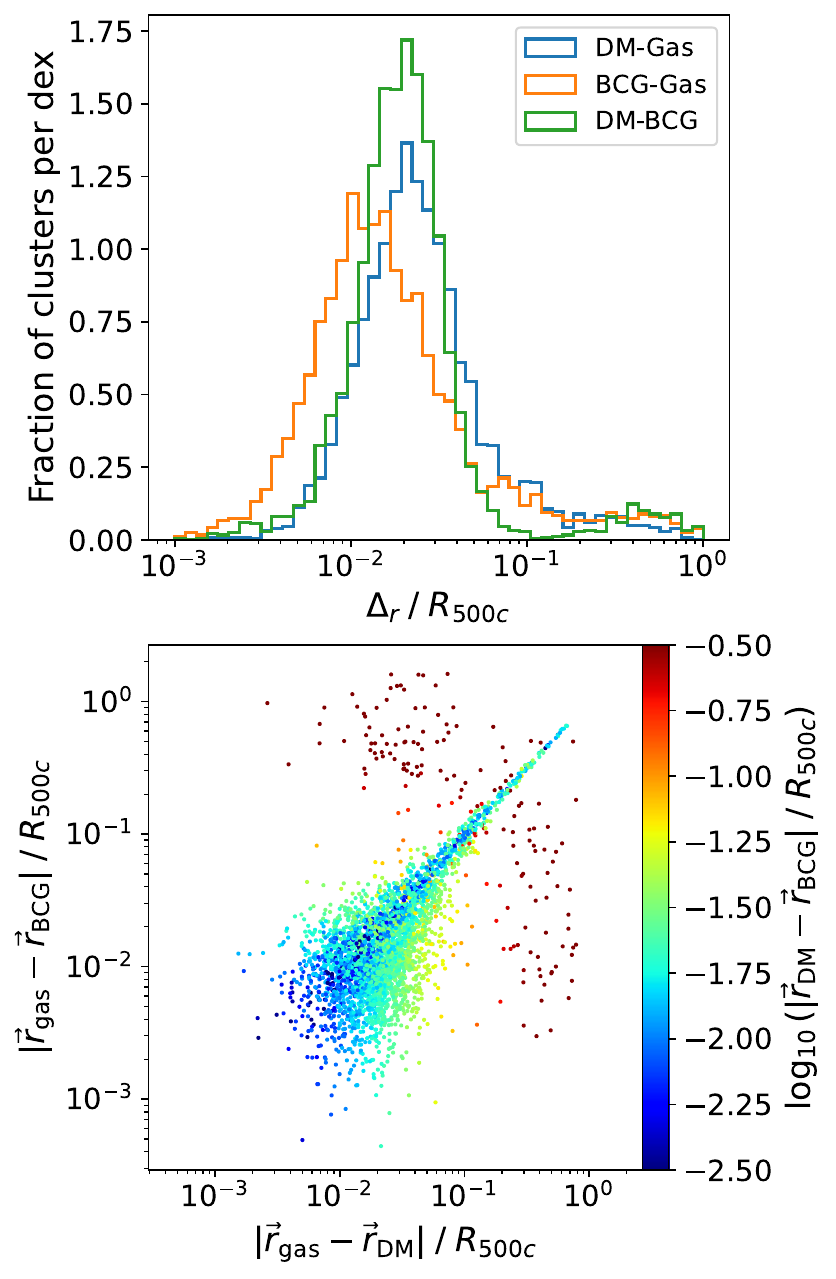}
    \caption{Characterisation of the centre offset in our protocluster sample. \textit{Top:} distribution of the offsets between DM and gas density peaks (blue), BCG and gas (orange) and DM and BCG (green). \textit{Bottom:} Joint distribution of gas-DM and gas-BCG centre offsets, coloured by the DM-BCG offset, to highlight the correlations between them.}
    \label{fig:centre_offsets}
\end{figure}

\begin{table*}
    \centering 
    \small
    \caption{Best-fitting parameters for the fit of the distribution of centre offsets to a log-normal distribution, as a function of the global properties.}
    \begin{tabular}{c||c|ccc|ccc|ccc}
& $\Theta_0$ & $\Theta_{M}$ & $\Theta_{D}$ & $\Theta_{F}$ & $\Theta_{MM}$ & $\Theta_{DD}$ & $\Theta_{FF}$ & $\Theta_{MD}$ & $\Theta_{MF}$ & $\Theta_{DF}$ \\ \hline
$\mu (\log_{10} \Delta_r)$ & $-1.613$ & $-0.363$ & $-0.259$ & $-0.072$ & $0.284$ & $0.815$ & $-0.022$ & $-0.259$ & $-0.176$ & $0.220$ \\
$\sigma (\log_{10} \Delta_r)$ & $0.326$ & $0.176$ & $0.029$ & $-0.410$ & $-0.082$ & $0.454$ & $0.069$ & $-0.104$ & $-0.174$ & $0.285$
    \end{tabular}
    \tablefoot{The same conventions in the notes of Table \ref{tab:globalfit_parameters} apply.}
    \label{tab:centre_offsets}
\end{table*}

In the top panel of Fig.~\ref{fig:centre_offsets}, we show the distribution of the offsets between the DM density peak, gas density peak and BCG. Offsets are nearly log-normally distributed, peaking at ${\sim (0.01-0.02) R_\mathrm{500c}}$, with long right tails representing a small fraction of very disturbed systems, typically resulting from recent major mergers. The correlation between the three centre offsets can be analysed from the bottom panel of the same figure, where we show as a scatter plot the gas-to-BCG and gas-to-DM offsets, colour-coded by the DM-to-BCG one. The offsets are generally correlated, but this correlation cannot be attributed to one of the offsets being negligible (which would effectively imply the other two offsets are similar). Instead, the three offsets remain simultaneously relevant, indicating that the three centres typically form a non-degenerate, triangle-like configuration.

This fact imposes an additional uncertainty on the profiles. As shown by \citet[][their appendix C]{Valles-Perez_2026}, an offset of $\Delta r$ out of a cuspy, spherically symmetric profile generates a flat core on a scale of $\sim 2 \Delta r$. Therefore, for applications where it might not be possible to assume that the chosen centre corresponds to the centre of spherical symmetry of the gaseous component, it is useful to have a parametrisation of the distribution of centre offsets.

To do so, we performed a fit of the distribution of the normalised offsets between our profile centres and the BCG location, $\Delta_r \equiv \Delta r / R_\mathrm{500c}$, to a lognormal distribution, where, similarly to the fits described in Sect.~\ref{s:methods.model.fitting}, we allow both the $\mu(\log_{10} \Delta_r)$ and the $\sigma(\log_{10} \Delta_r)$ to depend on the three global properties as in Eq.~\ref{eq:quadratic_form_parameters}. The fit is performed by running the DE algorithm until the maximum population scatter around the 20 resulting parameters is below $0.01$, and then refining the best solution with the BFGS algorithm.

The resulting parameters are given in Table \ref{tab:centre_offsets}, while their Hessian-derived errors are specified in Table \ref{tab:centreoffset_parameters_hessianerrors}. As general trends, the centre offset tends to decrease with increasing $M_\mathrm{500c}$ and $\bar f_\mathrm{Edd}$, which is consistent with the fact that we have found these systems to also display higher central gas densities (thus, a more prominently-defined centre). Similarly, more disturbed protoclusters (higher $M_{12}$) associate with an increased centre offset. The resulting trends for $\Delta_r(\log_{10} M_\mathrm{500c}, \, M_{12}, \, \bar f_\mathrm{Edd})$ are also represented graphically and discussed in App. \ref{app:centre_offsets}.

The characterisation of these centre offsets is fundamental for recovering accurate central densities for analyses using the BCG as the centre of the system. Assuming the electron density profile is spherically symmetric around our fiducial centre, we can use the inferred value of $\Delta_r$ from the parameters in Table \ref{tab:centre_offsets} to derive the spherically-averaged density profile around the displaced centre, as
\begin{equation}
    \tilde f(r) \big|_{\Delta_r} = \frac{1}{2 r (\Delta_r R_\mathrm{500c})} \int \limits_{|r - \Delta_r R_\mathrm{500c}|}^{r + \Delta_r R_\mathrm{500c}}  s f(s) \mathrm{d}s.
    \label{eq:profile_with_offset}
\end{equation}

In App. \ref{app:centre_offsets}, we also show the same trends reported in Fig.~\ref{fig:trends}, but accounting for the effects of these offsets; i.e., the trends that would be seen when considering radial profiles from the BCG, instead of the DM density peak.

\section{Dicussion and conclusions}
\label{s:conclusions}

In this manuscript, we develop and present a parametric model aimed at providing predictions on the ionised gas density profile, $n_e(r)$, of protocluster cores at $z \simeq 2$. The model assumes a modified double-$\beta$ radial dependence, where each parameter depends up to quadratic terms on three global properties: namely, the protocluster halo mass, $M_\mathrm{500c}$, the stellar mass ratio between the first satellite and the BCG, $M_{12}$, and the averaged Eddington ratio of the central SMBH, $\bar f_\mathrm{Edd}$.

The key aspects of our results can be summarised as follows:

\begin{enumerate}
    \item The modified double-$\beta$ form assumed for the density profiles (Eq.~\ref{eq:8parameters_model}), as a simplification of the \citet{Vikhlinin_2006} profile, provides an excellent fit to the individual protoclusters, being capable of capturing the steepening inside $r \lesssim 0.1 R_\mathrm{500c}$, as well as the overall curvature of the profile, with errors on the enclosed mass generally below $\sim 1\%$ of the value at $R_\mathrm{500c}$.
    \item The global fit to the whole sample of protoclusters successfully retrieves the continuous trends of the profiles with these three global properties, being able to reproduce the marginalised trends that we reported in \citetalias{Valles-Perez_2026_Magneticum}.
    \begin{itemize}
        \item More massive protoclusters have higher densities both at $r \sim 0.01 R_\mathrm{500c}$ and at intermediate radii, $0.1 \lesssim r/R_\mathrm{500c} \lesssim 1$, than their less massive counterparts.
        \item More disturbed protoclusters (larger $M_{12}$) have lower densities in $r / R_\mathrm{500c} \lesssim 0.2$, and higher desnities outside this radius, than relaxed systems.
        \item Protoclusters with strongly accreting central SMBHs tend to have central densities (inside $r / R_\mathrm{500c} \lesssim 0.05$) higher by up to a factor of 10, compared to systems with low $\bar f_\mathrm{Edd}$.
    \end{itemize}
    \item The systematic biases of the fit are generally small, typically in the order of $\sim 0.01 \, \mathrm{dex}$ outside $r \sim 0.05 R_\mathrm{500c}$. In the innermost regions, the systematic departures can reach values around $\sim 0.1 \, \mathrm{dex}$, as the model cannot reproduce some of the most extreme variations in the sample.
    \item The intrinsic scatter around the model, which can be interpreted as the random uncertainty associated to model predictions on $n_e(r)$, is generally small in the intermediate regions ($r/R_\mathrm{500c} \in [0.1, 1]$, $\sigma_{\log_{10} n_e} \sim [0.05 -\, 0.1] \, \mathrm{dex}$), while it increases up to $\sim 0.4 \, \mathrm{dex}$ in the centre ($r \sim 0.01 R_\mathrm{500c}$).
    \item We parametrize the distribution of protoclusters in the space of global properties $\vec{P}$ with a Gaussian mixture model. This allows to evaluate the model $n_e(r)$ even when some of the properties in $\vec{P}$ are unknown, they have uncertainties, or are constrained by a custom probability density function.
    \item We also model the offsets between the BCG (as a plausible centre motivated by optical observations) and the centre of the profiles studied in this work, allowing to predict the expected proto-ICM $n_e(r)$ models around the location of the BCG.
\end{enumerate}

Overall, the framework described here provides relatively tight constraints on the proto-ICM densities at $z \simeq 2$ in the radial region $r \gtrsim 0.1 R_\mathrm{500c}$, while a large intrinsic scatter is predicted by the model in the innermost regions ($r \lesssim 0.05 R_\mathrm{500c}$). These central regions are, additionally, the ones more susceptible to additional uncertainties associated to the choice of AGN feedback models (see, e.g., \citealp{Barai_2016}). Future work will be required to assess the possible modifications of these predictions under varying simulation models. Nevertheless, these regions amount to a small ($\sim 1 \%$) fraction of the virial mass. Outside $r \sim 0.1 R_\mathrm{500c}$, and even more at $r \gtrsim (0.3-0.5) R_\mathrm{500c}$, where most of the protocluster mass resides (see e.g. the bottom panels in Fig.~\ref{fig:individual}), and our predictions are much more tightly constrained, the influence of feedback (and thus the variation among models) is also expected to be much more modest.

Another important aspect to discuss concerns the redshift range of applicability of the model. Throughout this work, as well as in the reported fit parameters, we use comoving gas densities as a purely conventional choice.\footnote{This bears no influence on our results, as we work at a single redshift and, thus, using either comoving or physical densities corresponds to a normalisation factor.} These can be converted to physical densities through the usual $n_e^\mathrm{phys} = n_e^\mathrm{com} (1+z)^3$ factor. This allows the results at $z \simeq 2$ to be extrapolated to reasonably nearby redshifts, under the assumption of approximate self-similar evolution of the comoving ICM density structure (as reported by, e.g., \citealp{Lau_2015, Mostoghiu_2019}, who find only mild deviation from the self-similar evolution within $\sim 2 R_\mathrm{200c}$). In future work, we will extend the model by explicitly calibrating the redshift evolution of the comoving profiles, thus enabling predictions over a broader range of redshifts ($1 \lesssim z \lesssim 4$) and capturing the departures from this pure self-similar evolution.

It is finally worth emphasizing that, to facilitate the use of the model, we provide a dedicated \textsc{Python} module (\textsc{PrIDe}; see App.~\ref{app:python}) implementing the full framework in a flexible and modular way. This includes the direct evaluation of the model predictions, the treatment of centre offsets, and  the sampling of the global parameter space $\vec{P}$. It also allows the marginalisation over unknown parameters, or the inclusion of priors or partially unknown parameters (see App.~\ref{app:python} for examples). This enables a simple integration of this model into a range of analyses.

\begin{acknowledgements}
We warmly thank the anonymous referee for their constructive feedback to improve our manuscript.
DVP and AB acknowledge support from the ERC CoG $\vec{B}$ELOVED, GA n. 101169773.
KD acknowledges support by the COMPLEX project from the European Research Council (ERC) under the European Union’s Horizon 2020 research and innovation program grant agreement ERC-2019-AdG 882679.
The calculations for the hydrodynamical simulations were carried out at the Leibniz Supercomputer Center (LRZ) under the project pr83li (Magneticum). 
\end{acknowledgements}
\bibliographystyle{aa} 
\bibliography{protoclusters-2}

@ARTICLE{Akaike_1974,
  author={Akaike, H.},
  journal={IEEE Transactions on Automatic Control}, 
  title={A new look at the statistical model identification}, 
  year={1974},
  volume={19},
  number={6},
  pages={716-723},
  doi={10.1109/TAC.1974.1100705}
  }

@book{Anderson_2003,
  title={An Introduction to Multivariate Statistical Analysis},
  author={Anderson, T.W.},
  isbn={9780471360919},
  lccn={20234317},
  series={Wiley Series in Probability and Statistics},
  url={https://books.google.it/books?id=Cmm9QgAACAAJ},
  year={2003},
  publisher={Wiley}
}

@ARTICLE{Angelinelli_2022,
       author = {{Angelinelli}, M. and {Ettori}, S. and {Dolag}, K. and {Vazza}, F. and {Ragagnin}, A.},
        title = "{Mapping `out-of-the-box' the properties of the baryons in massive halos}",
      journal = {\aap},
         year = 2022,
        month = jul,
       volume = {663},
          eid = {L6},
        pages = {L6},
          doi = {10.1051/0004-6361/202244068},
archivePrefix = {arXiv},
       eprint = {2206.08382},
 primaryClass = {astro-ph.GA},
       adsurl = {https://ui.adsabs.harvard.edu/abs/2022A&A...663L...6A}
}

@ARTICLE{Angulo_2012,
       author = {{Angulo}, R.~E. and {Springel}, V. and {White}, S.~D.~M. and {Cole}, S. and {Jenkins}, A. and {Baugh}, C.~M. and {Frenk}, C.~S.},
        title = "{The journey of QSO haloes from z {\ensuremath{\sim}} 6 to the present}",
      journal = {\mnras},
         year = 2012,
        month = oct,
       volume = {425},
       number = {4},
        pages = {2722-2730},
          doi = {10.1111/j.1365-2966.2012.21783.x},
archivePrefix = {arXiv},
       eprint = {1203.5339},
 primaryClass = {astro-ph.CO},
       adsurl = {https://ui.adsabs.harvard.edu/abs/2012MNRAS.425.2722A}
}

@ARTICLE{Bahar_2024,
       author = {{Bahar}, Y.~E. and {Bulbul}, E. and {Ghirardini}, V. and {Sanders}, J.~S. and {Zhang}, X. and {Liu}, A. and {Clerc}, N. and {Artis}, E. and {Balzer}, F. and {Biffi}, V. and {Bose}, S. and {Comparat}, J. and {Dolag}, K. and {Garrel}, C. and {Hadzhiyska}, B. and {Hern{\'a}ndez-Aguayo}, C. and {Hernquist}, L. and {Kluge}, M. and {Krippendorf}, S. and {Merloni}, A. and {Nandra}, K. and {Pakmor}, R. and {Popesso}, P. and {Ramos-Ceja}, M. and {Seppi}, R. and {Springel}, V. and {Weller}, J. and {Zelmer}, S.},
        title = "{The SRG/eROSITA All-Sky Survey: Constraints on AGN feedback in galaxy groups}",
      journal = {\aap},
         year = 2024,
        month = nov,
       volume = {691},
          eid = {A188},
        pages = {A188},
          doi = {10.1051/0004-6361/202449399},
archivePrefix = {arXiv},
       eprint = {2401.17276},
 primaryClass = {astro-ph.CO},
       adsurl = {https://ui.adsabs.harvard.edu/abs/2024A&A...691A.188B}
}

@ARTICLE{Barai_2016,
       author = {{Barai}, Paramita and {Murante}, Giuseppe and {Borgani}, Stefano and {Gaspari}, Massimo and {Granato}, Gian Luigi and {Monaco}, Pierluigi and {Ragone-Figueroa}, Cinthia},
        title = "{Kinetic AGN feedback effects on cluster cool cores simulated using SPH}",
      journal = {\mnras},
         year = 2016,
        month = sep,
       volume = {461},
       number = {2},
        pages = {1548-1567},
          doi = {10.1093/mnras/stw1389},
archivePrefix = {arXiv},
       eprint = {1605.08051},
 primaryClass = {astro-ph.GA},
       adsurl = {https://ui.adsabs.harvard.edu/abs/2016MNRAS.461.1548B}
}

@ARTICLE{Bassini_2020,
       author = {{Bassini}, L. and {Rasia}, E. and {Borgani}, S. and {Granato}, G.~L. and {Ragone-Figueroa}, C. and {Biffi}, V. and {Ragagnin}, A. and {Dolag}, K. and {Lin}, W. and {Murante}, G. and {Napolitano}, N.~R. and {Taffoni}, G. and {Tornatore}, L. and {Wang}, Y.},
        title = "{The DIANOGA simulations of galaxy clusters: characterising star formation in protoclusters}",
      journal = {\aap},
         year = 2020,
        month = oct,
       volume = {642},
          eid = {A37},
        pages = {A37},
          doi = {10.1051/0004-6361/202038396},
archivePrefix = {arXiv},
       eprint = {2006.13951},
 primaryClass = {astro-ph.GA},
       adsurl = {https://ui.adsabs.harvard.edu/abs/2020A&A...642A..37B}
}

@article{Bogdan_2026,
	author = {Bogd{\'a}n, {\'A}kos and Schellenberger, Gerrit and Li, Qiong and Conselice, Christopher J.},
	date = {2026/01/01},
	doi = {10.1038/s41586-025-09973-1},
	id = {Bogd{\'a}n2026},
	isbn = {1476-4687},
	journal = {Nature},
	number = {8099},
	pages = {1134--1138},
	title = {An X-ray-emitting protocluster at z ≈5.7 reveals rapid structure growth},
	url = {https://doi.org/10.1038/s41586-025-09973-1},
	volume = {649},
	year = {2026}
    }

@ARTICLE{Bohringer_2025,
       author = {{Euclid Collaboration} and {B{\"o}hringer}, H. and {Chon}, G. and {Cucciati}, O. and {Dannerbauer}, H. and {Bolzonella}, M. and {De Lucia}, G. and {Cappi}, A. and {Moscardini}, L. and {Giocoli}, C. and {Castignani}, G. and {Hatch}, N.~A. and {Andreon}, S. and {Ba{\~n}ados}, E. and {Ettori}, S. and {Fontanot}, F. and {Gully}, H. and {Hirschmann}, M. and {Maturi}, M. and {Mei}, S. and {Pozzetti}, L. and {Schlenker}, T. and {Spinelli}, M. and {Aghanim}, N. and {Altieri}, B. and {Auricchio}, N. and {Baccigalupi}, C. and {Baldi}, M. and {Bardelli}, S. and {Bodendorf}, C. and {Bonino}, D. and {Branchini}, E. and {Brescia}, M. and {Brinchmann}, J. and {Camera}, S. and {Capobianco}, V. and {Carbone}, C. and {Carretero}, J. and {Casas}, S. and {Castander}, F.~J. and {Castellano}, M. and {Cavuoti}, S. and {Cimatti}, A. and {Colodro-Conde}, C. and {Congedo}, G. and {Conselice}, C.~J. and {Conversi}, L. and {Copin}, Y. and {Courbin}, F. and {Courtois}, H.~M. and {Da Silva}, A. and {Degaudenzi}, H. and {Di Giorgio}, A.~M. and {Dinis}, J. and {Douspis}, M. and {Dubath}, F. and {Duncan}, C.~A.~J. and {Dupac}, X. and {Dusini}, S. and {Farina}, M. and {Farrens}, S. and {Faustini}, F. and {Fosalba}, P. and {Frailis}, M. and {Franceschi}, E. and {Fumana}, M. and {Galeotta}, S. and {Gillis}, B. and {G{\'o}mez-Alvarez}, P. and {Grazian}, A. and {Grupp}, F. and {Haugan}, S.~V.~H. and {Holmes}, W. and {Hormuth}, F. and {Hornstrup}, A. and {Hudelot}, P. and {Jahnke}, K. and {Jhabvala}, M. and {Joachimi}, B. and {Keih{\"a}nen}, E. and {Kermiche}, S. and {Kiessling}, A. and {Kilbinger}, M. and {Kubik}, B. and {K{\"u}mmel}, M. and {Kunz}, M. and {Kurki-Suonio}, H. and {Ligori}, S. and {Lilje}, P.~B. and {Lindholm}, V. and {Lloro}, I. and {Mainetti}, G. and {Maino}, D. and {Maiorano}, E. and {Mansutti}, O. and {Marggraf}, O. and {Markovic}, K. and {Martinelli}, M. and {Martinet}, N. and {Marulli}, F. and {Massey}, R. and {Maurogordato}, S. and {Medinaceli}, E. and {Mellier}, Y. and {Meneghetti}, M. and {Meylan}, G. and {Moresco}, M. and {Niemi}, S.-M. and {Padilla}, C. and {Paltani}, S. and {Pasian}, F. and {Pedersen}, K. and {Pettorino}, V. and {Pires}, S. and {Polenta}, G. and {Poncet}, M. and {Popa}, L.~A. and {Raison}, F. and {Rebolo}, R. and {Renzi}, A. and {Rhodes}, J. and {Riccio}, G. and {Romelli}, E. and {Roncarelli}, M. and {Rossetti}, E. and {Saglia}, R. and {Sakr}, Z. and {S{\'a}nchez}, A.~G. and {Sapone}, D. and {Sartoris}, B. and {Schirmer}, M. and {Schneider}, P. and {Scodeggio}, M. and {Secroun}, A. and {Seidel}, G. and {Serrano}, S. and {Sirignano}, C. and {Sirri}, G. and {Stanco}, L. and {Steinwagner}, J. and {Tallada-Cresp{\'\i}}, P. and {Taylor}, A.~N. and {Tereno}, I. and {Toledo-Moreo}, R. and {Torradeflot}, F. and {Tutusaus}, I. and {Vassallo}, T. and {Verdoes Kleijn}, G. and {Veropalumbo}, A. and {Wang}, Y. and {Weller}, J. and {Zamorani}, G. and {Zucca}, E. and {Bozzo}, E. and {Burigana}, C. and {Calabrese}, M. and {Di Ferdinando}, D. and {Escartin Vigo}, J.~A. and {Finelli}, F. and {Gracia-Carpio}, J. and {Matthew}, S. and {Mauri}, N. and {P{\"o}ntinen}, M. and {Porciani}, C. and {Scottez}, V. and {Tenti}, M. and {Viel}, M. and {Wiesmann}, M. and {Akrami}, Y. and {Allevato}, V. and {Alvi}, S. and {Anselmi}, S. and {Archidiacono}, M. and {Atrio-Barandela}, F. and {Balaguera-Antolinez}, A. and {Ballardini}, M. and {Blanchard}, A. and {Blot}, L. and {Borgani}, S. and {Bruton}, S. and {Cabanac}, R. and {Calabro}, A. and {Caro}, F. and {Carvalho}, C.~S. and {Castro}, T. and {Chambers}, K.~C. and {Contarini}, S. and {Cooray}, A.~R. and {Costanzi}, M. and {De Caro}, B. and {Desprez}, G. and {D{\'\i}az-S{\'a}nchez}, A. and {Di Domizio}, S. and {Dole}, H. and {Escoffier}, S. and {Ferrari}, A.~G. and {Ferreira}, P.~G. and {Ferrero}, I. and {Fontana}, A. and {Fornari}, F.},
        title = "{Euclid preparation: LV. Exploring the properties of proto-clusters in the Simulated Euclid Wide Survey}",
      journal = {\aap},
         year = 2025,
        month = jan,
       volume = {693},
          eid = {A59},
        pages = {A59},
          doi = {10.1051/0004-6361/202451683},
archivePrefix = {arXiv},
       eprint = {2407.19919},
 primaryClass = {astro-ph.CO},
       adsurl = {https://ui.adsabs.harvard.edu/abs/2025A&A...693A..59E}
}

@ARTICLE{Breiman_2001,
       author = {{Breiman}, Leo},
        title = "{Random Forests.}",
      journal = {Machine Learning},
         year = 2001,
        month = jan,
       volume = {45},
        pages = {5-32},
          doi = {10.1023/A:1010933404324},
       adsurl = {https://ui.adsabs.harvard.edu/abs/2001MachL..45....5B}
}

@ARTICLE{Cavaliere_1978,
       author = {{Cavaliere}, A. and {Fusco-Femiano}, R.},
        title = "{The Distribution of Hot Gas in Clusters of Galaxies}",
      journal = {\aap},
         year = 1978,
        month = nov,
       volume = {70},
        pages = {677},
       adsurl = {https://ui.adsabs.harvard.edu/abs/1978A&A....70..677C}
}

@ARTICLE{Chaikin_2026,
       author = {{Chaikin}, Evgenii and {Schaye}, Joop and {Schaller}, Matthieu and {Ploeckinger}, Sylvia and {Bah{\'e}}, Yannick M. and {Ben{\'\i}tez-Llambay}, Alejandro and {Correa}, Camila and {Forouhar Moreno}, Victor J. and {Frenk}, Carlos S. and {Hu{\v{s}}ko}, Filip and {Kugel}, Roi and {McGibbon}, Robert and {Richings}, Alexander J. and {Trayford}, James W. and {Borrow}, Josh and {Crain}, Robert A. and {Helly}, John C. and {Lacey}, Cedric G. and {Ludlow}, Aaron and {Nobels}, Folkert S.~J.},
        title = "{COLIBRE: calibrating subgrid feedback in cosmological simulations that include a cold gas phase}",
      journal = {\mnras},
         year = 2026,
        month = may,
       volume = {548},
       number = {1},
          eid = {stag300},
        pages = {stag300},
          doi = {10.1093/mnras/stag300},
archivePrefix = {arXiv},
       eprint = {2509.04067},
 primaryClass = {astro-ph.GA},
       adsurl = {https://ui.adsabs.harvard.edu/abs/2026MNRAS.548ag300C}
}

@ARTICLE{Chen_2024_SZ,
       author = {{Chen}, Ziyang and {Jamieson}, Drew and {Komatsu}, Eiichiro and {Bose}, Sownak and {Dolag}, Klaus and {Hadzhiyska}, Boryana and {Hern{\'a}ndez-Aguayo}, C{\'e}sar and {Hernquist}, Lars and {Kannan}, Rahul and {Pakmor}, R{\"u}diger and {Springel}, Volker},
        title = "{Statistics of thermal gas pressure as a probe of cosmology and galaxy formation}",
      journal = {\prd},
         year = 2024,
        month = mar,
       volume = {109},
       number = {6},
          eid = {063513},
        pages = {063513},
          doi = {10.1103/PhysRevD.109.063513},
archivePrefix = {arXiv},
       eprint = {2309.16323},
 primaryClass = {astro-ph.CO},
       adsurl = {https://ui.adsabs.harvard.edu/abs/2024PhRvD.109f3513C}
}

@ARTICLE{Chiang_2013,
       author = {{Chiang}, Yi-Kuan and {Overzier}, Roderik and {Gebhardt}, Karl},
        title = "{Ancient Light from Young Cosmic Cities: Physical and Observational Signatures of Galaxy Proto-clusters}",
      journal = {\apj},
         year = 2013,
        month = dec,
       volume = {779},
       number = {2},
          eid = {127},
        pages = {127},
          doi = {10.1088/0004-637X/779/2/127},
archivePrefix = {arXiv},
       eprint = {1310.2938},
 primaryClass = {astro-ph.CO},
       adsurl = {https://ui.adsabs.harvard.edu/abs/2013ApJ...779..127C}
}

@ARTICLE{Chiang_2015,
       author = {{Chiang}, Yi-Kuan and {Overzier}, Roderik A. and {Gebhardt}, Karl and {Finkelstein}, Steven L. and {Chiang}, Chi-Ting and {Hill}, Gary J. and {Blanc}, Guillermo A. and {Drory}, Niv and {Chonis}, Taylor S. and {Zeimann}, Gregory R. and {Hagen}, Alex and {Schneider}, Donald P. and {Jogee}, Shardha and {Ciardullo}, Robin and {Gronwall}, Caryl},
        title = "{Surveying Galaxy Proto-clusters in Emission: A Large-scale Structure at z = 2.44 and the Outlook for HETDEX}",
      journal = {\apj},
         year = 2015,
        month = jul,
       volume = {808},
       number = {1},
          eid = {37},
        pages = {37},
          doi = {10.1088/0004-637X/808/1/37},
archivePrefix = {arXiv},
       eprint = {1505.03877},
 primaryClass = {astro-ph.CO},
       adsurl = {https://ui.adsabs.harvard.edu/abs/2015ApJ...808...37C}
}

@ARTICLE{Correa-Magnus_2026,
       author = {{Correa Magnus}, Lilia and {Kay}, Scott T. and {Schaye}, Joop and {Schaller}, Matthieu},
        title = "{Signatures of dynamical activity in the hot gas profiles of groups and clusters in the FLAMINGO simulations}",
      journal = {\mnras},
         year = 2026,
        month = jan,
       volume = {545},
       number = {2},
          eid = {staf2073},
        pages = {staf2073},
          doi = {10.1093/mnras/staf2073},
archivePrefix = {arXiv},
       eprint = {2509.10230},
 primaryClass = {astro-ph.CO},
       adsurl = {https://ui.adsabs.harvard.edu/abs/2026MNRAS.545f2073C}
}

@ARTICLE{Cui_2016,
       author = {{Cui}, Weiguang and {Power}, Chris and {Biffi}, Veronica and {Borgani}, Stefano and {Murante}, Giuseppe and {Fabjan}, Dunja and {Knebe}, Alexander and {Lewis}, Geraint F. and {Poole}, Greg B.},
        title = "{How does our choice of observable influence our estimation of the centre of a galaxy cluster? Insights from cosmological simulations}",
      journal = {\mnras},
         year = 2016,
        month = mar,
       volume = {456},
       number = {3},
        pages = {2566-2575},
          doi = {10.1093/mnras/stv2839},
archivePrefix = {arXiv},
       eprint = {1512.01253},
 primaryClass = {astro-ph.GA},
       adsurl = {https://ui.adsabs.harvard.edu/abs/2016MNRAS.456.2566C}
}

@ARTICLE{Cui_2018,
       author = {{Cui}, Weiguang and {Knebe}, Alexander and {Yepes}, Gustavo and {Pearce}, Frazer and {Power}, Chris and {Dave}, Romeel and {Arth}, Alexander and {Borgani}, Stefano and {Dolag}, Klaus and {Elahi}, Pascal and {Mostoghiu}, Robert and {Murante}, Giuseppe and {Rasia}, Elena and {Stoppacher}, Doris and {Vega-Ferrero}, Jesus and {Wang}, Yang and {Yang}, Xiaohu and {Benson}, Andrew and {Cora}, Sof{\'\i}a A. and {Croton}, Darren J. and {Sinha}, Manodeep and {Stevens}, Adam R.~H. and {Vega-Mart{\'\i}nez}, Cristian A. and {Arthur}, Jake and {Baldi}, Anna S. and {Ca{\~n}as}, Rodrigo and {Cialone}, Giammarco and {Cunnama}, Daniel and {De Petris}, Marco and {Durando}, Giacomo and {Ettori}, Stefano and {Gottl{\"o}ber}, Stefan and {Nuza}, Sebasti{\'a}n E. and {Old}, Lyndsay J. and {Pilipenko}, Sergey and {Sorce}, Jenny G. and {Welker}, Charlotte},
        title = "{The Three Hundred project: a large catalogue of theoretically modelled galaxy clusters for cosmological and astrophysical applications}",
      journal = {\mnras},
         year = 2018,
        month = nov,
       volume = {480},
       number = {3},
        pages = {2898-2915},
          doi = {10.1093/mnras/sty2111},
archivePrefix = {arXiv},
       eprint = {1809.04622},
 primaryClass = {astro-ph.GA},
       adsurl = {https://ui.adsabs.harvard.edu/abs/2018MNRAS.480.2898C}
}

@ARTICLE{Das_2011,
  author={Das, Swagatam and Suganthan, Ponnuthurai Nagaratnam},
  journal={IEEE Transactions on Evolutionary Computation}, 
  title={Differential Evolution: A Survey of the State-of-the-Art}, 
  year={2011},
  volume={15},
  number={1},
  pages={4-31},
  doi={10.1109/TEVC.2010.2059031}
}

@article{Dempster_1977,
    author = {Dempster, A. P. and Laird, N. M. and Rubin, D. B.},
    title = {Maximum Likelihood from Incomplete Data Via the EM Algorithm},
    journal = {Journal of the Royal Statistical Society: Series B (Methodological)},
    volume = {39},
    number = {1},
    pages = {1-22},
    year = {1977},
    month = {09},
    issn = {0035-9246},
    doi = {10.1111/j.2517-6161.1977.tb01600.x},
    url = {https://doi.org/10.1111/j.2517-6161.1977.tb01600.x},
    eprint = {https://academic.oup.com/jrsssb/article-pdf/39/1/1/49117094/jrsssb_39_1_1.pdf},
}

@ARTICLE{DiMatteo_2005,
       author = {{Di Matteo}, Tiziana and {Springel}, Volker and {Hernquist}, Lars},
        title = "{Energy input from quasars regulates the growth and activity of black holes and their host galaxies}",
      journal = {\nat},
         year = 2005,
        month = feb,
       volume = {433},
       number = {7026},
        pages = {604-607},
          doi = {10.1038/nature03335},
archivePrefix = {arXiv},
       eprint = {astro-ph/0502199},
 primaryClass = {astro-ph},
       adsurl = {https://ui.adsabs.harvard.edu/abs/2005Natur.433..604D}
}

@ARTICLE{DiMascolo_2023,
       author = {{Di Mascolo}, Luca and {Saro}, Alexandro and {Mroczkowski}, Tony and {Borgani}, Stefano and {Churazov}, Eugene and {Rasia}, Elena and {Tozzi}, Paolo and {Dannerbauer}, Helmut and {Basu}, Kaustuv and {Carilli}, Christopher L. and {Ginolfi}, Michele and {Miley}, George and {Nonino}, Mario and {Pannella}, Maurilio and {Pentericci}, Laura and {Rizzo}, Francesca},
        title = "{Forming intracluster gas in a galaxy protocluster at a redshift of 2.16}",
      journal = {\nat},
         year = 2023,
        month = mar,
       volume = {615},
       number = {7954},
        pages = {809-812},
          doi = {10.1038/s41586-023-05761-x},
archivePrefix = {arXiv},
       eprint = {2303.16226},
 primaryClass = {astro-ph.CO},
       adsurl = {https://ui.adsabs.harvard.edu/abs/2023Natur.615..809D}
}

@ARTICLE{Dolag_2009,
       author = {{Dolag}, K. and {Borgani}, S. and {Murante}, G. and {Springel}, V.},
        title = "{Substructures in hydrodynamical cluster simulations}",
      journal = {\mnras},
         year = 2009,
        month = oct,
       volume = {399},
       number = {2},
        pages = {497-514},
          doi = {10.1111/j.1365-2966.2009.15034.x},
archivePrefix = {arXiv},
       eprint = {0808.3401},
 primaryClass = {astro-ph},
       adsurl = {https://ui.adsabs.harvard.edu/abs/2009MNRAS.399..497D}
}

@ARTICLE{Dolag_2016,
       author = {{Dolag}, K. and {Komatsu}, E. and {Sunyaev}, R.},
        title = "{SZ effects in the Magneticum Pathfinder simulation: comparison with the Planck, SPT, and ACT results}",
      journal = {\mnras},
         year = 2016,
        month = dec,
       volume = {463},
       number = {2},
        pages = {1797-1811},
          doi = {10.1093/mnras/stw2035},
archivePrefix = {arXiv},
       eprint = {1509.05134},
 primaryClass = {astro-ph.CO},
       adsurl = {https://ui.adsabs.harvard.edu/abs/2016MNRAS.463.1797D}
}

@ARTICLE{Dolag_2025,
       author = {{Dolag}, Klaus and {Remus}, Rhea-Silvia and {Valenzuela}, Lucas M. and {Kimmig}, Lucas C. and {Seidel}, Benjamin and {Fortune}, Silvio and {Stoiber}, Johannes and {Ivleva}, Anna and {Hoffmann}, Tadziu and {Biffi}, Veronica and {Marini}, Ilaria and {Popesso}, Paola and {Vladutescu-Zopp}, Stephan},
        title = "{Encyclopedia Magneticum: Scaling Relations from Cosmic Dawn to Present Day}",
      journal = {arXiv e-prints},
         year = 2025,
        month = apr,
          eid = {arXiv:2504.01061},
        pages = {arXiv:2504.01061},
          doi = {10.48550/arXiv.2504.01061},
archivePrefix = {arXiv},
       eprint = {2504.01061},
 primaryClass = {astro-ph.CO},
       adsurl = {https://ui.adsabs.harvard.edu/abs/2025arXiv250401061D}
}

@ARTICLE{Esposito_2025,
       author = {{Esposito}, Michela and {Borgani}, Stefano and {Strazzullo}, Veronica and {Pannella}, Maurilio and {Granato}, Gian Luigi and {Ragone-Figueroa}, Cinthia and {Saro}, Alex and {Nonino}, Mario and {Valentini}, Milena},
        title = "{Galaxy populations of protoclusters in cosmological hydrodynamical simulations}",
      journal = {\aap},
         year = 2025,
        month = may,
       volume = {697},
          eid = {A142},
        pages = {A142},
          doi = {10.1051/0004-6361/202453507},
archivePrefix = {arXiv},
       eprint = {2503.01674},
 primaryClass = {astro-ph.GA},
       adsurl = {https://ui.adsabs.harvard.edu/abs/2025A&A...697A.142E}
}

@ARTICLE{Ettori_2000,
       author = {{Ettori}, Stefano},
        title = "{{\ensuremath{\beta}}-model and cooling flows in X-ray clusters of galaxies}",
      journal = {\mnras},
         year = 2000,
        month = nov,
       volume = {318},
       number = {4},
        pages = {1041-1046},
          doi = {10.1046/j.1365-8711.2000.03664.x},
archivePrefix = {arXiv},
       eprint = {astro-ph/0005224},
 primaryClass = {astro-ph},
       adsurl = {https://ui.adsabs.harvard.edu/abs/2000MNRAS.318.1041E}
}

@ARTICLE{Fabjan_2010,
       author = {{Fabjan}, D. and {Borgani}, S. and {Tornatore}, L. and {Saro}, A. and {Murante}, G. and {Dolag}, K.},
        title = "{Simulating the effect of active galactic nuclei feedback on the metal enrichment of galaxy clusters}",
      journal = {\mnras},
         year = 2010,
        month = jan,
       volume = {401},
       number = {3},
        pages = {1670-1690},
          doi = {10.1111/j.1365-2966.2009.15794.x},
archivePrefix = {arXiv},
       eprint = {0909.0664},
 primaryClass = {astro-ph.CO},
       adsurl = {https://ui.adsabs.harvard.edu/abs/2010MNRAS.401.1670F}
}

@book{Gelman_2007,
  address = {New York},
  author = {Gelman, Andrew and Hill, Jennifer},
  booktitle = {Data Analysis Using Regression and Multilevel/Hierarchical Models},
  pages = {xxii, 625 p},
  publisher = {Cambridge University Press},
  title = {Data analysis using regression and multilevel/hierarchical models},
  volume = {Analytical methods for social research},
  year = 2007
}

@ARTICLE{Ghirardini_2019,
       author = {{Ghirardini}, V. and {Eckert}, D. and {Ettori}, S. and {Pointecouteau}, E. and {Molendi}, S. and {Gaspari}, M. and {Rossetti}, M. and {De Grandi}, S. and {Roncarelli}, M. and {Bourdin}, H. and {Mazzotta}, P. and {Rasia}, E. and {Vazza}, F.},
        title = "{Universal thermodynamic properties of the intracluster medium over two decades in radius in the X-COP sample}",
      journal = {\aap},
         year = 2019,
        month = jan,
       volume = {621},
          eid = {A41},
        pages = {A41},
          doi = {10.1051/0004-6361/201833325},
archivePrefix = {arXiv},
       eprint = {1805.00042},
 primaryClass = {astro-ph.CO},
       adsurl = {https://ui.adsabs.harvard.edu/abs/2019A&A...621A..41G}
}

@ARTICLE{Gonzalez_2025,
       author = {{Gonz{\'a}lez Villalba}, Justo Antonio and {Dolag}, Klaus and {Biffi}, Veronica},
        title = "{How the cool-core population transitions from galaxy groups to massive clusters: A comparison of the largest Magneticum simulation with eROSITA, XMM-Newton, Chandra and LOFAR observations}",
      journal = {\aap},
         year = 2025,
        month = feb,
       volume = {694},
          eid = {A232},
        pages = {A232},
          doi = {10.1051/0004-6361/202452203},
archivePrefix = {arXiv},
       eprint = {2412.13182},
 primaryClass = {astro-ph.CO},
       adsurl = {https://ui.adsabs.harvard.edu/abs/2025A&A...694A.232G}
}

@ARTICLE{Gupta_2017,
       author = {{Gupta}, N. and {Saro}, A. and {Mohr}, J.~J. and {Dolag}, K. and {Liu}, J.},
        title = "{SZE observables, pressure profiles and centre offsets in Magneticum simulation galaxy clusters}",
      journal = {\mnras},
         year = 2017,
        month = aug,
       volume = {469},
       number = {3},
        pages = {3069-3087},
          doi = {10.1093/mnras/stx715},
archivePrefix = {arXiv},
       eprint = {1612.05266},
 primaryClass = {astro-ph.CO},
       adsurl = {https://ui.adsabs.harvard.edu/abs/2017MNRAS.469.3069G}
}

@ARTICLE{Hatch_2014,
       author = {{Hatch}, N.~A. and {Wylezalek}, D. and {Kurk}, J.~D. and {Stern}, D. and {De Breuck}, C. and {Jarvis}, M.~J. and {Galametz}, A. and {Gonzalez}, A.~H. and {Hartley}, W.~G. and {Mortlock}, A. and {Seymour}, N. and {Stevens}, J.~A.},
        title = "{Why z > 1 radio-loud galaxies are commonly located in protoclusters}",
      journal = {\mnras},
         year = 2014,
        month = nov,
       volume = {445},
       number = {1},
        pages = {280-289},
          doi = {10.1093/mnras/stu1725},
archivePrefix = {arXiv},
       eprint = {1409.1218},
 primaryClass = {astro-ph.GA},
       adsurl = {https://ui.adsabs.harvard.edu/abs/2014MNRAS.445..280H}
}

@ARTICLE{Heintz_2026,
       author = {{Heintz}, Kasper E. and {Bennett}, Jake S. and {Oesch}, Pascal A. and {Sneppen}, Albert and {Rennehan}, Douglas and {Pollock}, Clara L. and {Witstok}, Joris and {Smit}, Renske and {Vejlgaard}, Simone and {Terp}, Chamilla and {Koca}, Umran S. and {Brammer}, Gabriel B. and {Finlator}, Kristian and {Hayes}, Matthew J. and {Sijacki}, Debora and {Naidu}, Rohan P. and {Matthee}, Jorryt and {Valentino}, Francesco and {Tanvir}, Nial R. and {Jakobsson}, P{\'a}ll and {Laursen}, Peter and {Watson}, Darach J. and {Dav{\'e}}, Romeel and {Keating}, Laura C. and {Covelo-Paz}, Alba},
        title = "{A dense web of neutral gas in a galaxy proto-cluster post-reionization}",
      journal = {Nature Astronomy},
         year = 2026,
        month = mar,
       volume = {10},
        pages = {448-456},
          doi = {10.1038/s41550-025-02745-x},
archivePrefix = {arXiv},
       eprint = {2407.06287},
 primaryClass = {astro-ph.GA},
       adsurl = {https://ui.adsabs.harvard.edu/abs/2026NatAs..10..448H}
}

@ARTICLE{Komatsu_2011,
       author = {{Komatsu}, E. and {Smith}, K.~M. and {Dunkley}, J. and {Bennett}, C.~L. and {Gold}, B. and {Hinshaw}, G. and {Jarosik}, N. and {Larson}, D. and {Nolta}, M.~R. and {Page}, L. and {Spergel}, D.~N. and {Halpern}, M. and {Hill}, R.~S. and {Kogut}, A. and {Limon}, M. and {Meyer}, S.~S. and {Odegard}, N. and {Tucker}, G.~S. and {Weiland}, J.~L. and {Wollack}, E. and {Wright}, E.~L.},
        title = "{Seven-year Wilkinson Microwave Anisotropy Probe (WMAP) Observations: Cosmological Interpretation}",
      journal = {\apjs},
         year = 2011,
        month = feb,
       volume = {192},
       number = {2},
          eid = {18},
        pages = {18},
          doi = {10.1088/0067-0049/192/2/18},
archivePrefix = {arXiv},
       eprint = {1001.4538},
 primaryClass = {astro-ph.CO},
       adsurl = {https://ui.adsabs.harvard.edu/abs/2011ApJS..192...18K}
}

@ARTICLE{Kugel_2023,
       author = {{Kugel}, Roi and {Schaye}, Joop and {Schaller}, Matthieu and {Helly}, John C. and {Braspenning}, Joey and {Elbers}, Willem and {Frenk}, Carlos S. and {McCarthy}, Ian G. and {Kwan}, Juliana and {Salcido}, Jaime and {van Daalen}, Marcel P. and {Vandenbroucke}, Bert and {Bah{\'e}}, Yannick M. and {Borrow}, Josh and {Chaikin}, Evgenii and {Hu{\v{s}}ko}, Filip and {Jenkins}, Adrian and {Lacey}, Cedric G. and {Nobels}, Folkert S.~J. and {Vernon}, Ian},
        title = "{FLAMINGO: calibrating large cosmological hydrodynamical simulations with machine learning}",
      journal = {\mnras},
         year = 2023,
        month = dec,
       volume = {526},
       number = {4},
        pages = {6103-6127},
          doi = {10.1093/mnras/stad2540},
archivePrefix = {arXiv},
       eprint = {2306.05492},
 primaryClass = {astro-ph.CO},
       adsurl = {https://ui.adsabs.harvard.edu/abs/2023MNRAS.526.6103K}
}

@ARTICLE{Lau_2015,
       author = {{Lau}, Erwin T. and {Nagai}, Daisuke and {Avestruz}, Camille and {Nelson}, Kaylea and {Vikhlinin}, Alexey},
        title = "{Mass Accretion and its Effects on the Self-similarity of Gas Profiles in the Outskirts of Galaxy Clusters}",
      journal = {\apj},
         year = 2015,
        month = jun,
       volume = {806},
       number = {1},
          eid = {68},
        pages = {68},
          doi = {10.1088/0004-637X/806/1/68},
archivePrefix = {arXiv},
       eprint = {1411.5361},
 primaryClass = {astro-ph.CO},
       adsurl = {https://ui.adsabs.harvard.edu/abs/2015ApJ...806...68L}
}

@ARTICLE{Lepore_2024,
       author = {{Lepore}, M. and {Di Mascolo}, L. and {Tozzi}, P. and {Churazov}, E. and {Mroczkowski}, T. and {Borgani}, S. and {Carilli}, C. and {Gaspari}, M. and {Ginolfi}, M. and {Liu}, A. and {Pentericci}, L. and {Rasia}, E. and {Rosati}, P. and {R{\"o}ttgering}, H.~J.~A. and {Anderson}, C.~S. and {Dannerbauer}, H. and {Miley}, G. and {Norman}, C.},
        title = "{Feeding and feedback processes in the Spiderweb proto-intracluster medium}",
      journal = {\aap},
         year = 2024,
        month = feb,
       volume = {682},
          eid = {A186},
        pages = {A186},
          doi = {10.1051/0004-6361/202347538},
archivePrefix = {arXiv},
       eprint = {2312.06392},
 primaryClass = {astro-ph.GA},
       adsurl = {https://ui.adsabs.harvard.edu/abs/2024A&A...682A.186L}
}

@ARTICLE{Li_2020,
       author = {{Li}, Qingyang and {Cui}, Weiguang and {Yang}, Xiaohu and {Rasia}, Elena and {Dave}, Romeel and {De Petris}, Marco and {Knebe}, Alexander and {Peacock}, John A. and {Pearce}, Frazer and {Yepes}, Gustavo},
        title = "{The Three Hundred project: the stellar and gas profiles}",
      journal = {\mnras},
         year = 2020,
        month = jul,
       volume = {495},
       number = {3},
        pages = {2930-2948},
          doi = {10.1093/mnras/staa1385},
archivePrefix = {arXiv},
       eprint = {2005.06135},
 primaryClass = {astro-ph.GA},
       adsurl = {https://ui.adsabs.harvard.edu/abs/2020MNRAS.495.2930L}
}

@ARTICLE{Li_2025,
       author = {{Li}, Renjie and {Cui}, Weiguang and {Liu}, Ang and {Wang}, Huiyuan and {Srivastava}, Atulit and {Dave}, Romeel and {Pearce}, Frazer R.},
        title = "{THE THREE HUNDRED project: Gas properties outside of galaxy clusters with the WHIM contribution and detection}",
      journal = {\aap},
         year = 2025,
        month = sep,
       volume = {701},
          eid = {A37},
        pages = {A37},
          doi = {10.1051/0004-6361/202554390},
archivePrefix = {arXiv},
       eprint = {2503.05011},
 primaryClass = {astro-ph.CO},
       adsurl = {https://ui.adsabs.harvard.edu/abs/2025A&A...701A..37L}
}

@ARTICLE{Lovell_2018,
       author = {{Lovell}, Christopher C. and {Thomas}, Peter A. and {Wilkins}, Stephen M.},
        title = "{Characterising and identifying galaxy protoclusters}",
      journal = {\mnras},
         year = 2018,
        month = mar,
       volume = {474},
       number = {4},
        pages = {4612-4628},
          doi = {10.1093/mnras/stx3090},
archivePrefix = {arXiv},
       eprint = {1710.02148},
 primaryClass = {astro-ph.GA},
       adsurl = {https://ui.adsabs.harvard.edu/abs/2018MNRAS.474.4612L}
}

@ARTICLE{Miller_2018,
       author = {{Miller}, T.~B. and {Chapman}, S.~C. and {Aravena}, M. and {Ashby}, M.~L.~N. and {Hayward}, C.~C. and {Vieira}, J.~D. and {Wei{\ss}}, A. and {Babul}, A. and {B{\'e}thermin}, M. and {Bradford}, C.~M. and {Brodwin}, M. and {Carlstrom}, J.~E. and {Chen}, Chian-Chou and {Cunningham}, D.~J.~M. and {De Breuck}, C. and {Gonzalez}, A.~H. and {Greve}, T.~R. and {Harnett}, J. and {Hezaveh}, Y. and {Lacaille}, K. and {Litke}, K.~C. and {Ma}, J. and {Malkan}, M. and {Marrone}, D.~P. and {Morningstar}, W. and {Murphy}, E.~J. and {Narayanan}, D. and {Pass}, E. and {Perry}, R. and {Phadke}, K.~A. and {Rennehan}, D. and {Rotermund}, K.~M. and {Simpson}, J. and {Spilker}, J.~S. and {Sreevani}, J. and {Stark}, A.~A. and {Strandet}, M.~L. and {Strom}, A.~L.},
        title = "{A massive core for a cluster of galaxies at a redshift of 4.3}",
      journal = {\nat},
         year = 2018,
        month = apr,
       volume = {556},
       number = {7702},
        pages = {469-472},
          doi = {10.1038/s41586-018-0025-2},
archivePrefix = {arXiv},
       eprint = {1804.09231},
 primaryClass = {astro-ph.GA},
       adsurl = {https://ui.adsabs.harvard.edu/abs/2018Natur.556..469M}
}

@ARTICLE{Morishita_2023,
       author = {{Morishita}, Takahiro and {Roberts-Borsani}, Guido and {Treu}, Tommaso and {Brammer}, Gabriel and {Mason}, Charlotte A. and {Trenti}, Michele and {Vulcani}, Benedetta and {Wang}, Xin and {Acebron}, Ana and {Bah{\'e}}, Yannick and {Bergamini}, Pietro and {Boyett}, Kristan and {Bradac}, Marusa and {Calabr{\`o}}, Antonello and {Castellano}, Marco and {Chen}, Wenlei and {De Lucia}, Gabriella and {Filippenko}, Alexei V. and {Fontana}, Adriano and {Glazebrook}, Karl and {Grillo}, Claudio and {Henry}, Alaina and {Jones}, Tucker and {Kelly}, Patrick L. and {Koekemoer}, Anton M. and {Leethochawalit}, Nicha and {Lu}, Ting-Yi and {Marchesini}, Danilo and {Mascia}, Sara and {Mercurio}, Amata and {Merlin}, Emiliano and {Metha}, Benjamin and {Nanayakkara}, Themiya and {Nonino}, Mario and {Paris}, Diego and {Pentericci}, Laura and {Rosati}, Piero and {Santini}, Paola and {Strait}, Victoria and {Vanzella}, Eros and {Windhorst}, Rogier A. and {Xie}, Lizhi},
        title = "{Early Results from GLASS-JWST. XIV. A Spectroscopically Confirmed Protocluster 650 Million Years after the Big Bang}",
      journal = {\apjl},
         year = 2023,
        month = apr,
       volume = {947},
       number = {2},
          eid = {L24},
        pages = {L24},
          doi = {10.3847/2041-8213/acb99e},
archivePrefix = {arXiv},
       eprint = {2211.09097},
 primaryClass = {astro-ph.GA},
       adsurl = {https://ui.adsabs.harvard.edu/abs/2023ApJ...947L..24M}
}

@ARTICLE{Mostoghiu_2019,
       author = {{Mostoghiu}, Robert and {Knebe}, Alexander and {Cui}, Weiguang and {Pearce}, Frazer R. and {Yepes}, Gustavo and {Power}, Chris and {Dave}, Romeel and {Arth}, Alexander},
        title = "{The Three Hundred Project: The evolution of galaxy cluster density profiles}",
      journal = {\mnras},
         year = 2019,
        month = mar,
       volume = {483},
       number = {3},
        pages = {3390-3403},
          doi = {10.1093/mnras/sty3306},
archivePrefix = {arXiv},
       eprint = {1812.04009},
 primaryClass = {astro-ph.GA},
       adsurl = {https://ui.adsabs.harvard.edu/abs/2019MNRAS.483.3390M}
}

@ARTICLE{Muldrew_2015,
       author = {{Muldrew}, Stuart I. and {Hatch}, Nina A. and {Cooke}, Elizabeth A.},
        title = "{What are protoclusters? - Defining high-redshift galaxy clusters and protoclusters}",
      journal = {\mnras},
         year = 2015,
        month = sep,
       volume = {452},
       number = {3},
        pages = {2528-2539},
          doi = {10.1093/mnras/stv1449},
archivePrefix = {arXiv},
       eprint = {1506.08835},
 primaryClass = {astro-ph.CO},
       adsurl = {https://ui.adsabs.harvard.edu/abs/2015MNRAS.452.2528M}
}

@ARTICLE{Nelson_2024,
       author = {{Nelson}, Dylan and {Pillepich}, Annalisa and {Ayromlou}, Mohammadreza and {Lee}, Wonki and {Lehle}, Katrin and {Rohr}, Eric and {Truong}, Nhut},
        title = "{Introducing the TNG-Cluster simulation: Overview and the physical properties of the gaseous intracluster medium}",
      journal = {\aap},
         year = 2024,
        month = jun,
       volume = {686},
          eid = {A157},
        pages = {A157},
          doi = {10.1051/0004-6361/202348608},
archivePrefix = {arXiv},
       eprint = {2311.06338},
 primaryClass = {astro-ph.GA},
       adsurl = {https://ui.adsabs.harvard.edu/abs/2024A&A...686A.157N}
}

@ARTICLE{Neumann_1999,
       author = {{Neumann}, D.~M. and {Arnaud}, M.},
        title = "{Regularity in the X-ray surface brightness profiles of galaxy clusters and the M-T relation}",
      journal = {\aap},
         year = 1999,
        month = aug,
       volume = {348},
        pages = {711-727},
          doi = {10.48550/arXiv.astro-ph/9901092},
archivePrefix = {arXiv},
       eprint = {astro-ph/9901092},
 primaryClass = {astro-ph},
       adsurl = {https://ui.adsabs.harvard.edu/abs/1999A&A...348..711N}
}

@ARTICLE{Onions_2025,
       author = {{Onions}, Julian and {Pearce}, Frazer and {Knebe}, Alexander and {Gray}, Meghan and {Haggar}, Roan and {Kuchner}, Ulrike and {Contreras-Santos}, Ana and {Yepes}, Gustavo and {Cui}, Weiguang},
        title = "{The life and times of dark matter haloes: what will I be when I grow up?}",
      journal = {\mnras},
         year = 2025,
        month = sep,
       volume = {542},
       number = {2},
        pages = {1477-1485},
          doi = {10.1093/mnras/staf1293},
archivePrefix = {arXiv},
       eprint = {2508.18778},
 primaryClass = {astro-ph.GA},
       adsurl = {https://ui.adsabs.harvard.edu/abs/2025MNRAS.542.1477O}
}

@ARTICLE{Oteo_2018,
       author = {{Oteo}, I. and {Ivison}, R.~J. and {Dunne}, L. and {Manilla-Robles}, A. and {Maddox}, S. and {Lewis}, A.~J.~R. and {de Zotti}, G. and {Bremer}, M. and {Clements}, D.~L. and {Cooray}, A. and {Dannerbauer}, H. and {Eales}, S. and {Greenslade}, J. and {Omont}, A. and {Perez─Fourn{\'o}n}, I. and {Riechers}, D. and {Scott}, D. and {van der Werf}, P. and {Weiss}, A. and {Zhang}, Z.-Y.},
        title = "{An Extreme Protocluster of Luminous Dusty Starbursts in the Early Universe}",
      journal = {\apj},
         year = 2018,
        month = mar,
       volume = {856},
       number = {1},
          eid = {72},
        pages = {72},
          doi = {10.3847/1538-4357/aaa1f1},
archivePrefix = {arXiv},
       eprint = {1709.02809},
 primaryClass = {astro-ph.GA},
       adsurl = {https://ui.adsabs.harvard.edu/abs/2018ApJ...856...72O}
}

@ARTICLE{Overzier_2016,
       author = {{Overzier}, Roderik A.},
        title = "{The realm of the galaxy protoclusters. A review}",
      journal = {\aapr},
         year = 2016,
        month = nov,
       volume = {24},
       number = {1},
          eid = {14},
        pages = {14},
          doi = {10.1007/s00159-016-0100-3},
archivePrefix = {arXiv},
       eprint = {1610.05201},
 primaryClass = {astro-ph.GA},
       adsurl = {https://ui.adsabs.harvard.edu/abs/2016A&ARv..24...14O}
}

@article{Pagliotta_2026,
       author = {{Pagliotta}, A. and {Bonafede}, A. and {Stuardi}, C. and {Riseley}, C.~J. and {Vall{\'e}s-P{\'e}rez}, D. and {Tozzi}, P. and {Di Mascolo}, L.},
        title = "{Magnetic fields at the dawn of structure formation: I. The CARLA J1510+5958 proto-cluster}",
      journal = {\aap},
         year = 2026,
        month = aug,
       volume = {712},
          eid = {A93},
        pages = {A93},
          doi = {10.1051/0004-6361/202659636},
archivePrefix = {arXiv},
       eprint = {2606.12522},
 primaryClass = {astro-ph.CO},
       adsurl = {https://scixplorer.org/abs/2026A&A...712A..93P}
}

@ARTICLE{Pakmor_2023,
       author = {{Pakmor}, R{\"u}diger and {Springel}, Volker and {Coles}, Jonathan P. and {Guillet}, Thomas and {Pfrommer}, Christoph and {Bose}, Sownak and {Barrera}, Monica and {Delgado}, Ana Maria and {Ferlito}, Fulvio and {Frenk}, Carlos and {Hadzhiyska}, Boryana and {Hern{\'a}ndez-Aguayo}, C{\'e}sar and {Hernquist}, Lars and {Kannan}, Rahul and {White}, Simon D.~M.},
        title = "{The MillenniumTNG Project: the hydrodynamical full physics simulation and a first look at its galaxy clusters}",
      journal = {\mnras},
         year = 2023,
        month = sep,
       volume = {524},
       number = {2},
        pages = {2539-2555},
          doi = {10.1093/mnras/stac3620},
archivePrefix = {arXiv},
       eprint = {2210.10060},
 primaryClass = {astro-ph.CO},
       adsurl = {https://ui.adsabs.harvard.edu/abs/2023MNRAS.524.2539P}
}

@ARTICLE{Planck_2013,
       author = {{Planck Collaboration} and {Ade}, P.~A.~R. and {Aghanim}, N. and {Arnaud}, M. and {Ashdown}, M. and {Atrio-Barandela}, F. and {Aumont}, J. and {Baccigalupi}, C. and {Balbi}, A. and {Banday}, A.~J. and {Barreiro}, R.~B. and {Bartlett}, J.~G. and {Battaner}, E. and {Benabed}, K. and {Beno{\^\i}t}, A. and {Bernard}, J.-P. and {Bersanelli}, M. and {Bhatia}, R. and {Bikmaev}, I. and {Bobin}, J. and {B{\"o}hringer}, H. and {Bonaldi}, A. and {Bond}, J.~R. and {Borgani}, S. and {Borrill}, J. and {Bouchet}, F.~R. and {Bourdin}, H. and {Brown}, M.~L. and {Burenin}, R. and {Burigana}, C. and {Cabella}, P. and {Cardoso}, J.-F. and {Carvalho}, P. and {Castex}, G. and {Catalano}, A. and {Cay{\'o}n}, L. and {Chamballu}, A. and {Chiang}, L.-Y. and {Chon}, G. and {Christensen}, P.~R. and {Churazov}, E. and {Clements}, D.~L. and {Colafrancesco}, S. and {Colombi}, S. and {Colombo}, L.~P.~L. and {Comis}, B. and {Coulais}, A. and {Crill}, B.~P. and {Cuttaia}, F. and {Da Silva}, A. and {Dahle}, H. and {Danese}, L. and {Davis}, R.~J. and {de Bernardis}, P. and {de Gasperis}, G. and {de Zotti}, G. and {Delabrouille}, J. and {D{\'e}mocl{\`e}s}, J. and {D{\'e}sert}, F.-X. and {Diego}, J.~M. and {Dolag}, K. and {Dole}, H. and {Donzelli}, S. and {Dor{\'e}}, O. and {D{\"o}rl}, U. and {Douspis}, M. and {Dupac}, X. and {Efstathiou}, G. and {En{\ss}lin}, T.~A. and {Eriksen}, H.~K. and {Finelli}, F. and {Flores-Cacho}, I. and {Forni}, O. and {Fosalba}, P. and {Frailis}, M. and {Franceschi}, E. and {Frommert}, M. and {Galeotta}, S. and {Ganga}, K. and {G{\'e}nova-Santos}, R.~T. and {Giard}, M. and {Giraud-H{\'e}raud}, Y. and {Gonz{\'a}lez-Nuevo}, J. and {G{\'o}rski}, K.~M. and {Gregorio}, A. and {Gruppuso}, A. and {Hansen}, F.~K. and {Harrison}, D. and {Hempel}, A. and {Henrot-Versill{\'e}}, S. and {Hern{\'a}ndez-Monteagudo}, C. and {Herranz}, D. and {Hildebrandt}, S.~R. and {Hivon}, E. and {Hobson}, M. and {Holmes}, W.~A. and {Hurier}, G. and {Jaffe}, T.~R. and {Jaffe}, A.~H. and {Jagemann}, T. and {Jones}, W.~C. and {Juvela}, M. and {Keih{\"a}nen}, E. and {Khamitov}, I. and {Kisner}, T.~S. and {Kneissl}, R. and {Knoche}, J. and {Knox}, L. and {Kunz}, M. and {Kurki-Suonio}, H. and {Lagache}, G. and {L{\"a}hteenm{\"a}ki}, A. and {Lamarre}, J.-M. and {Lasenby}, A. and {Lawrence}, C.~R. and {Le Jeune}, M. and {Leonardi}, R. and {Liddle}, A. and {Lilje}, P.~B. and {L{\'o}pez-Caniego}, M. and {Luzzi}, G. and {Mac{\'\i}as-P{\'e}rez}, J.~F. and {Maino}, D. and {Mandolesi}, N. and {Maris}, M. and {Marleau}, F. and {Marshall}, D.~J. and {Mart{\'\i}nez-Gonz{\'a}lez}, E. and {Masi}, S. and {Massardi}, M. and {Matarrese}, S. and {Mazzotta}, P. and {Mei}, S. and {Melchiorri}, A. and {Melin}, J.-B. and {Mendes}, L. and {Mennella}, A. and {Mitra}, S. and {Miville-Desch{\^e}nes}, M.-A. and {Moneti}, A. and {Montier}, L. and {Morgante}, G. and {Mortlock}, D. and {Munshi}, D. and {Murphy}, J.~A. and {Naselsky}, P. and {Nati}, F. and {Natoli}, P. and {N{\o}rgaard-Nielsen}, H.~U. and {Noviello}, F. and {Novikov}, D. and {Novikov}, I. and {Osborne}, S. and {Pajot}, F. and {Paoletti}, D. and {Pasian}, F. and {Patanchon}, G. and {Perdereau}, O. and {Perotto}, L. and {Perrotta}, F. and {Piacentini}, F. and {Piat}, M. and {Pierpaoli}, E. and {Piffaretti}, R. and {Plaszczynski}, S. and {Pointecouteau}, E. and {Polenta}, G. and {Ponthieu}, N. and {Popa}, L. and {Poutanen}, T. and {Pratt}, G.~W. and {Prunet}, S. and {Puget}, J.-L. and {Rachen}, J.~P. and {Reach}, W.~T. and {Rebolo}, R. and {Reinecke}, M. and {Remazeilles}, M. and {Renault}, C. and {Ricciardi}, S. and {Riller}, T. and {Ristorcelli}, I. and {Rocha}, G. and {Roman}, M. and {Rosset}, C. and {Rossetti}, M. and {Rubi{\~n}o-Mart{\'\i}n}, J.~A. and {Rusholme}, B. and {Sandri}, M. and {Savini}, G. and {Scott}, D. and {Smoot}, G.~F. and {Starck}, J.-L. and {Sudiwala}, R. and {Sunyaev}, R. and {Sutton}, D. and {Suur-Uski}, A.-S. and {Sygnet}, J.-F. and {Tauber}, J.~A. and {Terenzi}, L.},
        title = "{Planck intermediate results. V. Pressure profiles of galaxy clusters from the Sunyaev-Zeldovich effect}",
      journal = {\aap},
         year = 2013,
        month = feb,
       volume = {550},
          eid = {A131},
        pages = {A131},
          doi = {10.1051/0004-6361/201220040},
archivePrefix = {arXiv},
       eprint = {1207.4061},
 primaryClass = {astro-ph.CO},
       adsurl = {https://ui.adsabs.harvard.edu/abs/2013A&A...550A.131P}
}

@ARTICLE{Planelles_2010,
       author = {{Planelles}, S. and {Quilis}, V.},
        title = "{ASOHF: a new adaptive spherical overdensity halo finder}",
      journal = {\aap},
         year = 2010,
        month = sep,
       volume = {519},
          eid = {A94},
        pages = {A94},
          doi = {10.1051/0004-6361/201014214},
archivePrefix = {arXiv},
       eprint = {1006.3205},
 primaryClass = {astro-ph.CO},
       adsurl = {https://ui.adsabs.harvard.edu/abs/2010A&A...519A..94P}
}

@INPROCEEDINGS{Plucinsky_2018,
       author = {{Plucinsky}, Paul P. and {Bogdan}, Akos and {Marshall}, Herman L. and {Tice}, Neil W.},
        title = "{The complicated evolution of the ACIS contamination layer over the mission life of the Chandra X-ray Observatory}",
    booktitle = {Space Telescopes and Instrumentation 2018: Ultraviolet to Gamma Ray},
         year = 2018,
       editor = {{den Herder}, Jan-Willem A. and {Nikzad}, Shouleh and {Nakazawa}, Kazuhiro},
       series = {Society of Photo-Optical Instrumentation Engineers (SPIE) Conference Series},
       volume = {10699},
        month = jul,
          eid = {106996B},
        pages = {106996B},
          doi = {10.1117/12.2312748},
archivePrefix = {arXiv},
       eprint = {1809.02225},
 primaryClass = {astro-ph.IM},
       adsurl = {https://ui.adsabs.harvard.edu/abs/2018SPIE10699E..6BP}
}

@ARTICLE{Popesso_2026,
       author = {{Popesso}, P. and {Biviano}, A. and {Marini}, I. and {Dolag}, K. and {Vladutescu-Zopp}, S. and {Csizi}, B. and {Biffi}, V. and {Lamer}, G. and {Robothan}, A. and {Bravo}, M. and {Lovisari}, L. and {Ettori}, S. and {Angelinelli}, M. and {Driver}, S. and {Toptun}, V. and {Dev}, A. and {Mazengo}, D. and {Merloni}, A. and {Comparat}, J. and {Ponti}, G. and {Mroczkowski}, T. and {Bulbul}, E. and {Grandis}, S. and {Bahar}, E.},
        title = "{The hot gas mass fraction in halos: From Milky Way-like groups to massive clusters}",
      journal = {\aap},
         year = 2026,
        month = mar,
       volume = {707},
          eid = {A362},
        pages = {A362},
          doi = {10.1051/0004-6361/202453256},
archivePrefix = {arXiv},
       eprint = {2411.16555},
 primaryClass = {astro-ph.GA},
       adsurl = {https://ui.adsabs.harvard.edu/abs/2026A&A...707A.362P}
}

@ARTICLE{Pratt_2002,
       author = {{Pratt}, G.~W. and {Arnaud}, M.},
        title = "{The mass profile of <ASTROBJ>A1413</ASTROBJ> observed with XMM-Newton: Implications for the M-T relation}",
      journal = {\aap},
         year = 2002,
        month = nov,
       volume = {394},
        pages = {375-393},
          doi = {10.1051/0004-6361:20021032},
archivePrefix = {arXiv},
       eprint = {astro-ph/0207315},
 primaryClass = {astro-ph},
       adsurl = {https://ui.adsabs.harvard.edu/abs/2002A&A...394..375P}
}

@ARTICLE{Pratt_2022,
       author = {{Pratt}, G.~W. and {Arnaud}, M. and {Maughan}, B.~J. and {Melin}, J.-B.},
        title = "{Linking a universal gas density profile to the core-excised X-ray luminosity in galaxy clusters up to z {\ensuremath{\sim}} 1.1}",
      journal = {\aap},
         year = 2022,
        month = sep,
       volume = {665},
          eid = {A24},
        pages = {A24},
          doi = {10.1051/0004-6361/202243074},
archivePrefix = {arXiv},
       eprint = {2206.06656},
 primaryClass = {astro-ph.CO},
       adsurl = {https://ui.adsabs.harvard.edu/abs/2022A&A...665A..24P}
}

@ARTICLE{Remus_2023,
       author = {{Remus}, Rhea-Silvia and {Dolag}, Klaus and {Dannerbauer}, Helmut},
        title = "{The Young and the Wild: What Happens to Protoclusters Forming at Redshift z {\ensuremath{\approx}} 4?}",
      journal = {\apj},
         year = 2023,
        month = jun,
       volume = {950},
       number = {2},
          eid = {191},
        pages = {191},
          doi = {10.3847/1538-4357/accb91},
archivePrefix = {arXiv},
       eprint = {2208.01053},
 primaryClass = {astro-ph.CO},
       adsurl = {https://ui.adsabs.harvard.edu/abs/2023ApJ...950..191R}
}

@ARTICLE{Sanderson_2009,
       author = {{Sanderson}, Alastair J.~R. and {Edge}, Alastair C. and {Smith}, Graham P.},
        title = "{LoCuSS: the connection between brightest cluster galaxy activity, gas cooling and dynamical disturbance of X-ray cluster cores}",
      journal = {\mnras},
         year = 2009,
        month = oct,
       volume = {398},
       number = {4},
        pages = {1698-1705},
          doi = {10.1111/j.1365-2966.2009.15214.x},
archivePrefix = {arXiv},
       eprint = {0906.1808},
 primaryClass = {astro-ph.CO},
       adsurl = {https://ui.adsabs.harvard.edu/abs/2009MNRAS.398.1698S}
}

@ARTICLE{Santos_2010,
       author = {{Santos}, J.~S. and {Tozzi}, P. and {Rosati}, P. and {B{\"o}hringer}, H.},
        title = "{The evolution of cool-core clusters}",
      journal = {\aap},
         year = 2010,
        month = oct,
       volume = {521},
          eid = {A64},
        pages = {A64},
          doi = {10.1051/0004-6361/201015208},
archivePrefix = {arXiv},
       eprint = {1008.0754},
 primaryClass = {astro-ph.CO},
       adsurl = {https://ui.adsabs.harvard.edu/abs/2010A&A...521A..64S}
}

@ARTICLE{Saro_2009,
       author = {{Saro}, A. and {Borgani}, S. and {Tornatore}, L. and {De Lucia}, G. and {Dolag}, K. and {Murante}, G.},
        title = "{Simulating the formation of a protocluster at z \raisebox{-0.5ex}\textasciitilde 2}",
      journal = {\mnras},
         year = 2009,
        month = jan,
       volume = {392},
       number = {2},
        pages = {795-800},
          doi = {10.1111/j.1365-2966.2008.14192.x},
archivePrefix = {arXiv},
       eprint = {0810.2791},
 primaryClass = {astro-ph},
       adsurl = {https://ui.adsabs.harvard.edu/abs/2009MNRAS.392..795S}
}

@ARTICLE{Seppi_2023,
       author = {{Seppi}, R. and {Comparat}, J. and {Nandra}, K. and {Dolag}, K. and {Biffi}, V. and {Bulbul}, E. and {Liu}, A. and {Ghirardini}, V. and {Ider-Chitham}, J.},
        title = "{Offset between X-ray and optical centers in clusters of galaxies: Connecting eROSITA data with simulations}",
      journal = {\aap},
         year = 2023,
        month = mar,
       volume = {671},
          eid = {A57},
        pages = {A57},
          doi = {10.1051/0004-6361/202245138},
archivePrefix = {arXiv},
       eprint = {2212.10107},
 primaryClass = {astro-ph.CO},
       adsurl = {https://ui.adsabs.harvard.edu/abs/2023A&A...671A..57S}
}

@ARTICLE{Schaye_2023,
       author = {{Schaye}, Joop and {Kugel}, Roi and {Schaller}, Matthieu and {Helly}, John C. and {Braspenning}, Joey and {Elbers}, Willem and {McCarthy}, Ian G. and {van Daalen}, Marcel P. and {Vandenbroucke}, Bert and {Frenk}, Carlos S. and {Kwan}, Juliana and {Salcido}, Jaime and {Bah{\'e}}, Yannick M. and {Borrow}, Josh and {Chaikin}, Evgenii and {Hahn}, Oliver and {Hu{\v{s}}ko}, Filip and {Jenkins}, Adrian and {Lacey}, Cedric G. and {Nobels}, Folkert S.~J.},
        title = "{The FLAMINGO project: cosmological hydrodynamical simulations for large-scale structure and galaxy cluster surveys}",
      journal = {\mnras},
         year = 2023,
        month = dec,
       volume = {526},
       number = {4},
        pages = {4978-5020},
          doi = {10.1093/mnras/stad2419},
archivePrefix = {arXiv},
       eprint = {2306.04024},
 primaryClass = {astro-ph.CO},
       adsurl = {https://ui.adsabs.harvard.edu/abs/2023MNRAS.526.4978S}
}

@article{scikit-learn,
 title={Scikit-learn: Machine Learning in {P}ython},
 author={Pedregosa, F. and Varoquaux, G. and Gramfort, A. and Michel, V.
         and Thirion, B. and Grisel, O. and Blondel, M. and Prettenhofer, P.
         and Weiss, R. and Dubourg, V. and Vanderplas, J. and Passos, A. and
         Cournapeau, D. and Brucher, M. and Perrot, M. and Duchesnay, E.},
 journal={Journal of Machine Learning Research},
 volume={12},
 pages={2825--2830},
 year={2011}
}

@techreport{Scott_2004,
address = {Berlin},
author = {David W. Scott},
copyright = {http://www.econstor.eu/dspace/Nutzungsbedingungen},
language = {eng},
number = {2004,16},
publisher = {Humboldt-Universit\"{a}t zu Berlin, Center for Applied Statistics and Economics (CASE)},
title = {Multivariate Density Estimation and Visualization},
type = {Papers},
url = {https://hdl.handle.net/10419/22190},
year = {2004}
}

@article{Shanno_1970,
 ISSN = {00255718, 10886842},
 URL = {http://www.jstor.org/stable/2004840},
 author = {D. F. Shanno},
 journal = {Mathematics of Computation},
 number = {111},
 pages = {647--656},
 publisher = {American Mathematical Society},
 title = {Conditioning of Quasi-Newton Methods for Function Minimization},
 urldate = {2026-04-14},
 volume = {24},
 year = {1970}
}

@ARTICLE{Sorini_2024,
       author = {{Sorini}, Daniele and {Bose}, Sownak and {Dav{\'e}}, Romeel and {Angl{\'e}s-Alc{\'a}zar}, Daniel},
        title = "{The impact of feedback on the evolution of gas density profiles from galaxies to clusters: a universal fitting formula from the Simba suite of simulations}",
      journal = {The Open Journal of Astrophysics},
         year = 2024,
        month = dec,
       volume = {7},
          eid = {115},
        pages = {115},
          doi = {10.33232/001c.126621},
archivePrefix = {arXiv},
       eprint = {2409.05815},
 primaryClass = {astro-ph.GA},
       adsurl = {https://ui.adsabs.harvard.edu/abs/2024OJAp....7E.115S}
}

@ARTICLE{Springel_2001,
       author = {{Springel}, Volker and {White}, Simon D.~M. and {Tormen}, Giuseppe and {Kauffmann}, Guinevere},
        title = "{Populating a cluster of galaxies - I. Results at z=0}",
      journal = {\mnras},
         year = 2001,
        month = dec,
       volume = {328},
       number = {3},
        pages = {726-750},
          doi = {10.1046/j.1365-8711.2001.04912.x},
archivePrefix = {arXiv},
       eprint = {astro-ph/0012055},
 primaryClass = {astro-ph},
       adsurl = {https://ui.adsabs.harvard.edu/abs/2001MNRAS.328..726S}
}

@ARTICLE{Springel_2003,
       author = {{Springel}, Volker and {Hernquist}, Lars},
        title = "{Cosmological smoothed particle hydrodynamics simulations: a hybrid multiphase model for star formation}",
      journal = {\mnras},
         year = 2003,
        month = feb,
       volume = {339},
       number = {2},
        pages = {289-311},
          doi = {10.1046/j.1365-8711.2003.06206.x},
archivePrefix = {arXiv},
       eprint = {astro-ph/0206393},
 primaryClass = {astro-ph},
       adsurl = {https://ui.adsabs.harvard.edu/abs/2003MNRAS.339..289S}
}

@ARTICLE{Springel_2005_agn,
       author = {{Springel}, Volker and {Di Matteo}, Tiziana and {Hernquist}, Lars},
        title = "{Modelling feedback from stars and black holes in galaxy mergers}",
      journal = {\mnras},
         year = 2005,
        month = aug,
       volume = {361},
       number = {3},
        pages = {776-794},
          doi = {10.1111/j.1365-2966.2005.09238.x},
archivePrefix = {arXiv},
       eprint = {astro-ph/0411108},
 primaryClass = {astro-ph},
       adsurl = {https://ui.adsabs.harvard.edu/abs/2005MNRAS.361..776S}
}

@ARTICLE{Steidel_1998,
       author = {{Steidel}, Charles C. and {Adelberger}, Kurt L. and {Dickinson}, Mark and {Giavalisco}, Mauro and {Pettini}, Max and {Kellogg}, Melinda},
        title = "{A Large Structure of Galaxies at Redshift Z approximately 3 and Its Cosmological Implications}",
      journal = {\apj},
         year = 1998,
        month = jan,
       volume = {492},
       number = {2},
        pages = {428-438},
          doi = {10.1086/305073},
archivePrefix = {arXiv},
       eprint = {astro-ph/9708125},
 primaryClass = {astro-ph},
       adsurl = {https://ui.adsabs.harvard.edu/abs/1998ApJ...492..428S}
}

@ARTICLE{Storn_1997,
       author = {{Storn}, Rainer and {Price}, Kenneth},
        title = "{Differential Evolution - A Simple and Efficient Heuristic for global Optimization over Continuous Spaces}",
      journal = {Journal of Global Optimization},
         year = 1997,
        month = dec,
       volume = {11},
        pages = {341-359},
          doi = {10.1023/A:1008202821328},
       adsurl = {https://ui.adsabs.harvard.edu/abs/1997JGOpt..11..341S}
}

@ARTICLE{Sunyaev_1972_effect,
       author = {{Sunyaev}, R.~A. and {Zeldovich}, Ya. B.},
        title = "{The Observations of Relic Radiation as a Test of the Nature of X-Ray Radiation from the Clusters of Galaxies}",
      journal = {Comments on Astrophysics and Space Physics},
         year = 1972,
        month = nov,
       volume = {4},
        pages = {173},
       adsurl = {https://ui.adsabs.harvard.edu/abs/1972CoASP...4..173S}
}

@ARTICLE{Tornatore_2007,
       author = {{Tornatore}, L. and {Borgani}, S. and {Dolag}, K. and {Matteucci}, F.},
        title = "{Chemical enrichment of galaxy clusters from hydrodynamical simulations}",
      journal = {\mnras},
         year = 2007,
        month = dec,
       volume = {382},
       number = {3},
        pages = {1050-1072},
          doi = {10.1111/j.1365-2966.2007.12070.x},
archivePrefix = {arXiv},
       eprint = {0705.1921},
 primaryClass = {astro-ph},
       adsurl = {https://ui.adsabs.harvard.edu/abs/2007MNRAS.382.1050T}
}

@ARTICLE{Tozzi_2022,
       author = {{Tozzi}, P. and {Gilli}, R. and {Liu}, A. and {Borgani}, S. and {Lepore}, M. and {Di Mascolo}, L. and {Saro}, A. and {Pentericci}, L. and {Carilli}, C. and {Miley}, G. and {Mroczkowski}, T. and {Pannella}, M. and {Rasia}, E. and {Rosati}, P. and {Anderson}, C.~S. and {Calabr{\'o}}, A. and {Churazov}, E. and {Dannerbauer}, H. and {Feruglio}, C. and {Fiore}, F. and {Gobat}, R. and {Jin}, S. and {Nonino}, M. and {Norman}, C. and {R{\"o}ttgering}, H.~J.~A.},
        title = "{The 700 ks Chandra Spiderweb Field. II. Evidence for inverse-Compton and thermal diffuse emission in the Spiderweb galaxy}",
      journal = {\aap},
         year = 2022,
        month = nov,
       volume = {667},
          eid = {A134},
        pages = {A134},
          doi = {10.1051/0004-6361/202244337},
archivePrefix = {arXiv},
       eprint = {2209.15467},
 primaryClass = {astro-ph.GA},
       adsurl = {https://ui.adsabs.harvard.edu/abs/2022A&A...667A.134T}
}

@ARTICLE{Travascio_2025,
       author = {{Travascio}, A. and {Cantalupo}, S. and {Pezzulli}, G. and {Tozzi}, P. and {Di Mascolo}, L. and {Esposito}, M. and {Lazeyras}, T. and {Lepore}, M. and {Borgani}, S. and {Elvis}, M. and et al.},
        title = "{X-ray view of a massive node of the cosmic web at z {\ensuremath{\sim}} 3: II. Discovery of extended X-ray emission around a hyperluminous quasar}",
      journal = {\aap},
         year = 2026,
        month = jul,
       volume = {711},
          eid = {A242},
        pages = {A242},
          doi = {10.1051/0004-6361/202557020},
archivePrefix = {arXiv},
       eprint = {2508.20074},
 primaryClass = {astro-ph.GA},
       adsurl = {https://scixplorer.org/abs/2026A&A...711A.242T}
}

@ARTICLE{Ubertosi_2025,
       author = {{Ubertosi}, Francesco and {Brighenti}, Fabrizio and {O'Sullivan}, Ewan and {Schellenberger}, Gerrit and {Gitti}, Myriam and {Giacintucci}, Simona and {Temi}, Pasquale and {David}, Laurence P. and {Vrtilek}, Jan and {Venturi}, Tiziana and {Liuzzo}, Elisabetta and {Massardi}, Marcella and {Rajpurohit}, Kamlesh},
        title = "{Multiphase Gas Offsets in the Atmospheres of Central Galaxies and Their Consequences for SMBH Activation. I. The Hot and Warm Ionized Gas Phases}",
      journal = {\apj},
         year = 2025,
        month = dec,
       volume = {994},
       number = {2},
          eid = {247},
        pages = {247},
          doi = {10.3847/1538-4357/ae1013},
archivePrefix = {arXiv},
       eprint = {2510.01323},
 primaryClass = {astro-ph.GA},
       adsurl = {https://ui.adsabs.harvard.edu/abs/2025ApJ...994..247U}
}

@ARTICLE{Valles-Perez_2022,
       author = {{Vall{\'e}s-P{\'e}rez}, David and {Planelles}, Susana and {Quilis}, Vicent},
        title = "{The halo-finding problem revisited: a deep revision of the ASOHF code}",
      journal = {\aap},
         year = 2022,
        month = aug,
       volume = {664},
          eid = {A42},
        pages = {A42},
          doi = {10.1051/0004-6361/202243712},
archivePrefix = {arXiv},
       eprint = {2205.02245},
 primaryClass = {astro-ph.IM},
       adsurl = {https://ui.adsabs.harvard.edu/abs/2022A&A...664A..42V}
}

@ARTICLE{Valles-Perez_2026,
       author = {{Vall{\'e}s-P{\'e}rez}, David and {Planelles}, Susana and {Quilis}, Vicent},
        title = "{The eventful life journey of galaxy clusters: II. Impact of mass accretion on the thermodynamic structure of the ICM}",
      journal = {\aap},
         year = 2026,
        month = jan,
       volume = {706},
          eid = {A23},
        pages = {A23},
          doi = {10.1051/0004-6361/202557496},
       adsurl = {https://ui.adsabs.harvard.edu/abs/2026A&A...706A..23V}
}

@ARTICLE{Valles-Perez_2026_Magneticum,
       author = {{Vall{\'e}s-P{\'e}rez}, David and {Bonafede}, Annalisa and {Dolag}, Klaus and {Balboni}, Marco and {Tozzi}, Paolo and {Lepore}, Marika},
        title = "{The youth of the intracluster medium: I. A non-parametric characterisation of the gas and electron number density profiles of z ≃ 2 protoclusters}",
      journal = {\aap},
         year = 2026,
        month = oct,
       volume = {714},
          eid = {A317},
        pages = {A317},
          doi = {10.1051/0004-6361/202660465},
archivePrefix = {arXiv},
       eprint = {2607.02654},
 primaryClass = {astro-ph.CO},
       adsurl = {https://scixplorer.org/abs/2026A&A...714A.317V}
}

@ARTICLE{Vladutescu_2025,
       author = {{Vladutescu-Zopp}, S. and {Biffi}, V. and {Dolag}, K.},
        title = "{Radial X-ray profiles of simulated galaxies: Contributions from hot gas and X-ray binaries}",
      journal = {\aap},
         year = 2025,
        month = mar,
       volume = {695},
          eid = {A2},
        pages = {A2},
          doi = {10.1051/0004-6361/202450989},
archivePrefix = {arXiv},
       eprint = {2406.02686},
 primaryClass = {astro-ph.GA},
       adsurl = {https://ui.adsabs.harvard.edu/abs/2025A&A...695A...2V}
}

@ARTICLE{Vikhlinin_2006,
       author = {{Vikhlinin}, A. and {Kravtsov}, A. and {Forman}, W. and {Jones}, C. and {Markevitch}, M. and {Murray}, S.~S. and {Van Speybroeck}, L.},
        title = "{Chandra Sample of Nearby Relaxed Galaxy Clusters: Mass, Gas Fraction, and Mass-Temperature Relation}",
      journal = {\apj},
         year = 2006,
        month = apr,
       volume = {640},
       number = {2},
        pages = {691-709},
          doi = {10.1086/500288},
archivePrefix = {arXiv},
       eprint = {astro-ph/0507092},
 primaryClass = {astro-ph},
       adsurl = {https://ui.adsabs.harvard.edu/abs/2006ApJ...640..691V}
}

@article{Wei_2015,
title = {Variable importance analysis: A comprehensive review},
journal = {Reliability Engineering \& System Safety},
volume = {142},
pages = {399-432},
year = {2015},
issn = {0951-8320},
doi = {https://doi.org/10.1016/j.ress.2015.05.018},
url = {https://www.sciencedirect.com/science/article/pii/S0951832015001672},
author = {Pengfei Wei and Zhenzhou Lu and Jingwen Song}
}

@ARTICLE{Wylezalek_2013,
       author = {{Wylezalek}, Dominika and {Galametz}, Audrey and {Stern}, Daniel and {Vernet}, Jo{\"e}l and {De Breuck}, Carlos and {Seymour}, Nick and {Brodwin}, Mark and {Eisenhardt}, Peter R.~M. and {Gonzalez}, Anthony H. and {Hatch}, Nina and {Jarvis}, Matt and {Rettura}, Alessandro and {Stanford}, Spencer A. and {Stevens}, Jason A.},
        title = "{Galaxy Clusters around Radio-loud Active Galactic Nuclei at 1.3 < z < 3.2 as Seen by Spitzer}",
      journal = {\apj},
         year = 2013,
        month = may,
       volume = {769},
       number = {1},
          eid = {79},
        pages = {79},
          doi = {10.1088/0004-637X/769/1/79},
archivePrefix = {arXiv},
       eprint = {1304.0770},
 primaryClass = {astro-ph.CO},
       adsurl = {https://ui.adsabs.harvard.edu/abs/2013ApJ...769...79W}
}

@article{Zhou_2026,
	author = {Zhou, Dazhi and Chapman, Scott C. and Aravena, Manuel and Araya-Araya, Pablo and Archipley, Melanie and Cathey, Jared and Deane, Roger P. and Di Mascolo, Luca and Gobat, Raphael and Greve, Thomas R. and Hill, Ryley and Kim, Seonwoo and Phadke, Kedar A. and Pillai, Vismaya R. and Posses, Ana C. and Reichardt, Christian L. and Solimano, Manuel and Spilker, Justin S. and Sulzenauer, Nikolaus and Dike, Veronica J. and Vieira, Joaquin D. and Vizgan, David and Wang, George C. P. and Wei{\ss}, Axel},
	date = {2026/01/01},
	doi = {10.1038/s41586-025-09901-3},
	id = {Zhou2026},
	isbn = {1476-4687},
	journal = {Nature},
	number = {8099},
	pages = {1130--1133},
	title = {Sunyaev--Zeldovich detection of hot intracluster gas at redshift 4.3},
	url = {https://doi.org/10.1038/s41586-025-09901-3},
	volume = {649},
	year = {2026}
}

\clearpage
\FloatBarrier
\appendix
\nolinenumbers

\section{Further details on the fits and additional tables}
\label{app:fitdetails}

In this Appendix we complete the details on the fits shown in the main text, by reporting the uncertainties for the parameters derived from the global fit to the electron density profiles (App. \ref{app:fitdetails.global_uncertainties}), the fit to the lognormal distribution of centre offsets (App. \ref{app:fitdetails.deltar_uncertainties}), and the Gaussian mixture model describing the probability density function in the $\vec{P}$-space (App. \ref{app:fitdetails.GMM}).

\subsection{Uncertainties on the global fit to the $n_e(r \, | \, M_\mathrm{500c}, \, M_{12} , \, \bar f_\mathrm{Edd} )$ profiles}
\label{app:fitdetails.global_uncertainties}

In Sect.~\ref{s:results.global_parameters} and Table \ref{tab:globalfit_parameters}, we have presented the best-fitting parameters for the dependence of our electron number density model on protocluster halo mass, galactic mass ratio and central SMBH Eddington ratio, without indicating the uncertainties in such estimation. 

The uncertainty in the modelled profiles is always dominated by the intrinsic scatter (Eq.~\ref{eq:logparabola_error}), in the order of $\sim (0.05-0.5) \, \mathrm{dex}$ depending on the radial location and global parameters. However, for completeness, we provide in this section the statistical uncertainty in the determination of the fit parameters $\vec{\Theta}$, as a measure of the convergence of the fit.

The errors, shown in Table \ref{tab:globalfit_parameters_hessianerrors}, are computed from the Hessian of the log-likelihood function at the best-fitting point in the $\vec \Theta$ space,
\begin{equation}
    H_{ij} = \frac{\partial^2 ( - \log \mathcal{L})}{\partial \Theta_i \, \partial \Theta_j},
\end{equation}
\noindent estimated from finite differences with a constant ${|\Delta \Theta_i| = 0.01}$. From this, we define the covariance matrix, ${\vec{\Sigma} = \vec{H}^{-1}}$. The quoted uncertainty in the $i$-th parameter is determined as ${s_i = \sqrt{\Sigma_{ii}} / \sqrt{N_\mathrm{PCs} N_r }}$, where the factor in the denominator compensates for our normalisation of the log-likelihood in Eq.~\ref{eq:logL}.

\begin{table*}[]
    \centering
    \caption{Hessian uncertainties for the global fit of the protocluster density profiles to Eqs. \ref{eq:8parameters_model}-\ref{eq:logparabola_error}.}
    \footnotesize
    \begin{tabular}{c||c|ccc|ccc|ccc}
Hessian errors & $\Theta_0$ & $\Theta_{M}$ & $\Theta_{D}$ & $\Theta_{F}$ & $\Theta_{MM}$ & $\Theta_{DD}$ & $\Theta_{FF}$ & $\Theta_{MD}$ & $\Theta_{MF}$ & $\Theta_{DF}$ \\ \hline
$\log_{10} n_0$ & $0.013$ & $0.023$ & $0.025$ & $0.049$ & $0.016$ & $0.016$ & $0.026$ & $0.017$ & $0.024$ & $0.023$ \\
$\log_{10} x_c$ & $0.0053$ & $0.0099$ & $0.010$ & $0.020$ & $0.0071$ & $0.0075$ & $0.015$ & $0.0082$ & $0.013$ & $0.013$ \\
$\alpha$ & $0.0069$ & $0.022$ & $0.022$ & $0.031$ & $0.021$ & $0.024$ & $0.032$ & $0.023$ & $0.031$ & $0.032$ \\
$\beta$ & $0.014$ & $0.025$ & $0.028$ & $0.052$ & $0.019$ & $0.019$ & $0.029$ & $0.020$ & $0.029$ & $0.026$ \\
$\log_{10} n_{02}$ & $0.025$ & $0.037$ & $0.036$ & $0.052$ & $0.024$ & $0.022$ & $0.033$ & $0.025$ & $0.032$ & $0.031$ \\
$\log_{10} x_{c2}$ & $0.0075$ & $0.015$ & $0.012$ & $0.021$ & $0.011$ & $0.014$ & $0.025$ & $0.013$ & $0.021$ & $0.021$ \\
$\beta_2$ & $0.050$ & $0.068$ & $0.065$ & $0.089$ & $0.031$ & $0.030$ & $0.034$ & $0.031$ & $0.034$ & $0.034$ \\
$\log_{10} n_\mathrm{out}$ & $0.0096$ & $0.023$ & $0.024$ & $0.035$ & $0.020$ & $0.021$ & $0.033$ & $0.021$ & $0.032$ & $0.032$ \\
$\sigma_0$ & $0.025$ & $0.075$ & $0.072$ & $0.065$ & $0.063$ & $0.067$ & $0.056$ & $0.022$ & $0.028$ & $0.029$ \\
$\sigma_1$ & $0.017$ & $0.069$ & $0.018$ & $0.031$ & $0.064$ & $0.023$ & $0.024$ & $0.022$ & $0.028$ & $0.020$ \\
$\log_{10} x_\sigma$ & $0.0056$ & $0.020$ & $0.017$ & $0.021$ & $0.019$ & $0.014$ & $0.032$ & $0.017$ & $0.030$ & $0.027$ \\
    \end{tabular}
    \tablefoot{The same conventions in the notes of Table \ref{tab:globalfit_parameters} apply.}
    \label{tab:globalfit_parameters_hessianerrors}
\end{table*}

\subsection{Uncertainties on the fit to the centre offset trends, $\Delta_r(M_\mathrm{500c}, \, M_{12} , \, \bar f_\mathrm{Edd} )$}
\label{app:fitdetails.deltar_uncertainties}

Similarly to the fit for the $n_e(r \, | \, M_\mathrm{500c}, \, M_{12} , \, \bar f_\mathrm{Edd} )$ dependencies, in Sect.~\ref{s:results.other.offsets} we have provided a fit for the mean and the standard deviation of the centre offset between the DM density peak (which we take as centre for our $n_e$ profiles) and the BCG, which would be a plausible centre for observational works, as a function of the three global properties considered throughout this manuscript. While in Table \ref{tab:centre_offsets} of the main text we provided the best fitting parameters, in Table \ref{tab:centreoffset_parameters_hessianerrors} here we list the Hessian uncertainties on these parameters, obtained as discussed above for the uncertainties in the parameters of the global fit. 

\begin{table*}
    \centering 
    \footnotesize
    \caption{Hessian uncertainties for the fit of the distribution of centre offsets to a lognormal distribution.}
    \begin{tabular}{c||c|ccc|ccc|ccc}
Hessian errors & $\Theta_0$ & $\Theta_{M}$ & $\Theta_{D}$ & $\Theta_{F}$ & $\Theta_{MM}$ & $\Theta_{DD}$ & $\Theta_{FF}$ & $\Theta_{MD}$ & $\Theta_{MF}$ & $\Theta_{DF}$ \\ \hline
$\mu (\log_{10} \Delta_r)$ & $0.021$ & $0.084$ & $0.083$ & $0.10$ & $0.085$ & $0.090$ & $0.15$ & $0.10$ & $0.15$ & $0.14$ \\
$\sigma (\log_{10} \Delta_r)$ & $0.017$ & $0.066$ & $0.062$ & $0.092$ & $0.080$ & $0.066$ & $0.14$ & $0.080$ & $0.15$ & $0.13$
    \end{tabular}
    \tablefoot{The same conventions in the notes of Table \ref{tab:globalfit_parameters} apply.}
    \label{tab:centreoffset_parameters_hessianerrors}
\end{table*}

\subsection{Gaussian mixture model fit to the probability density function of the $\vec{P}$-space}
\label{app:fitdetails.GMM}

In Sect.~\ref{s:results.other.gaussianmixture}, we have introduced a GMM reproducing the protocluster distribution in the space of the global properties ${\vec{P} \equiv \left( \log_{10} \frac{M_\mathrm{500c}}{10^{13} M_\odot}, \, M_{12}, \, \bar f_\mathrm{Edd} \right)}$. To reduce the skewness of the marginal distributions of $M_{12}$ and $\bar f_\mathrm{Edd}$, we defined the transformed variables $\vec{Q} \equiv (P_1, \sqrt{P_2}, \sqrt{P_3} ) \equiv (X, Y, Z)$, which is the space where we model the probability density function. To recover the density in the original space $\vec{P}$, we ought to apply the corresponding Jacobian transformation,
\begin{equation}
    p(\vec{P}) = p(\vec{Q}) 
    \bigg | \frac{\partial(Q_1, Q_2, Q_3)}{\partial(P_1, P_2, P_3)} \bigg |
\end{equation}
\noindent where, since the transformation is diagonal,
\begin{equation}
    \bigg| \frac{\partial(Q_1, Q_2, Q_3)}{\partial(P_1, P_2, P_3)} \bigg | = \bigg | \frac{\mathrm{d}Q_1}{\mathrm{d}P_1} \bigg | \bigg | \frac{\mathrm{d}Q_2}{ \mathrm{d}P_2} \bigg | \bigg |\frac{ \mathrm{d}Q_3}{\mathrm{d}P_3}\bigg |
\end{equation}
\noindent and we can explicitly compute ${\mathrm{d} Q_1 / \mathrm{d} P_1 = 1}$, ${\mathrm{d} Q_2 / \mathrm{d} P_2 = 1 / (2 \sqrt{P_2})}$, and ${\mathrm{d} Q_3 / \mathrm{d} P_3 = 1 / (2 \sqrt{P_3})}$. That is to say,
\begin{equation}
    p(\vec{P}) = \frac{p(\vec{Q})}{4 \sqrt{P_2 P_3}} = \frac{p(\vec{Q})}{4 \sqrt{M_{12} \bar{f}_\mathrm{Edd}}}, 
\end{equation}
\noindent where $p(\vec{Q})$ responds to the GMM model defined in Eq.~\ref{eq:gmm}. For completeness, in Table \ref{tab:gmm_fitparameters} we list the weights $w_k$, means $\vec{\mu}_k$ and covariance matrices $\vec{\Sigma}_k$ of the $N_G=20$ Gaussian components.

\begin{table*}
    \centering 
    \footnotesize
    \caption{Parameters of the Gaussian mixture model to describe the probability density distribution in the transformed space of the global properties, $\vec{Q}$.}
    \begin{tabular}{c|c|ccc|cccccc}
        \multirow{2}{*}{Component} & \multirow{2}{*}{Weight, $w_k$} & \multicolumn{3}{c|}{Means, $\vec{\mu}_k$} & \multicolumn{6}{c}{Covariance matrix, $\vec{\Sigma}_k$} \\
        & & $13+X$ & $Y$ & $Z$ & $\sigma_{X}$ & $\sigma_{Y}$ & $\sigma_{Z}$ & $\rho_{XY}$ & $\rho_{YZ}$ & $\rho_{XZ}$ \\ \hline
    $1$ & $0.08851$ & $13.2308$ & $0.3160$ & $0.2489$ & $0.0376$ & $0.0898$ & $0.0293$ & $-0.4666$ & $0.0008$ & $-0.0089$ \\
$2$ & $0.07223$ & $13.2700$ & $0.4484$ & $0.2760$ & $0.1021$ & $0.0693$ & $0.0719$ & $0.1954$ & $0.3487$ & $0.2606$ \\
$3$ & $0.06764$ & $13.1005$ & $0.6842$ & $0.2973$ & $0.0583$ & $0.0780$ & $0.0690$ & $-0.1652$ & $0.1932$ & $-0.1121$ \\
$4$ & $0.06339$ & $13.0820$ & $0.3481$ & $0.3234$ & $0.0866$ & $0.0855$ & $0.0457$ & $0.0958$ & $0.0858$ & $-0.0278$ \\
$5$ & $0.06298$ & $13.1112$ & $0.2821$ & $0.2473$ & $0.2002$ & $0.0756$ & $0.0236$ & $-0.3644$ & $0.1857$ & $-0.0456$ \\
$6$ & $0.06242$ & $13.2101$ & $0.6456$ & $0.2619$ & $0.0505$ & $0.0617$ & $0.0652$ & $0.1638$ & $0.2562$ & $-0.2503$ \\
$7$ & $0.06223$ & $13.1576$ & $0.3171$ & $0.3557$ & $0.0409$ & $0.0925$ & $0.0879$ & $0.2820$ & $0.0275$ & $-0.1922$ \\
$8$ & $0.06002$ & $13.2678$ & $0.3410$ & $0.3877$ & $0.0651$ & $0.1212$ & $0.0282$ & $-0.0641$ & $0.3951$ & $0.2301$ \\
$9$ & $0.05982$ & $13.1301$ & $0.5230$ & $0.3869$ & $0.1176$ & $0.1172$ & $0.0324$ & $-0.1812$ & $0.3342$ & $-0.1554$ \\
$10$ & $0.04759$ & $13.3671$ & $0.7409$ & $0.3398$ & $0.0688$ & $0.1229$ & $0.0987$ & $-0.0766$ & $0.0693$ & $-0.5496$ \\
$11$ & $0.04736$ & $13.1207$ & $0.5039$ & $0.2680$ & $0.0733$ & $0.1018$ & $0.0301$ & $-0.2435$ & $0.0239$ & $-0.0156$ \\
$12$ & $0.04509$ & $13.3171$ & $0.5044$ & $0.4071$ & $0.0135$ & $0.1011$ & $0.0799$ & $0.0560$ & $-0.2068$ & $-0.1468$ \\
$13$ & $0.04192$ & $13.4579$ & $0.3339$ & $0.2825$ & $0.2105$ & $0.1488$ & $0.1090$ & $0.2656$ & $0.0785$ & $-0.5990$ \\
$14$ & $0.03952$ & $13.2026$ & $0.6892$ & $0.3974$ & $0.1016$ & $0.0998$ & $0.0659$ & $0.2041$ & $-0.2856$ & $-0.3230$ \\
$15$ & $0.03907$ & $13.5968$ & $0.4375$ & $0.3969$ & $0.1327$ & $0.1080$ & $0.0812$ & $0.1187$ & $0.2240$ & $-0.2377$ \\
$16$ & $0.03776$ & $13.4821$ & $0.5207$ & $0.2464$ & $0.0759$ & $0.1029$ & $0.0674$ & $-0.0879$ & $-0.0013$ & $-0.1549$ \\
$17$ & $0.03390$ & $13.1498$ & $0.8425$ & $0.3095$ & $0.0361$ & $0.1066$ & $0.0533$ & $0.1253$ & $0.1275$ & $-0.3276$ \\
$18$ & $0.02973$ & $13.3685$ & $0.8446$ & $0.2523$ & $0.0287$ & $0.1066$ & $0.0310$ & $0.1267$ & $0.1080$ & $-0.1524$ \\
$19$ & $0.02533$ & $13.1333$ & $0.0712$ & $0.3066$ & $0.0253$ & $0.1037$ & $0.0563$ & $-0.0501$ & $-0.0989$ & $-0.2990$ \\
$20$ & $0.01350$ & $13.2204$ & $0.9999$ & $0.3332$ & $0.1670$ & $0.0011$ & $0.0896$ & $-0.0388$ & $-0.0513$ & $0.1106$
    \end{tabular}
    \tablefoot{The components are sorted in decreasing order of their weights $w_k$ (second column). The third, fourth and fifth columns show the mean vector of each component. Note that for the first component we show $13 + X = \log_{10} M_\mathrm{500c} / M_\odot$. The remaining columns describe the covariance matrix. For ease of notation we give the standard deviations ($\sigma_i = \sqrt{\Sigma_{ii}}$) and the correlation coefficients ($\rho_{ij} = \Sigma_{ij} / \sqrt{\Sigma_{ii} \Sigma_{jj} }$).}
    \label{tab:gmm_fitparameters}
\end{table*}

\section{Further validation of the fitted profiles}
\label{app:furthervalidation}

In this Appendix, we provide some further tests and validation on the global model for the density profile. In detail, App. \ref{app:furthervalidation.sigma} verifies the estimation of the fit uncertainties, while in App. \ref{app:furthervalidation.reproduce_paperI} we show how the relevant marginalisation over the unknown variables allows us to reproduce the results found in \citetalias{Valles-Perez_2026_Magneticum}. Finally, in App. \ref{app:furthervalidation.error_included} we discuss the errors on the included mass derived from our parametrisation. 

\subsection{Validation of the fitted uncertainties}
\label{app:furthervalidation.sigma}

\begin{figure}
    \centering
    \includegraphics[width=0.9\linewidth]{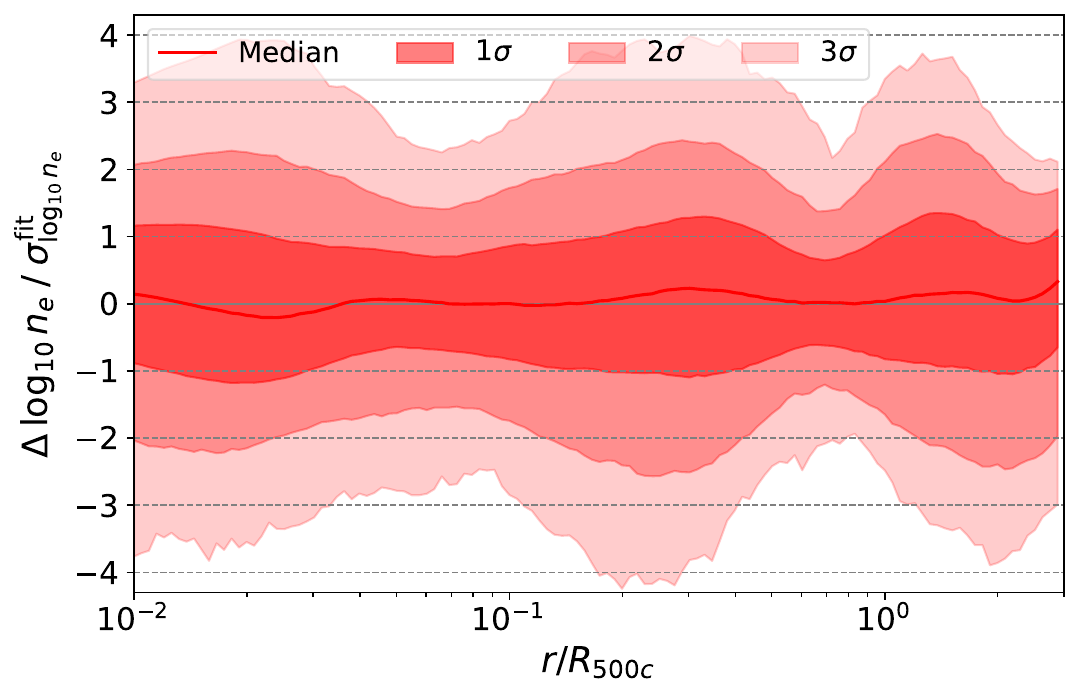}
    \caption{Validation of the fitted uncertainties. The figure shows the distribution of the fit residuals, normalised by the fitted uncertainties. The red line shows, at each $r$, the median of the normalised residual distribution. The shaded regions show, from darker to lighter, the regions enclosed by the percentiles of the residual distribution that would correpsond to $1$, $2$, and $3\sigma$ of a log-normal distribution.}
    \label{fig:residuals_errorestimation}
\end{figure}

The best-fitting parameters for the electron number density model are determined by maximising the likelihood (Eq.~\ref{eq:logL}) for both the parameters of the density model (Eq.~\ref{eq:8parameters_model}) and their dependence on the global quantities (Eq.~\ref{eq:quadratic_form_parameters}); and intrinsic scatter, for which we assumed a log-normal distribution of the residuals where the radial variation of the effective width of the distribution is given by a parabolic function in logarithmic space (Eq.~\ref{eq:logparabola_error}). To verify that these uncertainties are well-estimated by the model, thus justifying that the data at different radial locations are correctly pondered, and that the model is adequately converged, we present in Fig.~\ref{fig:residuals_errorestimation} a simple test on the residuals with respect to the model.

For each radius $r$, we determine the distribution of the scaled residuals,
\begin{equation}
    \mathcal{R}_{\log_{10} n_e} (r) = 
    \left\{ 
    \frac{\log_{10} n_e^{(i)}(r) - \log_{10} \hat n_e (r \,|\, \vec{P}^{(i)}, \vec{\Theta})}{\hat \sigma_{\log_{10} n_e} (r \,|\, \vec{P}^{(i)}, \vec{\Theta})} 
    \right\}_{i=1}^{N_\mathrm{PCs}},
\end{equation}
\noindent which we plot in Fig.~\ref{fig:residuals_errorestimation} as a function of $r$ via its median (red line) and its $(16-84)\%$, $(2.3-97.7)\%$, and $(0.13-99.87)\%$ percentiles, corresponding to the $1\sigma$, $2\sigma$ and $3 \sigma$ confidence intervals in the case of a purely log-normal distribution, as increasingly lighter red shaded regions.

Overall, these regions fall within their expected location (i.e., the $1 \sigma$ region approximately covers the $[-1, \, 1]$ interval, etc.), confirming that the intrinsic scatter is not globally over- or underestimated by the fit, and that the values reported in Table \ref{tab:globalfit_parameters} provide a realistic estimate of the uncertainty expected by using the model predictions.

We do observe, however, some slight radial trends of these uncertainty regions that suggest that the actual radial dependence of the residuals departs from a purely log-parabolic shape. In particular, the scatter around the model is slightly overestimated by the fit at $r \sim 0.1 R_\mathrm{500c}$ and $r \sim R_\mathrm{500c}$ (tighter distribution of $\mathcal{R}_{\log_{10} n_e} (r)$); and, conversely, it is underestimated at $r \sim 0.02 R_\mathrm{500c}$, $r \sim 0.3 R_\mathrm{500c}$, and $r \sim 2 R_\mathrm{500c}$. This suggests that the actual shape of the irreducible scatter around the model is slightly more square-shaped than the assumed log-parabola, as it can also be observed in the grey line of Fig.~\ref{fig:varimportance}, and also seen in observed density profiles at lower redshift \citep{Pratt_2022}.

Despite the presence of this deviation, its possible impact on the resulting profiles is modest, as the deviations between the fitted and the effective $\sigma$ only reach values up to $\lesssim 20\%$ in specific radial ranges, and therefore the log-parabola continues to be an adequate model to estimate the intrinsic scatter around the profiles and weight the radial range for fitting purposes.

\subsection{Marginalised trends of the profiles with the global properties}
\label{app:furthervalidation.reproduce_paperI}

In \citetalias{Valles-Perez_2026_Magneticum}, we studied the trends of electron densities with $M_\mathrm{500c}$, $M_{12}$ and $\bar f_\mathrm{Edd}$ by stacking the $n_e(r)$ profiles in bins of each of these properties, thus effectively marginalising over the other two quantities. Here, we further validate our model by examining to what extent it reproduces the trends reported there. To do so, we use our model (Eqs. \ref{eq:8parameters_model}-\ref{eq:logparabola_error}, Table \ref{tab:globalfit_parameters}) together with the parametrisation for the distribution in the $\vec{P}$-space (Eq.~\ref{eq:gmm}, Table \ref{tab:gmm_fitparameters}). For instance, in order to obtain the stacked profile in the mass bin $[M_1, \, M_2]$, we compute 
\begin{equation}
    \small
    n_e(r) \big|_{[M_1, M_2]} = \frac{\iint \mathrm{d}M_{12} \mathrm{d} \bar f_\mathrm{Edd} \int_{\log_{10} M_1}^{\log_{10} M_2} \mathrm{d} \log_{10} M_\mathrm{500c} \; \rho(\vec{P}) \, n_e(r \,|\, \vec{P})}{\iint \mathrm{d}M_{12} \mathrm{d} \bar f_\mathrm{Edd} \int_{\log_{10} M_1}^{\log_{10} M_2} \mathrm{d} \log_{10} M_\mathrm{500c} \; \rho(\vec{P})}
\end{equation}
\noindent where, in practical terms, the integral is evaluated using the hybrid sampling approach described in Sect.~\ref{s:results.other.gaussianmixture}, where we draw values of $\log_{10} M_\mathrm{500c}$ from its marginal GMM distribution (restricted to being null outside $[\log_{10} M_1, \, \log_{10} M_2]$), and the remaining two variables are sampled from the conditional distribution corresponding to each value of $\log_{10} M_\mathrm{500c}$. These calculations are implemented for simplicity in the \textsc{PrIDe} Python library (see App. \ref{app:python}).

\begin{figure}
    \centering
    \includegraphics[width=\linewidth]{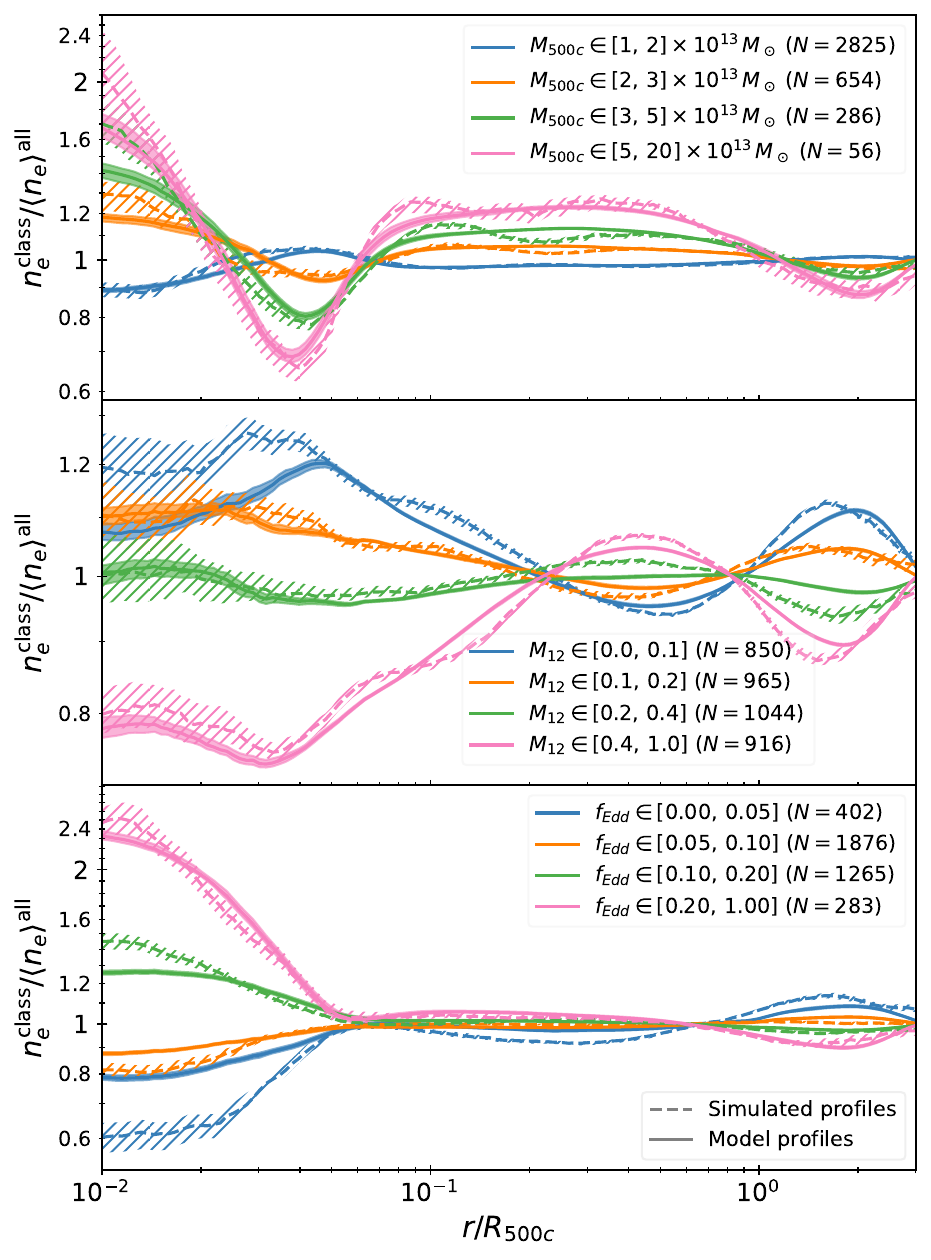}
    \caption{Marginalised trends of the density profiles with single global properties ($M_\mathrm{500c}$, top panel; $M_{12}$, middle panel; $\bar f_\mathrm{Edd}$, bottom panel). All profiles are normalised by the global $n_e(r)$ profile stacked over the whole protocluster sample. Within each panel, dashed lines with hatched regions indicate the profiles obtained by stacking the individual profiles retrieved from the simulation; while solid lines with shaded regions indicate the profiles obtained from our density model, through the marginalisation and averaging procedure described above.}
    \label{fig:reproduce_paperI}
\end{figure}

The results of this test are summarised in Fig.~\ref{fig:reproduce_paperI}, whose top, middle and bottom panels refer to the variation of the profiles with $M_\mathrm{500c}$, $M_{12}$ and $\bar f_\mathrm{Edd}$, respectively. In each panel, we show with dashed lines and hatched bands the stacked $n_e(r)$ profiles for the relevant subsamples, corresponding to the results shown in \citetalias{Valles-Perez_2026_Magneticum}. The solid lines with shaded bands, instead, present the marginal and averaged trends predicted by our model in this manuscript. To better highlight the differences, all profiles are normalised by the stacking over the whole population of simulated profiles.

In general terms, the fitted model successfully recovers all major trends that we found in \citetalias{Valles-Perez_2026_Magneticum}, confirming that the 8-parameter model for the density profile, together with the quadratic expansion as a function of the global properties, is flexible enough to capture these dependencies. In several instances (e.g., at $r \sim 0.01 R_\mathrm{500c}$ when studying the trends with any of the parameters, or at $r \sim 0.2 R_\mathrm{500c}$ when studying the trends with $\bar f_\mathrm{Edd}$), however, the range of variation of the modelled profiles is slightly smaller than that of the simulated ones, thus suggesting that the fit may smooth out part of the most extreme values.

This is not surprising, as we have built an effective model for capturing the dependencies on these quantities and, hence, for predicting the most typical density profile for a given value of the global properties. As studied in Sect.~\ref{s:results.uncertainty} (and also in \citetalias{Valles-Perez_2026_Magneticum} through the ANOVA analysis), although these quantities encode a relevant amount of information about the profiles, there is still an important component of the scatter which cannot be accounted by them, and hence we expect some fluctuations around this behaviour (parametrized in the model by the intrinsic scatter; Eq.~\ref{eq:logparabola_error} and lower block of Table \ref{tab:globalfit_parameters}). As we stack in linear space, but the fluctuations are close to being log-normal, it is therefore expected that the trends predicted by the model will have a more compressed range of variation than the real ones.

The overall agreement, nevertheless, demonstrates that the model captures the dominant physical dependencies of $n_e(r)$ across the protocluster population, and supports the usage of the fitted model as a robust effective description.
\subsection{Error on the enclosed mass}
\label{app:furthervalidation.error_included}

\begin{figure}
    \centering
    \includegraphics[width=\linewidth]{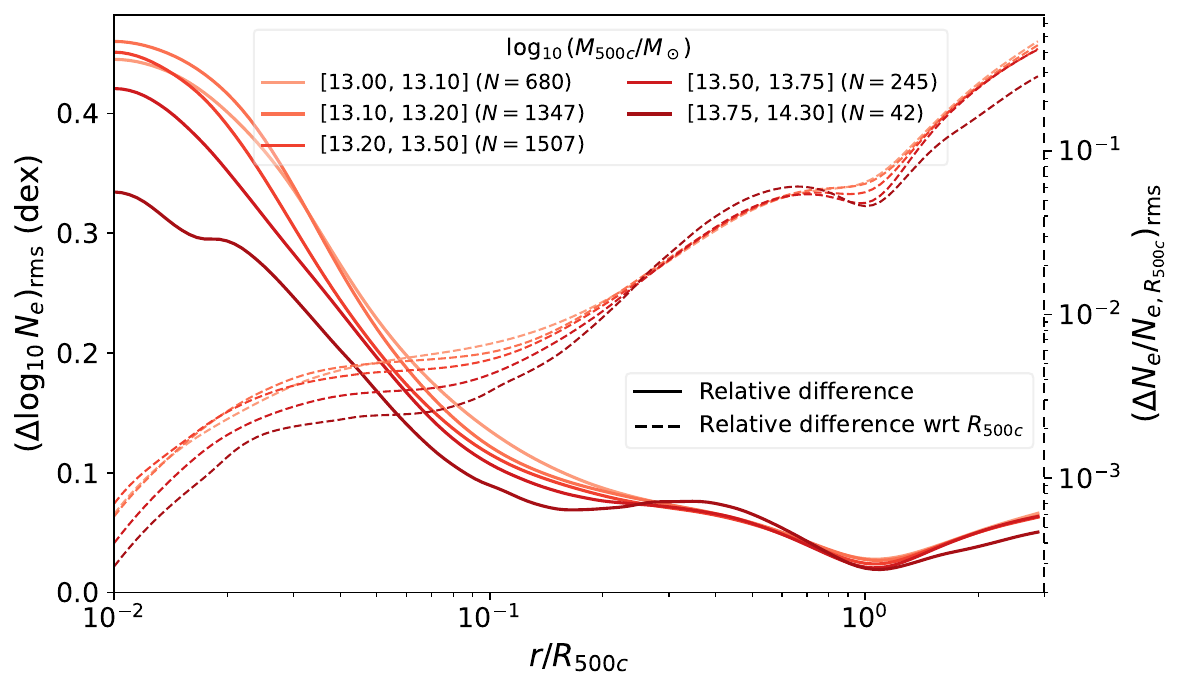}
    \caption{Root-mean-squared error between the integrated $N_e(r)$ profiles (Eq.~\ref{eq:integrated_Ne}) extracted from the simulations, and the predictions of our model. Solid lines, relative to the left axis, present the relative error (in dex) for several mass bins (the darker, the more massive). Dashed lines, referred to the right axis, present these errors in units of the integrated electron number at $R_\mathrm{500c}$.}
    \label{fig:integral}
\end{figure}

In the main text (Figs. \ref{fig:trends}, \ref{fig:varimportance}) we have quantified the scatter around the local $n_e(r)$ profiles. This quantity is contributed, at least, by two main distinct components; namely, the possible object-to-object systematic deviations from the model overall shape, and the more stochastic contribution of local departures from the profile due to, e.g., substructures, material from recent mergers, etc. It is thus interesting to examine the scatter in the cumulative quantity, i.e. the enclosed mass or, in our case, the total number of electrons
\begin{equation}
    N_e(r) = 4 \pi \int_{0}^r n_e(r') r'^2 \mathrm{d}r',
    \label{eq:integrated_Ne}
\end{equation}
\noindent which would be proportional to the total gas mass if the plasma was fully ionised. This is what we show in Fig.~\ref{fig:integral} with the solid lines, referred to the vertical axis on the left, presenting the root-mean-squared average of the residuals in $N_e(r)$ when comparing the model to the original simulated density profiles. We show this quantity in bins of halo mass (from lighter, less massive; to darker, more massive).

Departures in the enclosed mass are only relevant in magnitude in the inner regions ($r \lesssim 0.1 R_\mathrm{500c}$), where these can reach $(0.3 - 0.45) \, \mathrm{dex}$, being slightly smaller for the more massive system. Outside this radius, the model error on the enclosed mass is remarkably small, with magnitudes around $0.05 \, \mathrm{dex}$ in the whole $(0.1 - 3) R_\mathrm{500c}$ range, and being minimal ($0.02 \, \mathrm{dex}$) at around $R_\mathrm{500c}$, implying that our fit is capable of matching the gas fraction of simulations at $R_\mathrm{500c}$ with typical errors smaller than $5 \%$.

To put into context the errors in the central regions, the dashed lines, referred to the axis on the right, show the root-mean-squared error in the electron number density integral in units of the integral value at $R_\mathrm{500c}$. In general, the $\sim (0.3-0.45) \, \mathrm{dex}$ on the central enclosed mass correspond to absolute values $\sim (3-8) \times 10^{-4}  \, N_{e,500c}$, and hence the relevance of these uncertainties for integrated quantities is fairly limited.

\section{The parametrisation of centre offsets and their effect on the trends on $n_e(r)$}
\label{app:centre_offsets}

\begin{figure*}[p]
    \centering
    \includegraphics[width=0.33\textwidth]{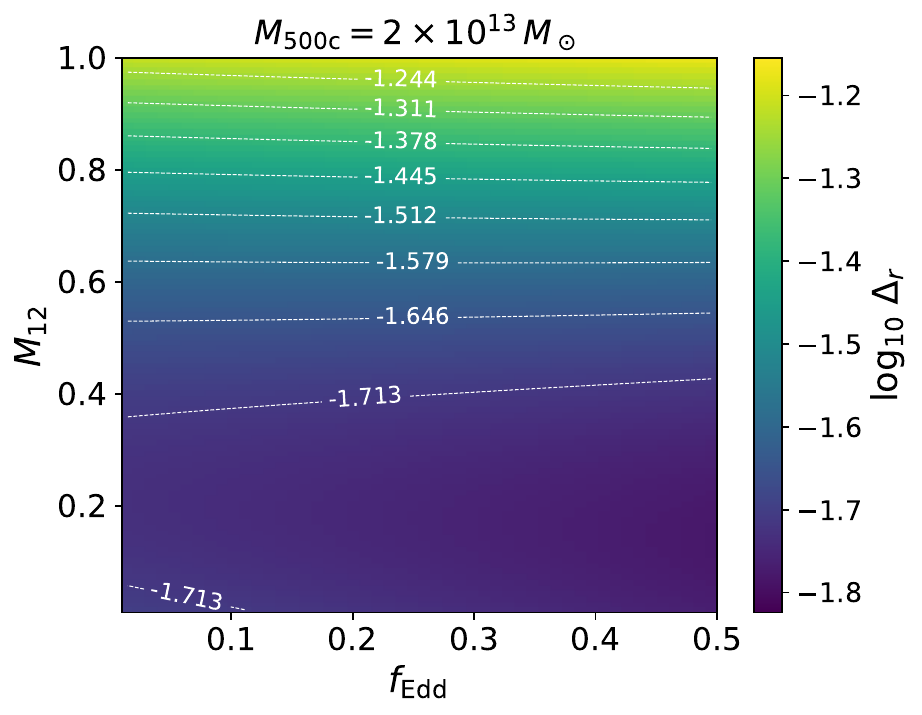}~
    \includegraphics[width=0.33\textwidth]{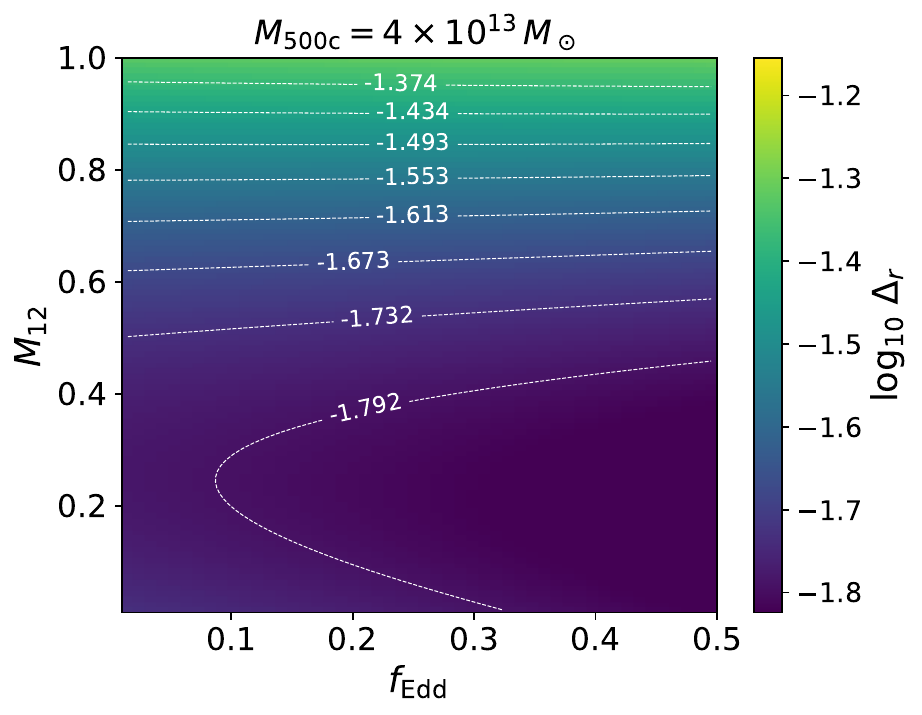}~
    \includegraphics[width=0.33\textwidth]{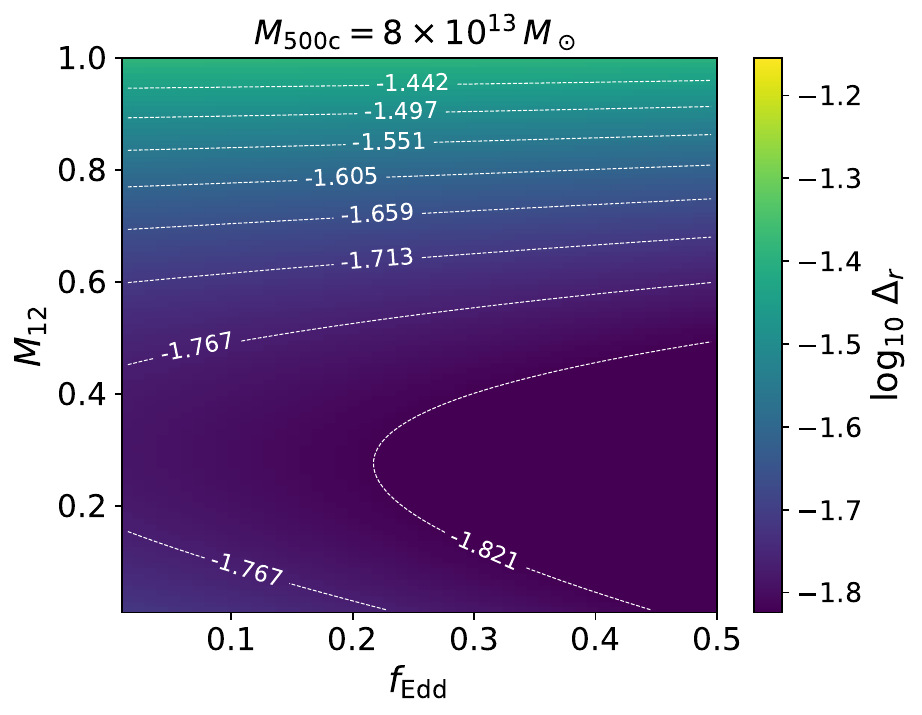}
    \caption{Trends of the mean value of $\log_{10} \Delta_r$, as predicted by the fit presented in Sect.~\ref{s:results.other.offsets}  and Table~\ref{tab:centre_offsets}, in the $\bar f_\mathrm{Edd}-M_{12}$ plane, for three representative values of $M_\mathrm{500c}$.}
    \label{fig:offset_fit_visualised}
\end{figure*}
\begin{figure*}[p]
    \centering
    \includegraphics[width=0.9\textwidth]{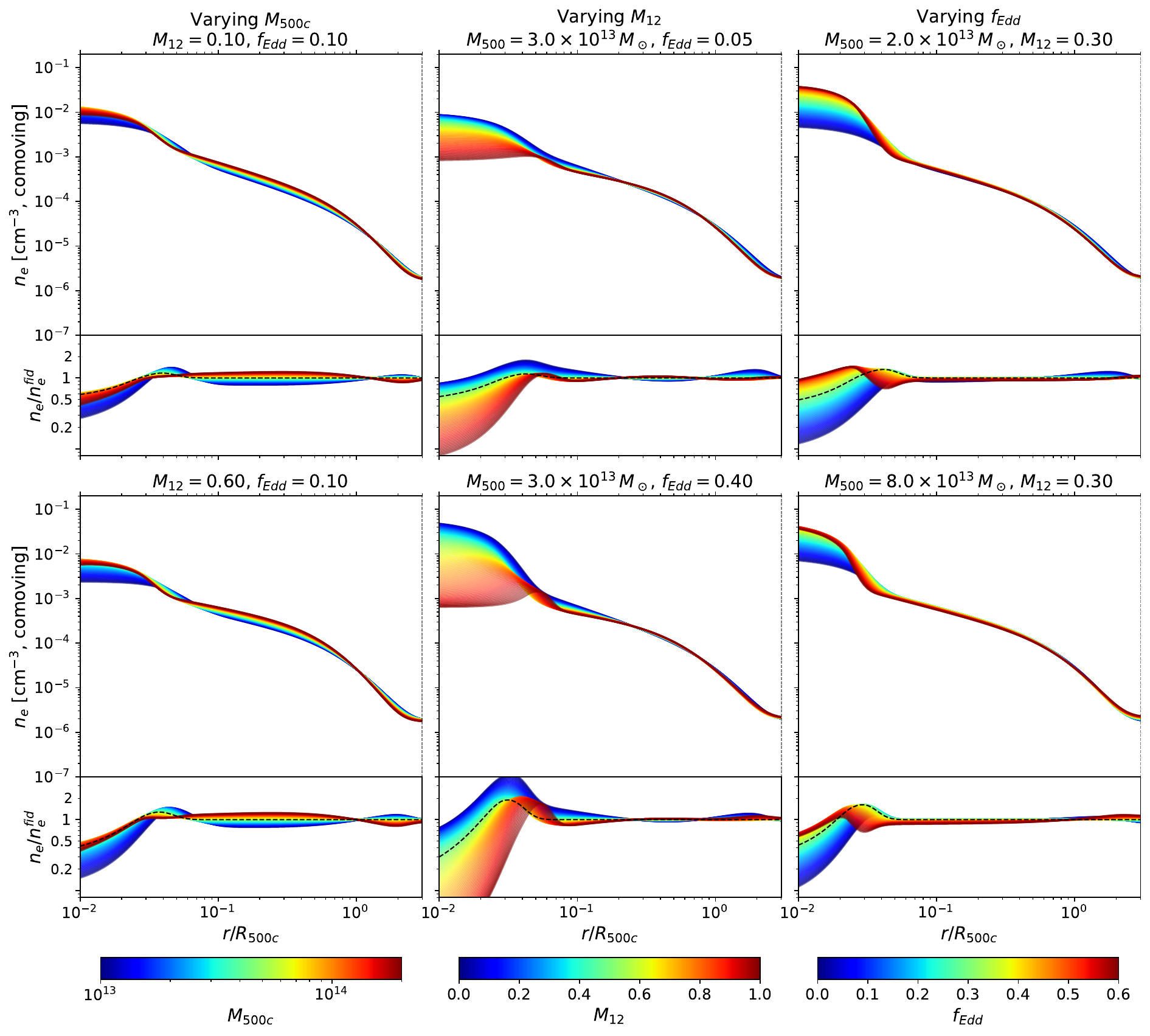}
    \caption{Equivalent to Fig.~\ref{fig:trends} in the main text, but considering the effect of a centre offset as modelled by the parameters of Table \ref{tab:centre_offsets}. In the bottom subpanels, for an easier comparison with Fig.~\ref{fig:trends}, we have not applied the offset to the normalisation $n_e^\mathrm{fid}$ in the denominator. Such representative density profile, with the corresponding offset applied to it, is instead represented as the dashed line.}
    \label{fig:trends_with_offsets}
\end{figure*}

In Sect.~\ref{s:results.global_parameters} and, particularly, in Fig.~\ref{fig:trends}, we have discussed the main trends of the $n_e(r)$ profiles of protoclusters with their global properties, taking as a centre the DM density peak reported by \textsc{ASOHF} (which, among the choices we tested, corresponds to the most spherically symmetric centre at large scales; see also appendix A of \citetalias{Valles-Perez_2026_Magneticum}). In Sect.~\ref{s:results.other.offsets}, we have calibrated the offsets between this centre and the BCG as a function of the same properties. To better visualize the results of such calibration, discussed in Sect.~\ref{s:results.other.offsets} via the coefficients in Table~\ref{tab:centre_offsets}, we present them graphically in Fig.~\ref{fig:offset_fit_visualised}.

Each panel of Fig.~\ref{fig:offset_fit_visualised} shows the mean values of $\log_{10} \Delta_r$ predicted by the fit, in the $\bar f_\mathrm{Edd}-M_{12}$ plane. The left, middle and right panels correspond to three different values of $M_\mathrm{500c}$. These results visually confirm what was discussed in Sect.~\ref{s:results.other.offsets}: the centre offset is larger at low masses and high dynamical disturbance ($M_{12}$). The dependence on $\bar f_\mathrm{Edd}$ is especially strong at low $M_{12}$ (i.e., for relaxed protoclusters), while for dynamically disturbed systems the effect of $\bar f_\mathrm{Edd}$ is suppressed. 

It interesting to explore the combined effect of gas redistribution and centre offset on these trends. We perform this analysis in Fig.~\ref{fig:trends_with_offsets}, which is formally equivalent to Fig.~\ref{fig:trends} in the main text, but where, for each combination of properties $\vec{P}$, we obtained the expectation value of the offset (from the $\mu[\log_{10} \Delta_r]$ parameter of the log-normal distribution, Table \ref{tab:centre_offsets}), and used Eq.~\ref{eq:profile_with_offset} to compute the profiles from a displaced centre. For ease of comparison with Fig.~\ref{fig:trends}, in each of the lower subpanels, profiles are normalised by the same representative profiles as in Fig.~\ref{fig:trends}, without applying the offset. The representative profile, once the offset has been applied, is shown as the black dashed line.

In general terms, considering the profiles from a position displaced from the proto-ICM centre by their calibrated offsets effectively decreases central densities by factors ranging from a few to $\sim 10$. Depending on the cuspiness of the intrinsic (i.e., before the offset) profile and the magnitude of the offset, this generates an excess at slightly outer radii ($\sim 0.05 R_\mathrm{500c}$; see, e.g., the dashed black lines in the bottom subpanels) which, in the most extreme cases, can produce a bump in the density profile (e.g. the red lines, corresponding to highest $M_{12}$, in the bottom centre panel).

While the overall trends with the global properties are mostly preserved, their magnitude and shape are noticeably modified. The most salient effect is, by far, the one generated by $M_{12}$, which measures dynamical disturbance and strongly affects $\Delta_r$ (see the high value of $\Theta_{DD}$ associated to $\mu[\log_{10} \Delta_r]$ in Table \ref{tab:centre_offsets}). Focussing on the top central panel, showing the variation of densities with $M_{12}$ at low $\bar f_\mathrm{Edd}$, and comparing with the equivalent panel of Fig.~\ref{fig:trends}, we see how the high centre offset induced by dynamical disturbance can lower the central densities by almost an order of magnitude, from nearly $\sim 10^{-2} \, \mathrm{cm}^{-3}$ to below $10^{-3} \, \mathrm{cm}^{-3}$. The effect is even larger at high $\bar f_\mathrm{Edd}$ (bottom central panel) where, due to the substantially higher intrinsic central densities, the one measured from the offset position varies by almost two orders of magnitude between the low and high $M_{12}$ limits.

More complex behaviours also emerge in some cases. For instance, in the case of the trends with mass, the offset increases both towards the lower and higher end in $M_\mathrm{500c}$. At the same time, high-mass systems exhibit stronger intrinsic inner cusps (see Sect.~\ref{fig:trends}), amplifying the effect of the offset, which therefore partially counteracts the intrinsic trend. A similar effect occurs with $\bar f_\mathrm{Edd}$, where we see that the inclusion of the offset decreases the range of variation induced by this quantity on the profiles, and partially smooths out the inner components (e.g. from a factor of $\sim 15$ between the maximum and minimum central densities in the top right panel of Fig.~\ref{fig:trends}, to a factor of $\sim 6$ here), while reducing the very high densities (up to $\sim 10^{-1} \, \mathrm{cm^{-3}}$ comoving) that we find in the simulated systems.

Altogether, these results highlight that centre offsets induce large and non-trivial modifications on the density profiles, owing to the coupled dependence on both, the intrinsic gas distribution and the trends studied in Sect.~\ref{s:results.other.offsets} for $\Delta_r$ itself. This motivates the usage of the full modelling approach developed in this work to obtain predictions on $n_e(r)$.

\FloatBarrier
\section{The \textsc{PrIDe} Python module}
\label{app:python}

The model for the comoving electron density profiles can be easily evaluated through the \textsc{protoICMdensities} (\texttt{PrIDe}) Python module\footnote{\url{https://github.com/dvallesp/PrIDe}.}, which contains all models ($n_e(r)$, $\Delta_r$, GMM) presented in this manuscript:

\begin{lstlisting}
import protoICMdensities as PrIDe
PrIDe.gmm.load_gmm(PrIDe.fitdata.gmm_Pspace_z2_with_transforms)
\end{lstlisting}

In the following lines, we provide some toy examples showing how to retrieve density profiles and their uncertainties, how to marginalize over unknown parameters, or to consider the effect of centre offsets. 

Evaluating the model at a grid of radii, if all global properties are known, can be achieved by the following block,

\begin{lstlisting}
M500c = 8e13 
M12 = 0.5 
fEdd = 0.1
x = np.geomspace(1e-2, 3, 200) # r/R500c
ne = PrIDe.model_z2.f_model(x, M500c, M12, fEdd) # in cm-3, comoving 
\end{lstlisting}

The model for the centre offsets can be evaluated and the central value offset applied into a density profile as below,

\begin{lstlisting}
mulog, sigmalog = PrIDe.model_z2.variables_offset_model(M500c, M12, fEdd)
ne_off = PrIDe.transform.apply_offset(x, ne, 10**mulog)
\end{lstlisting}

\noindent which numerically solves the integral (Eq.~\ref{eq:profile_with_offset}) for the displaced profile. The code also allows to study the range of effects of the miscentering given the lognormal distribution of offsets, through the \texttt{PrIDe.transform.f\_model\_with\_offset} function.

Finally, we can also fix the value of some variable, provide a probability density function for another one, while marginalising over the rest; and obtain a distribution of profiles from which summary statistics (e.g. credible intervals) can be extracted. To do so, we first generate a sample $\left\{ \vec{P}_i \right\}_{i=1}^{N_\mathrm{samples}}$, by assigning the values of the fixed parameters, extracting the relevant ones from their custom probability density functions, and sampling the rest of variables from the corresponding (sample-wise) conditional distribution. Then, we can evaluate the model on these parameters to obtain an ensemble of predictions for the $n_e(r)$ profile, $\left\{ n_e(r \,|\, \vec{P}_i )\right\}_{i=1}^{N_\mathrm{samples}}$, from which we can compute expected values, confidence intervals, etc. An example on how these calculations would be brought up by the \textsc{PrIDe} follows below:

\begin{lstlisting}
Nsamples = int(1e5)
logM500_fix = 14 
M12_pdf = lambda x: np.exp(-0.5 * ((x - 0.3) / 0.05)**2)
samples = PrIDe.sample.sample_parameter_space(Nsamples, fixed_params={'x': logM500_fix, 'y': None, 'z': None}, custom_pdf_params={'x': None, 'y': M12_pdf, 'z': None})
ne_ensemble = np.array([PrIDe.model_z2.f_model(x, *s) for s in samples])
\end{lstlisting}

\end{document}